\documentclass[a4paper,11pt]{article}

\usepackage{pos}
\usepackage{tcolorbox}
\usepackage{tikz}
\usepackage[normalem]{ulem}
\usetikzlibrary{calc,decorations.pathreplacing}
\usetikzlibrary{arrows.meta}
\usepackage{pgfplots}
\pgfplotsset{compat=1.18}
\usepackage{amsmath}
\newtcolorbox{examplebox}[1]{colback=gray!10,colframe=black!50,title=Exercise #1}
\usepackage{hyperref}

\usepackage{soul}
\usepackage{cancel}
\usepackage{bm}

\usepackage{feyn}
\usepackage{slashed}

\newcommand{\liv}{{\raisebox{-0.15ex}{\scalebox{1.3}[1]{$\mathchar'26$}}\mkern-9mu\ell}}

\begin{document}

%\title{Deformation of Relativistic Symmetries and Planck-scale Effects}

%\title{Theory and observables within deformed relativity}
%\title{Theory and observables within deformed relativity -- an introduction to the LIV and DSR frameworks.}
\title{From Relativistic Symmetries to Observables at the Planck Scale: An Introduction to LIV and DSR}
\ShortTitle{An introduction to LIV and DSR}
\author*[a,b]{Giacomo Rosati}
\author[c,d]{Lehel Csillag}
\author[e,f]{Lorens F. Niehof}
\author[g]{Pietro Pellecchia}
\author[h,i]{Alessandro Santoni}

\affiliation[a]{Dipartimento di Matematica,\\ 
Università di Cagliari, via Ospedale 72, 09124 Cagliari, Italy}
\affiliation[b]{Istituto Nazionale di Fisica Nucleare,\\
Sezione di Cagliari, Cittadella Universitaria, 09042 Monserrato, Italy}

\affiliation[c]{Faculty of Mathematics and Computer Science\\
 Transilvania University, Iuliu Maniu Street 50, Brașov 500091, Romania}

\affiliation[d]{Department of Physics\\
Babeș-Bolyai University, Kogălniceanu Street, Cluj-Napoca 400084, Romania}

\affiliation[e]{Leuven Centre for Astrophysics, Institute of Astronomy, \\
KU Leuven, Celestijnenlaan 200D, bus 2401, 3001 Leuven, Belgium}

\affiliation[f]{Leuven Gravity Institute, \\
KU Leuven, Celestijnenlaan 200D, box 2415, 3001 Leuven, Belgium}

\affiliation[g]{Dipartimento di Fisica Ettore Pancini,\\ Università di Napoli “Federico II”,
Complesso Univ.\ Monte S.\ Angelo, I-80126 Napoli, Italy}

\affiliation[h]{Institute of Space Sciences and Astronomy\\ University of Malta, Msida, MSD 2080, Malta}

\affiliation[i]{Department of Physics\\ University of Malta, Msida, MSD 2080, Malta}

\emailAdd{giacomo.rosati@unica.it}

\abstract{These lecture notes review the main ideas behind the deformation of relativistic symmetries (the DSR approach), in comparison with Lorentz invariance violation (LIV) scenarios. We develop the formalism from the foundations of special relativity, introduce Planck-scale modifications of the dispersion relation, and discuss two of their most studied phenomenological consequences: threshold anomalies and time delays for astrophysical particles. We also extend the discussion to in-vacuo dispersion in expanding spacetimes. Worked examples and derivations are included throughout.}

\FullConference{Bridging high and low energies in search of quantum gravity (BridgeQGschools)\\
February 2025\\
Bad Honnef Physics School (Germany)\\}

\tableofcontents
\maketitle

%\newpage

\section*{Notation}

Three-dimensional indices are indicated by Latin letters and range from 1 to 3: $j=1,2,3$.
We use boldface for the three-vectors with upper indices, e.g. $\mathbf{u}=(u^1,u^2,u^3)$, unless otherwise specified. 
Four-dimensional indices are indicated by Greek letters and range from 0 (the time component) to 3, $\mu=0,1,2,3$.
The signature of the Minkowski metric $\eta$ is taken to be $(+,-,-,-)$, so that $\eta=\text{diag}(1,-1,-1,-1)$. Indices are raised and lowered by $\eta_{\mu\nu}$, so that the spatial components of vectors acquire a minus sign, $u_j=-u^j$, while the time component is unchanged, $u_0=u^0$. 
Repeated indices are intended to be summed over, their contraction being provided by $\eta$: $u_\mu v^\mu = \eta^{\mu\nu} u_\mu v_\nu = \sum_{\mu,\nu=0}^3 \eta^{\mu\nu} u_\mu v_\nu$. 

We use the symbol $\ell$ to denote the DSR deformation parameter, while the symbol $\liv$ denotes the LIV scale at which the relativistic symmetries are broken. 
Both $\ell$ and $\liv$ have dimension of the inverse of a momentum, and their value is supposed to be close to the Planck (inverse-momentum) scale $c/E_P = L_P/\hbar$. 

\section{Introduction}

The search for observable signatures of quantum gravity at experimentally accessible
energies is one of the central challenges of modern theoretical physics~\cite{MattinglyReview,gacLivingReview,COSTreview}. Although the characteristic energy scale of quantum-gravitational effects, the Planck scale
$E_{\rm P}\sim 10^{19}\,\mathrm{GeV}$, lies far beyond the reach of particle accelerators, astrophysical and cosmological systems provide natural laboratories for probing such effects. There, even extremely small effects suppressed by inverse powers of the Planck scale may accumulate over cosmological distances or long timescales, potentially leading to observable deviations from standard physics.
This has motivated a research program often
referred to as ``quantum-gravity phenomenology'', whose goal is to identify and constrain such effects through phenomenological models in which suitable amplification mechanisms bring microscopic Planck-scale effects within the sensitivity of present or forthcoming observations\footnote{These lecture notes focus on effects attributable to the ``high-energy'' regime of quantum gravity (QG) phenomenology, drawing on models that find application primarily within an astrophysical context. More recently, significant effort has been directed toward the complementary ``low-energy'' regime, in which the sought-after amplification mechanism relies on the extreme precision of experiments. Bridging these new regimes of QG phenomenology is the purpose of the COST Action CA23130 BridgeQG (https://web.infn.it/BridgeQG/, www.cost.eu/actions/CA23130).} \cite{MattinglyReview,gacLivingReview,COSTreview}.

A particularly promising class of quantum-gravity scenarios, well suited to this type of investigation, involves modifications of relativistic symmetries at the Planck scale \cite{MattinglyReview,gacLivingReview,COSTreview}.
From a quantum-gravity perspective, the main motivation for considering such modifications arises from the hypothesis that spacetime possesses a fundamental length or energy scale, presumably close to the Planck scale, at which its standard relativistic structure may break down.
These ideas are captured by the concept of ``quantum spacetime'' (QST)~\cite{bronstein1936,doplicher1995,garay1995}, whose precise characterization depends on the theoretical framework under consideration. A common underlying feature of these approaches is the departure from the standard notion of continuous spacetime at the fundamental quantum-gravitational scale.

Models based on QST can give rise to a variety of Planck-scale effects, such as the so-called ``in-vacuo dispersion'', whereby the propagation speed of light in vacuum becomes energy-dependent, or energy-dependent modifications of reaction thresholds in particle processes~\cite{gacNATURE1998}.
However, the existence of a fundamental length/energy scale giving rise to effects of this kind implies that special relativity must be modified at ultra-high energies. Such modifications should reduce to special relativity at low energies, but allow for new structures as the Planck scale is approached. 
For instance, in-vacuo dispersion is in direct tension with Einstein's second postulate. These considerations therefore lead to the following question: what is the fate of relativistic symmetries at the Planck scale?

Two broad possibilities are usually distinguished:
\begin{itemize}
    \item \textit{Lorentz Invariance Violation (LIV).} Lorentz symmetry  is broken at high energies, leading to preferred-frame effects, threshold anomalies in particle reactions, and modified dispersion relations that are not invariant under Lorentz transformations~\cite{MattinglyReview,JacobsonLiberatiMattingly2006,liberati2013,gacLivingReview}.
    \item \textit{Deformed Special Relativity (DSR).} The principle of relativity is preserved, but the transformation laws are deformed so as to accommodate an invariant energy (or length) scale in addition to the invariant speed of light. In this case, dispersion relations and symmetry algebras are modified consistently, without introducing a preferred frame~\cite{gacIJMPD2002,gacPLB2001,kowalskiPLB2002,magueijosmolinPRD2003}.
\end{itemize}

The phenomenological implications of these scenarios are particularly interesting. Both LIV and DSR can induce energy-dependent propagation speeds for high-energy photons or neutrinos, which can be tested by searching for energy-dependent arrival-time delays in signals from distant astrophysical sources such as gamma-ray bursts (GRBs), active galactic nuclei (AGNs), and pulsars
\cite{gacNATURE1998, piranJCAP2008, COSTreview}. LIV can also produce threshold anomalies in processes such as photon decay or photon–photon pair production \cite{MattinglyReview,JacobsonLiberatiMattingly2006,liberati2013}. In DSR, by contrast, such anomalies are generally absent or significantly constrained: in processes compatible with the relativity principle, threshold energies may be modified, but typically only mildly 
\cite{gacLivingReview,COSTreview}.

These lecture notes, based on a course delivered by Giacomo Rosati, provide a self-contained introduction to these topics, with particular emphasis on the implications of these scenarios for the structure of relativistic symmetries. We will:
\begin{enumerate}
    \item Review the foundations of special relativity and motivate the search for possible deformations of its relativistic symmetries.
    \item Introduce Planck-scale modified dispersion relations and discuss their role in LIV and DSR scenarios.
    \item Explore threshold anomalies and in-vacuo dispersion, focusing on their phenomenological implications and their manifestations in expanding cosmological spacetimes.
\end{enumerate}

Throughout these notes, we will connect the underlying mathematical structures, particularly those arising from deformations of relativistic symmetry algebras, with the analysis of possible observational signatures in high-energy astrophysics. In doing so, we will keep the presentation of the mathematical formalism as simple and accessible as possible, focusing primarily on the conceptual aspects and the implications for relativistic symmetries, rather than on the more technical aspects of the underlying mathematical structures, which can be found in the specialized literature.

Our aim is not only to introduce the relevant tools, but also to highlight the fundamental questions at stake: does the principle of relativity survive at the Planck scale, and how can the interplay between theoretical developments and observational evidence help answer this question? These notes are intended both as a pedagogical introduction and as a starting point for further investigations in the rapidly evolving field of quantum-gravity phenomenology.

\section{Quantum Spacetime: beyond special relativity}

\label{sec: quantum spacetime}

\subsection{A phenomenological hypothesis: quantum spacetime at the Planck-scale}

A natural starting point for investigating the phenomenological implications of quantum gravity is the hypothesis that spacetime acquires a non-trivial structure at the Planck scale,
\begin{equation}
L_P \sim 10^{-35}\,\mathrm{m} \ , \qquad E_P \sim 10^{19}\,\mathrm{GeV} \ ,
\end{equation}
leading to the notion of \emph{quantum spacetime} (QST)~\cite{doplicher1995,garay1995}\footnote{See also the seminal work~\cite{bronstein1936} on the fundamental uncertainty in the spacetime localization measurement of the gravitational field.}.
A quantum spacetime is characterized by a fundamental length scale $\hbar |\ell|$ proportional to the Planck length, where the deformation parameter $\ell$ is defined\footnote{More precisely, $\ell$ is an ''inverse-momentum'' (or, if $c=1$, an ''inverse-energy'') scale. It corresponds to a length scale in natural units, where $\hbar=c=1$.} as
\begin{equation}
\ell = \frac{\zeta c }{E_P} =  \zeta \frac{L_P}{\hbar} \ ,
\end{equation}
where $\zeta$ is a dimensionless numerical parameter. 
It is assumed that, at this scale, the classical continuum description of spacetime may break down, and spacetime becomes ``quantum'', in the sense that it may exhibit discreteness, a lattice-like structure, or a \emph{minimum uncertainty} in the localization of spacetime events.

We assume that particles interact with the microscopic (Planckian) structure of quantum spacetime, and that this interaction affects their propagation.
From a phenomenological perspective, one can picture QST as an effective medium (possibly ``invisible'' at low energies), whose microscopic structure is probed by the wavelength of the particles. For photons in the undeformed limit, we have
\begin{equation}
    \lambda = \frac{2\pi c}{\omega}, \qquad E = \hbar\omega .
\end{equation}

\begin{figure}[h!]
\centering
\begin{tikzpicture}[scale=0.9]

% ------------------------
% 3D-LIKE GRID
% ------------------------

% horizontal lines (straight)
\foreach \y in {0,...,5}{
    \draw[gray!60] (-0.5+0.24*\y,0.5*\y) -- (7+0.24*\y,0.5*\y);
}

% diagonal depth lines
\foreach \x in {0,...,10}{
    % diagonal lines slanted upward to the right
    \draw[gray!60] (0.6*\x,-0.5) -- (0.6*\x+2,3);
}

% ------------------------
% PHOTON WAVE
% ------------------------

% === PARAMETER for horizontal shift ===
\def\Xshift{1.7}   % <-- adjust this to move the photon right/left

% ==== PHOTON WAVE: more oscillations & smaller amplitude ====

% sinusoidal wave
\draw[line width=1.2pt, blue]
  plot[domain=0:4, samples=300]
    ({\Xshift + \x}, {2.0 + 0.25*sin(360*\x)});

% end of sine wave (slope = 0 automatically)
\coordinate (A) at ({\Xshift + 3.98}, {2.0 + 0.25*sin(360*4)});
\coordinate (B) at ({\Xshift + 4.2}, {2.0 + 0.25*sin(360*4)});
\coordinate (C) at ({\Xshift + 4.6}, {2.0 + 0.25*sin(360*4)});

% straight tail
\draw[line width=1.2pt, blue] (A) -- (B);

% arrow
\draw[line width=1.2pt, blue, -stealth] (B) -- (C);

% gamma label
\node[blue] at ({\Xshift + 4.8}, {2.0 + 0.25*sin(360*4) + 0.05}) {$\gamma$};

% ------------------------
% PLANCK-LENGTH MARK
% ------------------------

\draw[<->,red] (0.25,0) -- (0.85,0);
\node[red] at (0.46,-0.36) {$\ell$};

% ------------------------
% WAVELENGTH MARKER λ
% ------------------------

% coordinates of two crests (cycle = 1 because sin(360*x))
\coordinate (C1) at ({\Xshift + 1.25}, {2.0 + 0.25});
\coordinate (C2) at ({\Xshift + 2.25}, {2.0 + 0.25});

% place the arrow slightly above the crest level
\coordinate (C1up) at ({\Xshift + 1.25}, {2.0 + 0.40});
\coordinate (C2up) at ({\Xshift + 2.25}, {2.0 + 0.40});

% draw double arrow
\draw[<->,blue] (C1up) -- (C2up);

% label
\node[blue] at ({\Xshift + 1.75}, {2.0 + 0.68}) {$\lambda$};

\end{tikzpicture}
\caption{Here we draw a graphical representation of QST. The figure represents a photon propagating on a spacetime lattice discretized at the Planck scale. As will become clearer later, such a lattice discretization should be considered only as a graphical expedient to help visualize some features of QST. For example, in a DSR context, no spacetime discretization occurs.}
\label{fig:photon_lattice}
\end{figure}
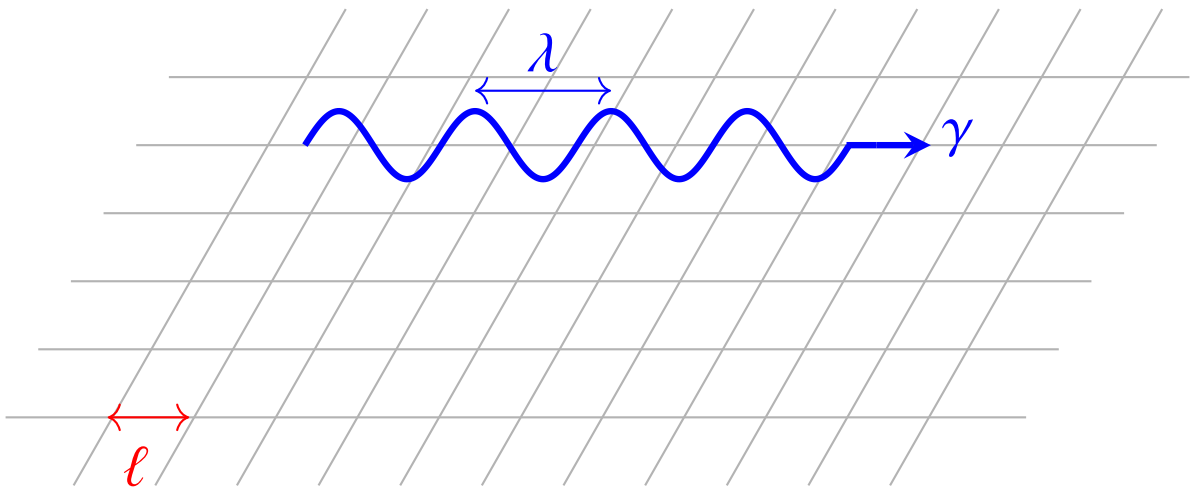

\noindent 
In particular, for photons, we can phenomenologically characterize ``in-vacuo'' dispersion by means of an energy-dependent velocity which, to the first order in the Planck correction, takes the form\footnote{In these notes, we consider in-vacuo dispersion effects that modify light propagation already at first order in the Planck scale. Other phenomenological models are also commonly considered, in which such effects arise only at second order~\cite{MattinglyReview,gacLivingReview,COSTreview}.}
\begin{equation}
\label{energy-dependent speed}
v_\gamma \simeq c\left(1 - \zeta \frac{E}{E_P}\right) \ ,
\end{equation}
with $\zeta$ a dimensionless parameter\footnote{The sign of $\zeta$ could be either positive, parametrizing a subluminal in-vacuo dispersion, or negative, implying a superluminal propagation.}
to be determined experimentally, or equivalently
\begin{equation}
\label{energy-dependent speed v2}
v_\gamma \simeq c(1 - \ell E/c) \ .
\end{equation}

\subsection{Beyond special relativity}

Special relativity is founded on two postulates~\cite{einsteinPostulates}:

\begin{enumerate}
\item The laws of physics are the same for all inertial observers (an extension of Galilean relativity, which applies to Newtonian mechanics, to electrodynamics).
\item Light propagates \emph{in empty space} with a constant velocity $c$, independently of the state of motion of the emitting body (which also sets the limiting speed for massive particles).
\end{enumerate}

It is clear that in-vacuo dispersion, implying that photons travel at an energy-dependent speed \emph{in empty space}, is incompatible with the second postulate of special relativity.
This simple observation suggests an analogy with a well-known phenomenon in standard wave optics: when propagating through a material medium, such as a crystalline medium, light typically travels at a speed different from $c$.

This analogy motivates the hypothesis that QST might behave as an ``invisible material medium'', a sort of \emph{quantum-gravity aether}, analogous to the well-known hypothesis of the \emph{luminiferous aether}, which was ruled out by experiments in the late 19th century. In this scenario, Lorentz invariance is violated: an inertial observer could, in principle, determine their state of motion relative to the quantum-gravity aether through optical measurements. This would correspond to a breakdown of special relativity at the Planck scale.
The scenario just described is known as Lorentz Invariance Violation (LIV)~\cite{MattinglyReview,gacLivingReview}, which is effectively implied by various approaches to quantum gravity and quantum-gravity phenomenology, even when the violation of Lorentz symmetry is not explicitly recognized.

However, there is an alternative hypothesis in which the relativity principle is preserved even in the presence of QST, possibly allowing for in-vacuo dispersion as well. This second scenario is known as Doubly (or Deformed) Special Relativity (DSR)~\cite{gacIJMPD2002,gacPLB2001,kowalskiPLB2002,magueijosmolinPRD2003,gacLivingReview}.

Most of these lecture notes will be devoted to characterizing the conceptual and operational differences between the two scenarios. Before addressing these differences, however, it is worth discussing in detail some aspects of the transition from Galilean to Einsteinian (special) relativity, in order to better understand the implications of the QST hypothesis and its consequences for relativistic symmetries.

\section{From Galilean to Special Relativity}\label{sec: introduction}

\subsection{The abandonment of the luminiferous aether: a historical overview}
By the end of the 19th century, it was fairly well established that light propagated as \emph{a wave} through a \emph{luminiferous aether}. The characterization of light as a propagating wave has a long history, some of whose most important steps can be summarized as follows\footnote{For an in-depth historical review of special relativity see the books by French~\cite{French1968} and Resnick~\cite{Resnick1968}.}: in his 1667's ``Micrographia'', Robert Hooke described light as a \emph{vibration through a medium}; Christiaan Huygens developed the wave theory of light, including the phenomena of reflection and refraction, between 1678 and 1680 in his famous ``Treatise on Light''; between 1801 and 1804, Thomas Young succeeded in demonstrating, through a series of experiments, that light was subject to interference;
in 1818, Augustin-Jean Fresnel succeeded in providing a satisfactory explanation of diffraction and polarization.

Like any other mechanical wave, light required a medium on which to propagate: the luminiferous aether, which was believed to drag (at least partially) the light along with it. Hippolyte Fizeau's 1851 experiment seemed to confirm at least the partial dragging scenario, as well as the wave nature of light.

Meanwhile, the unification of electric and magnetic phenomena led to the characterization of light as an electromagnetic wave, described by Maxwell equations (1861). In particular, the equation of motion in empty space of any component $\phi$ of $\mathbf{E}$ or $\mathbf{B}$ is 
\begin{equation}
\left(\frac{1}{c^2} \frac{\partial^2}{\partial t^2} - \nabla^2 \right) \phi\left(\mathbf{x},t\right) = 0\ ,
\label{Maxwell equations}
\end{equation}
where $c$ is a constant with dimensions of velocity, so that the wave front travels according to
\begin{equation}
(\mathbf{x} - \bar{\mathbf{x}})^2 = c^2 (t-\bar{t})^2 .
\end{equation}
Therefore, light is an electromagnetic wave propagating \emph{in vacuum} with the speed $c$ (a series of experiments then established $c \simeq 3\times 10^5 \text{km}/\text{s}$).

It was at this point that (Galilean) relativity began to play a fundamental role. The question was, in fact, what was the state of relative motion between the Earth and the luminiferous aether: was the aether dragged along by the Earth's motion, or was the Earth moving relative to an aether at rest? James Bradley's famous observation of stellar aberration in 1727 provided a strong argument against the hypothesis of complete aether dragging by the Earth.

It was in this context that Albert A. Michelson, in collaboration with Edward Morley, devised his famous experiment (1881--1887). Unlike Fizeau's experiment, the Michelson-Morley interferometer\footnote{Interestingly, the idea behind the Michelson-Morley interferometer is essentially the same as that underlying the experimental efforts that eventually led to the detection of gravitational waves.} could have detected second-order effects in the propagation of light along directions parallel and perpendicular to the Earth's motion relative to the aether, thus revealing the Earth's motion through the aether and providing evidence for its existence.

Surprisingly, the Michelson-Morley experiment yielded a null result: \emph{no evidence of a relative velocity between the Earth and the aether was found}. This result was quite shocking at the time, since, as previously mentioned, the hypothesis that the aether could be dragged along by the Earth was already ruled out by stellar aberration.

In an attempt to reconcile the aether hypothesis with the Michelson-Morley results, Lorentz and FitzGerald (1889--1892) postulated that lengths contracted in the direction of motion relative to the aether. However, the hypothesis of length contraction as a physical phenomenon, in the absence of a revision of the concepts of absolute space and time, led to an extremely complex and ad hoc formulation of electromagnetism and intermolecular forces\footnote{Furthermore, this interpretation of length contraction was subsequently challenged by experiments such as the Kennedy-Thorndike experiment (1932).}, an approach also pursued by Joseph Larmor and Henri Poincaré.

The situation changed dramatically in 1905: Albert Einstein published his seminal paper~\cite{einsteinPostulates}, establishing the principles underlying special relativity. Length contraction and time dilation emerged as natural consequences of this new conception of space and time, unified in \emph{relativistic spacetime}.

\subsection{From postulates to Poincar\'e transformations and relativistic dispersion relation} 
\label{sec: Poincare transformations}

The two postulates of Special Relativity impose strong constraints on the admissible transformations between inertial reference frames. The principle of relativity requires all inertial observers to express the laws of physics in the same mathematical form, while the invariance of the speed of light rules out the Galilean notion of absolute time. Together, these requirements force a generalization of Newtonian (Galilean) kinematics and lead uniquely to the Lorentz transformations (assuming homogeneity and isotropy of spacetime), which replace the Galilean transformations.

\subsubsection{From Galilean to Lorentz, and Poincar\'e, transformations}
An \emph{inertial frame} can be defined geometrically as a reference frame in which free particles move along straight worldlines with constant velocity\footnote{We use either the notation $\mathbf{x}=(x^1,x^2,x^3)$ or $\mathbf{x}=(x,y,z)$ interchangeably.}
\begin{equation}
x^i = \bar{x}^i + v^i (t - \bar{t})  \qquad i=1,2,3,
\label{straight worldline}
\end{equation}
where $\mathbf{v}=(v^1,v^2,v^3)$ is the particle velocity, while $\bar{\mathbf{x}}=(\bar{x}^1,\bar{x}^2,\bar{x}^3)$ and $\bar{t}$ are reference position and time (initial conditions).
The \emph{(Galilean) relativity principle}, which coincides with the first postulate of special relativity when limited to Newtonian mechanics, asserts that any two inertial frames are related by symmetry transformations that preserve this property, i.e.\ they preserve \emph{affinity}. The coordinates of two inertial observers are connected by \emph{affine transformations}, such that ``straight lines remain straight lines''.

%Under a Galilean transformation between two inertial frames in relative motion with relative velocity $v$ along the $x$ direction, time is absolute,
%\begin{equation}
%    t' = t ,
%\end{equation}
%and spatial coordinates transform as
%\begin{equation}
%x' = x - vt ,
%\qquad
%y' = y ,
%\qquad
%z' = z .
%\end{equation}

%\noindent As a consequence, velocities add linearly, and the velocity of light transforms as
%\begin{equation}
%c' = c - v ,
%\end{equation}
%so that the speed of light is not invariant. This is incompatible with the second postulate of special relativity. Therefore, new laws of transformation between inertial frames are required, such that the speed of light in vacuum is the same for all inertial observers.

For Newtonian mechanics, these symmetries are given by \emph{Galilean transformations}. For two frames in relative motion with velocity $v$ along the $x$ direction, time is absolute,
\begin{equation}
t' = t ,
\end{equation}
and spatial coordinates transform as
\begin{equation}
x' = x - vt, \qquad y' = y, \qquad z' = z .
\end{equation}

Observers in relative motion are incompatible with Galilean relativity if the speed of light in vacuum is assumed to be the same for all inertial observers. Indeed, a consequence of the transformations above is that velocities add linearly, and the speed of light (here ``$\text{ph}$'' stands for ``photon'')
\begin{equation}
c=v_{\text{ph}}= \frac{dx_{\text{ph}}}{dt_{\text{ph}}}\,,
\end{equation}
transforms (as the speed of any other material object) as
\begin{equation}
c' = c - v ,
\end{equation}
\noindent which contradicts the second postulate of Special Relativity. Therefore, Galilean transformations do not provide the correct relativistic symmetry group once the invariance of $c$ is imposed.

To reconcile the relativity principle with a universal and observer-independent speed of light, the transformations between inertial frames must combine space and time coordinates. 
A generalization of the above formulas that is consistent with the invariance of $c$ takes the form
%In $(1+1)$ dimensions, the most general linear transformations consistent with homogeneity, isotropy of space, and invariance of $c$ take the form
%the Lorentz transformations between two inertial frames in relative motion with velocity $v$ along the $x$ direction are
\begin{equation}
    ct' = \gamma (ct - \beta x), \qquad
    x' = \gamma (x - \beta ct),
    \label{boost x direction}
\end{equation}
\noindent where
\begin{equation}
    \beta = \frac{v}{c}, \qquad
    \gamma = \frac{1}{\sqrt{1-\beta^2}},
\end{equation}
while the transverse coordinates are unchanged, $y' = y$ and $z' = z$.

These are the \emph{Lorentz transformations} between two observers moving with relative velocity $v$ along the $x$ direction. They reduce to the Galilean transformations in the formal limit $c\rightarrow \infty$, and it is easy to show that under these transformations the speed of a photon transforms as
\begin{equation}
v_\text{ph}' = \frac{v_\text{ph} - v}{1- v v_\text{ph}/c^2}
\qquad \Rightarrow \qquad c' = c ,
\end{equation}
i.e. these transformations explicitly preserve the speed of light.

In more general terms, extending the first postulate to electromagnetism requires finding transformations that leave Maxwell's equations for light propagating in empty space invariant (\ref{Maxwell equations}). Requiring the invariance of the speed of light, and hence of the light cone, restricts the admissible transformations to the conformal class. The additional requirement that inertial worldlines (i.e. straight lines in spacetime) be preserved further restricts these transformations to the form\footnote{The most general transformations satisfying these requirements may also include dilations, which preserve the light cone and straight worldlines but rescale spacetime intervals. These can be excluded by additionally requiring the invariance of the Minkowski metric.} 
\begin{equation}
x'^{\mu} = \Lambda^{\mu}{}_{\nu} x^{\nu} + a^{\mu},
\label{Poincare transformation}
\end{equation}
where we have introduced the four-dimensional notation $x^{\mu} \equiv (ct, x, y, z)$, with $\mu=0,1,2,3$, and adopted the Einstein summation convention (repeated indices are summed over). The transformation (\ref{Poincare transformation}) reduces to (\ref{boost x direction}) in the particular case of two observers in relative motion with velocity $v$ along the $x$ axis, when the origins of the two reference frames coincide.

The matrix $\Lambda$ in (\ref{Poincare transformation}) parametrizes a pseudo-orthogonal transformation that preserves the four-dimensional pseudo-Euclidean metric
\begin{equation}
\eta =
\begin{pmatrix}
1 & 0 & 0 & 0\\
0 & -1 & 0 & 0\\
0 & 0 & -1 & 0\\
0 & 0 & 0 & -1
\end{pmatrix},
\end{equation}
in the sense that
\begin{equation}
    \Lambda^{T}\,\eta\,\Lambda = \eta,
\end{equation}
while $a^\mu$ is a four-vector parametrizing spacetime translations.
In this notation, the source-free Maxwell equations imply the wave equation
\begin{equation}
\Box \phi(x) = 0\,,
\label{Maxwell 4D}
\end{equation}
where
\begin{equation}
 \Box = \partial_\mu \partial^\mu = \frac{\partial^2}{\partial (x^0)^2} - \nabla^2 ,
\end{equation}
and indices are raised and lowered using the metric $\eta$.

In the language of special relativity, $\eta$ is the \emph{Minkowski metric}, while $\Lambda$ can be written as a $4\times 4$ matrix describing a \emph{Lorentz transformation}, which leaves invariant the \emph{spacetime interval}
\begin{equation}
ds^2 = \eta_{\mu \nu} dx^{\mu} dx^{\nu} ,
\end{equation}
between infinitesimally separated \emph{events}.

The transformation (\ref{Poincare transformation}) is the most general affine coordinate transformation that preserves both (\ref{Maxwell equations}) (equivalently, (\ref{Maxwell 4D})) and (\ref{straight worldline}), while leaving the Minkowski metric invariant. These transformations form a group, called the \emph{Poincaré group}, comprising Lorentz transformations\footnote{They form a subgroup, the Lorentz group, i.e.\ the pseudo-orthogonal group that preserves the Minkowski metric $\eta$.}, which describe rotations and boosts and are parametrized by the matrix $\Lambda^\mu_{\ \nu}$, and spacetime translations, parametrized by the four-vector $a^\mu$.

The most general proper orthochronous Lorentz transformation is a composition of a pure boost and a rotation, given respectively by (written as $4\times 4$ block matrices)
\begin{equation}
\Lambda^{(\bm{\beta})} =
\begin{pmatrix}
\gamma & -\gamma\bm{\beta}^T \\
-\gamma\bm{\beta} & \mathbf{1} + \frac{\gamma^2}{1+\gamma} \bm{\beta} \bm{\beta}^T
\end{pmatrix} \ ,
\qquad
\Lambda^{(R)} =
\begin{pmatrix}
1 & 0 \\
0 & R
\end{pmatrix} \ ,
\end{equation}
where $R$ is the three-dimensional rotation matrix.
For a pure boost in the $x$ direction, $a^\mu=0$ and $\bm{\beta}=(\beta,0,0)$, so that the Lorentz matrix reduces to
\begin{equation}
\Lambda^{(\beta)} =
\begin{pmatrix}
\gamma & -\beta\gamma & 0 & 0\\
-\beta\gamma & \gamma & 0 & 0\\
0 & 0 & 1 & 0\\
0 & 0 & 0 & 1
\end{pmatrix} \,,
\end{equation}
reproducing the transformation (\ref{boost x direction}).

\subsubsection{Infinitesimal transformations and generators, the Poincar\'e algebra}

The infinitesimal version of the transformations (\ref{Poincare transformation}), i.e.\ the \emph{infinitesimal Poincar\'e transformations}, is
\begin{equation}
    x^\mu \rightarrow x^\mu + \omega^{\mu}{}_{\nu} x^\nu + \epsilon^\mu,
\end{equation}
\noindent with antisymmetric parameters $\omega_{\mu\nu}=-\omega_{\nu\mu}$. 
It is easy to see that the last relations can be written as
\begin{equation}
    x^\mu \rightarrow x^\mu + \left( \omega^{\beta\alpha}x_\alpha\partial_\beta +\epsilon^\rho \partial_\rho \right) x^\mu ,
\end{equation}
from which we can identify the \emph{Lorentz} and \emph{spacetime translation generators}
\begin{equation}
\label{Poincaré generators}
M_{\alpha\beta}
= x_\alpha \partial_\beta - x_\beta \partial_\alpha \qquad 
P_\rho = \partial_\rho \,.
\end{equation}
The Lorentz generators can be decomposed into spatial rotations and boosts,
\begin{equation}
\label{Lorentz generators}
    R_j = \frac{1}{2}\epsilon_{jkl} M_{kl} = \epsilon_{jkl} x_k \partial_l \qquad N_j = M_{j0} = x_j \partial_0 - x_0 \partial_j .
\end{equation}
Consequently, by performing a sequence of two infinitesimal transformations, and subtracting the result obtained by reversing their order, one finds the ``commutator'' of the generators: for instance the commutator of a space translation and a rotation is $[P_j,R_i]x^\mu = P_j (R_i x^\mu) - R_i (P_j x^\mu)$, and describes the difference between the transformations obtained performing a translation followed by a rotation and a rotation followed by a translation.
It follows that the commutators of the generators $P_{\mu}$, $N_j$ and $R_j$ satisfy the \emph{Poincar\'e Lie algebra}
\begin{equation}
\begin{gathered}
[P_\mu,P_\nu]=0 , \qquad [N_j,P_0]=P_j, \qquad [N_j,P_k]=\delta_{jk} P_0, \\
[R_j,P_0]=0,\qquad [R_j,P_k]=\epsilon_{jkl} P_l,\\
[R_j,R_k] = \epsilon_{jkl} R_l \ , \qquad [R_j,N_k] = \epsilon_{jkl} N_l \ , \qquad [N_j,N_k] = -\epsilon_{jkl} R_l \ .
\end{gathered}
\label{Poincare algebra}
\end{equation}

\subsubsection{Energy--momentum and relativistic dispersion relation}
\label{sec: dispersion relation}

Let us now return to the relativistic wave equation (\ref{Maxwell equations}), or equivalently (\ref{Maxwell 4D}). For the purposes of this discussion, we can regard it as the equation describing the propagation of a relativistic massless scalar field\footnote{We neglect here the vectorial nature of the electromagnetic field and its associated polarization degrees of freedom, focusing only on the wave equation obeyed by its components.}.
The general real solution can be written as
\begin{equation} 
\phi(\mathbf{x},t) = \int \frac{d^3 k}{2\omega_{\mathbf{k}}} \left( \tilde{\phi}(\mathbf{k}) e^{-i (\omega_{\mathbf{k}} t - \mathbf{k} \cdot \mathbf{x})} + \tilde{\phi}^*(\mathbf{k}) e^{i (\omega_{\mathbf{k}} t - \mathbf{k} \cdot \mathbf{x})}\right)\,,
\label{scalar field fourier}
\end{equation}
where the frequency $\omega_{\mathbf{k}}$ and wave vector $\mathbf{k}$ must satisfy the dispersion relation
\begin{equation}
\frac{\omega_{\mathbf{k}}^2}{c^2}-\mathbf{k}^2 =0 \quad \longrightarrow \quad \omega_{\mathbf{k}}=c|\mathbf{k}|\,,
\label{dispersion frequency}
\end{equation}
for the wave equation to hold.
Indeed, substituting (\ref{scalar field fourier}) into (\ref{Maxwell 4D}), we obtain
\begin{equation}
 \left(\frac{1}{c^2} \frac{\partial^2}{\partial t^2} - \nabla^2 \right) \phi\left(\mathbf{x},t\right) 
=   \int \frac{d^3 k}{2\omega_{\mathbf{k}}} \left(-\frac{\omega_{\mathbf{k}}^2}{c^2}+\mathbf{k}^2\right) \left( \tilde{\phi}(\mathbf{k}) e^{-i (\omega_{\mathbf{k}} t - \mathbf{k} \cdot \mathbf{x})} + \tilde{\phi}^*(\mathbf{k}) e^{i (\omega_{\mathbf{k}} t - \mathbf{k} \cdot \mathbf{x})}\right)\,,
\end{equation}
which vanishes precisely when the dispersion relation (\ref{dispersion frequency}) is satisfied.

Considering that the energy and momentum of a photon are related to its frequency $\omega$ and wave vector $\mathbf{k}$ through
\begin{equation}
E = \hbar \omega, \qquad \mathbf{p} = \hbar \mathbf{k},
\end{equation}
we obtain the \emph{massless relativistic dispersion relation}
\begin{equation}
\label{massless dispersion}
\frac{E^2}{c^2}-\mathbf{p}^2 =0 ,
\end{equation}
which provides an equivalent description of the wave equation (\ref{Maxwell equations}) in terms of energy and momentum.
The above relation implies the following ``on-shell'' relation between the energy and momentum of a photon:
\begin{equation}
E(\mathbf{p}) = c|\mathbf{p}|\ ,
\end{equation}
where we have selected the positive-energy solution. Together with the dispersion relation (\ref{dispersion frequency}), this yields the following expression for the (group) velocity of a photon:
\begin{equation}
\label{wave_velocity_photon}
\mathbf{v}_{\text{ph}}=\frac{\partial \omega_\mathbf{k}}{\partial \mathbf{k}} = \frac{\partial E(\mathbf{p})}{\partial \mathbf{p}} \quad \Rightarrow \quad |\mathbf{v}_{\text{ph}}| = c .
\end{equation}

The \emph{relativistic dispersion relation} can be regarded as a generalization of the above relation to massive particles:
\begin{equation}
\frac{E^2}{c^2}-\mathbf{p}^2 =m^2 c^2  ,
\label{dispersion relation massive}
\end{equation}
This relation describes the energy-momentum relation of a particle in special relativity and can be shown to be invariant under Lorentz transformations (see Exercise \hyperlink{ex: SR disp invariance}{1}).
When generalized to massive scalar fields, the wave equation (\ref{Maxwell equations}), or equivalently (\ref{Maxwell 4D}), becomes the Klein-Gordon equation. In this case, the frequency and wave vector are related by
\begin{equation}
\omega(\mathbf{k})= \pm c\sqrt{\mathbf{k}^2 + \frac{m^2 c^2}{\hbar^2}}\,,
\label{dispersion klein-gordon}
\end{equation}
and the corresponding wave solutions (\ref{scalar field fourier}) describe a Klein-Gordon field.
The group velocity is then given by
\begin{equation}
\label{wave_velocity_massive}
\mathbf{v} = \frac{\partial E(\mathbf{p})}{\partial \mathbf{p}} = \frac{\mathbf{p} c^2} {E(\mathbf{p})} = \frac{\mathbf{p} c} {\sqrt{m^2 c^2 + \mathbf{p}^2}} \ .
\end{equation}

Therefore, it can be stated that \emph{the relativistic dispersion relation establishes that the energy and momentum are related so that the velocity of a massless particle (i.e. the speed of a photon $|\mathbf{v}_{\text{ph}}|$) is equal to $c$}.

In (\ref{scalar field fourier}) we have expressed explicitly the field in terms of its Fourier coefficients $\tilde{\phi}(\mathbf{k})$. When the condition (\ref{dispersion klein-gordon}) (or (\ref{dispersion frequency}) in the massless case) is imposed on the frequency, the field is said to be ``on-shell''.
It is useful to refer to the expression of the field before imposing the ``on-shell relation'' to study its symmetries within a ``covariant'' (4-dimensional) formalism. 
Defining the four-vectors $x^\mu \equiv (ct,\mathbf{x})$ and $k^\mu \equiv (\omega/c,\mathbf{k})$ (notice that since indexes are raised and lowered with the Minkowski metric $\eta$, then $k_j=-k^j$, so that $k_\mu \equiv (\omega/c,-\mathbf{k})$), the field solution takes the form 
\begin{equation}
   \phi(x) = \int d^4k \ \tilde{\phi}(k) e^{-ik_\mu x^\mu}\,,
\end{equation}
often referred to as the ``covariant'' Fourier transform. 
The 4-dimensional \emph{plane waves} 
\begin{equation}
e_k(x)=e^{-ik_\mu x^\mu}    \,,
\end{equation}
can be used as a basis for testing the action of the symmetry generators.
Consider first that the energy and momentum of the particle can be obtained as\footnote{Notice that $p_j=\eta_{j\mu}p^\mu=-p^j$ so that $\mathbf{p}\  e_k(x) = - i\hbar \nabla e_k(x)$, where $\nabla=(\partial_1,\partial_2,\partial_3)$.}
\begin{equation}
E\  e_k(x) = i\hbar \partial_t e_k(x) \ , \qquad 
p_j  e_k(x) = i\hbar \partial_j e_k(x) \ .
\end{equation}
We thus see that there is a correspondence between the energy and momentum and the time and space translation generators:
\begin{equation}
E \propto \partial_t = c \partial_0 = c P_0 \ , \qquad p_j \propto \partial_j = P_j \ .  
\end{equation}
A similar correspondence can be established between the generators of Lorentz transformations and the other physical charges, namely angular momentum and spin.
The correspondence between the generators of the Poincaré algebra and physical charges is an expression of what is probably the most important theorem in 20th-century theoretical physics: Noether's theorem~\cite{Noether1918}, which establishes a correspondence between continuous symmetries and conserved charges.

For the purposes of these lecture notes, it is of fundamental importance to highlight a consequence of this correspondence that characterizes one of the main elements of the algebra of relativistic symmetries: the \emph{Casimir invariant}.
Rewriting Eq.\ \eqref{dispersion relation massive} in terms of generators we find
\begin{equation}
m^2 c^2 = \frac{E^2}{c^2}-\mathbf{p}^2 \propto \frac{1}{c^2} \partial_t^2 -\nabla^2 = P_0^2 - \mathbf{P}^2 = {\cal C} \, ,
\label{mass Casimir}
\end{equation}
where ${\cal C}$ is the quadratic (or mass-) Casimir of the Poincar\'e algebra, representing a combination of generators commuting with all the generators of the algebra:
\begin{equation}
[{\cal C},R_j] = [{\cal C},P_\mu] = [{\cal C},N_j] = 0 \,. 
\label{Casimir commutation}
\end{equation}

The equations (\ref{mass Casimir}) and (\ref{Casimir commutation}) very effectively summarize the main elements of the relativistic nature of this algebraic construction: \emph{the fact that the mass-Casimir commutes with the symmetry generators (Poincaré, i.e.\ Lorentz and translation) guarantees that the dispersion relation is a relativistic invariant and, in turn, this can be related to the invariance of the wave equation required by the postulates of special relativity}.

\subsection{Galilean limit and Special Relativity as a $c$-deformation}
\label{sec: Galilean limit}

It is easy to show that the special relativistic dispersion relation is not invariant under Galilean transformations (see Exercise \hyperlink{ex: SR disp Galilei}{2}). On the other hand, it is worth examining in more detail how the Galilean relativistic algebra can be obtained from the Poincaré algebra through a limiting procedure in which $c \rightarrow \infty$ (or $1/c \rightarrow 0$).
Physically, this can be understood as the limit in which the velocity of particles is much less than the speed of light $v/c\ll 1$. Formally, this indicates that we can consider the Poincaré algebra as a $c$-deformation of the Galilei algebra. The concept of \emph{deformation} of a symmetry algebra arises when a dimensionful parameter governs a limiting procedure through which one algebra is obtained from a more general one. In this case, the more general algebra can be regarded as a deformation of the limiting one.

Up to this point, we have used  the differential representation of the translation generators, $P_{\mu}=\partial_{\mu}$, with the corresponding physical four-momentum operators given by $\hat{p}_{\mu}=i \hbar P_{\mu}$. In the following, we adopt the phase-space representation introduced in Sec.~\ref{sec: covariant Hamiltonian SR}, identifying the translation generators with the physical four-momentum components, $P_{\mu}=p_{\mu}$, so that $P_{0}=E/c$.

To obtain the Galilean algebra from the special relativistic one, first note that the SR boost generator (\ref{Lorentz generators}) can be rewritten in terms of the translation generators as
\begin{equation}
N_j = - x^j P_0 - x^0 P_j = - x^j \frac{E}{c} - ct p_j \ ,
\label{SR boost}
\end{equation}
where we have made explicit the relation with the relativistic energy and momentum.

We now have to pay attention to the different roles that energy plays in SR and Galilean relativity. In SR, the total energy includes the rest energy. In the Galilean limit, subtracting the reference rest energy $mc^2$ leaves the kinetic energy and, in general, a possible internal energy of the system. We therefore write
\begin{equation}
    E = E^{G} + mc^2, \label{galilean energy}
\end{equation}
This distinction is reflected in the role of the time translation generator, which we multiply by $c$ (recall that the SR generator is $P_0  = \frac{E}{c}$) to make it dimensionally compatible:
\begin{equation}
P_0^G = P_0 c - m c^2 = E^G \ .
\label{galilean P0}
\end{equation}
Substituting (\ref{galilean P0}) into (\ref{SR boost}), we get
\begin{equation}
N_j = - \frac{1}{c}x^j P_0^G - c \left( m x^j + t P_j^G \right) \ ,
\end{equation}
where we have taken into account that spatial translations are unchanged, $P_j^G= P_j$. 

Finally, the Galilean boost is defined by rescaling the SR boost generator by a factor $1/c$ and then taking the $c\rightarrow \infty$ limit:
\begin{equation}
N_j^{G} = \lim_{c\to\infty}\frac{N_j}{c} =
- m x^j - t P_j^G \ .
\label{galilean boost}
\end{equation}

Rotations are unchanged by the redefinition (\ref{galilean P0}): $R_j^G = R_j$.
Substituting relations (\ref{galilean P0}) and (\ref{galilean boost}) into (\ref{Poincare algebra}) and taking the $c\rightarrow \infty$ limit, we obtain the Galilean algebra
\begin{equation}
\begin{gathered}
[P_\mu^G,P_\nu^G]=0 , 
\qquad [N_j^G,P_0^G]=P_j^G,
\qquad [N_j^G,P_k^G]=\delta_{jk} m, \\
[R_j^G,P_0^G]=0,\qquad [R_j^G,P_k^G]=\epsilon_{jkl} P_l^G,\\
[R_j^G,R_k^G] = \epsilon_{jkl} R_l^G \ ,
\qquad
[R_j^G,N_k^G] = \epsilon_{jkl} N_l^G \ ,
\qquad
[N_j^G,N_k^G] = 0\ .
\end{gathered}
\label{galilean algebra}
\end{equation} %https://en.wikipedia.org/wiki/Representation_theory_of_the_Galilean_group . }
A few comments are in order concerning the Galilean (quadratic) mass Casimir. With the redefinition (\ref{galilean P0}), the SR Casimir (\ref{mass Casimir}) becomes
\begin{equation}
{\cal C} = \frac{(P_0^G)^2}{c^2} + 2 P_0^G m + m^2 c^2 - (\mathbf{P}^G)^2 \ .
\end{equation}
The Galilean Casimir invariant can be obtained by taking the $c \rightarrow \infty$ limit of the SR Casimir. To keep it finite, we subtract the term $m^2c^2$, representing the rest energy contribution, and obtain (the factor $1/2$ is just conventional)
\begin{equation}
    \mathcal{C}^{G} = \lim_{c\rightarrow\infty}\frac{1}{2}\left(\mathcal{C}-m^2c^2\right) = mP_0^{G}-\frac{(\mathbf{P}^G)^2}{2} = mE^{G}-\frac{\mathbf{p}^2}{2} .
\end{equation}

Notice that in Galilean relativity the quadratic Casimir divided by the mass $m>0$, which represents an invariant under Galilean transformations (see Exercise \hyperlink{ex: Galilei Casimir}{3}), can be interpreted as the ``internal energy'' $w$ of the system or particle, i.e., the difference between the Galilean total energy and the kinetic energy:
\begin{equation}
w= \frac{\mathcal{C}^{G}}{m}=E^{G}- \frac{\mathbf{p}^2}{2m} \ .
\end{equation}
The quadratic Casimir thus gives the Newtonian ``dispersion relation'' (i.e., the relation between the energy and momentum of a particle in Newtonian mechanics):
\begin{equation}
E^G = w + \frac{\mathbf{p}^2}{2m},
\end{equation}
where $w$ represents the internal energy of the system. For a free structureless particle satisfying the relativistic mass-shell condition $\mathcal{C}=m^2c^2$, with the same mass $m$ entering the rest-energy subtraction, one obtains $w=0$ in the Galilean limit.

The derivation presented in this section highlights how Galilean kinematics emerges as the low-velocity limit of Special Relativity, which can be regarded as a $c$-deformation of Galilean relativity, with $c$ playing the role of an invariant velocity scale\footnote{The algebra (\ref{galilean algebra}) contains a mass-dependent term and reflects the fact that the Galilei algebra is a central extension in the language of Lie algebras~\cite{BacryLeblond}. The reduction of the Poincaré algebra to the Galilei algebra presented in this section is an example of the so-called In{\"o}n{\"u}–Wigner contraction~\cite{InonuWigner}.}.

\subsection{A covariant Hamiltonian formulation of special relativistic particle propagation}
\label{sec: covariant Hamiltonian SR}

The algebraic setting defined in Sec.~\ref{sec: Poincare transformations} can serve as the starting point for a covariant formulation of special-relativistic particle propagation within a Hamiltonian formalism.
As in the standard Hamiltonian formalism, one introduces the phase-space variables $(x^\mu, p_\mu)$, equipped with the canonical Poisson brackets~\footnote{The Poisson brackets satisfy the properties $\{q,p\}=-\{p,q\}$ and $\{f(q),g(p)\}=\frac{\partial f}{\partial q} \frac{\partial g}{\partial p}\{q,p\}$.}
\begin{equation}
\label{Poisson brackets canonical}
\{p_\mu,x^\nu\} = \delta_\mu^\nu \ ,\qquad \text{such that} \quad \{ f, g\} \equiv \frac{\partial f}{\partial p_\mu} \frac{\partial g}{\partial x^\mu} - \frac{\partial g}{\partial p_\mu} \frac{\partial f}{\partial x^\mu} \ .
\end{equation} 
When introducing canonical coordinates, one must pay attention to the Lorentzian signature: as mentioned before, the spatial momentum with a lower index, $p_j$, is the opposite of the corresponding component with an upper index, $p^j$, i.e. $p_j = -p^j$. Consequently, $p_j$ is oriented in the direction opposite to the velocity $v^j=dx^j/dt$, whose orientation coincides with that of $p^j$.

The relations (\ref{Poincaré generators}) and (\ref{Lorentz generators}) then define a \emph{representation} of the Poincar\'e generators in terms of phase-space variables:
\begin{equation}
\label{Poincaré generators representation}
P_\mu \equiv p_\mu\ \,,\qquad  R_j \equiv - \epsilon_{jkl} x^k p_l\, \qquad N_j \equiv - x^0 p_j - x^j p_0 \,.
\end{equation}

The generators act on functions of the phase-space variables through Poisson brackets. Indeed, one can verify that the Poisson brackets among the generators (\ref{Poincaré generators representation}) reproduce exactly the Lie algebra (\ref{Poincare algebra}); in this sense, (\ref{Poincaré generators representation}) provides a representation of the algebra.
Relativistic transformations are generated by Poisson brackets. For instance, the boost evolution of a phase-space function $f$ is given by $\partial_\xi f=\left\{N,f\right\}$, where $\xi$ is the boost parameter (i.e. the rapidity). Similarly, a {\it translation} is generated by $P_\mu\ \equiv p_\mu$ as 
\begin{equation}
{\cal T} = \mathbf{1}  + \chi^\mu \{p_\mu , \cdot \} ,
\end{equation}
where $\mathbf{1}f=f$, $\chi^\mu$ are translation parameters and, due to the canonical symplectic structure, $\{p_\mu,\cdot\} \equiv \partial_\mu $.

The action by Poisson brackets of the generators provides a relativistic interpretation of the Jacobi identities, a further defining property of the Poisson brackets encoded in the relation
\begin{equation}
\{a,\{b,c\}\}+\{b,\{c,a\}\}+\{c,\{a,b\}\}=0 \ .
\end{equation}
If we apply it for instance to the generators $N_j$, $R_k$ and the coordinate $x^\mu$, so that
\begin{equation}
\{\{N_j,R_k\},x^\mu\} + \{\{R_k,x^\mu\},N_j\} + \{\{x^\mu,N_j\},R_k\} = 0 \ ,
\end{equation}
using the antisymmetry property, we can easily recast it as
\begin{equation}
\{\{N_j,R_k\},x^\mu\}= \{N_j,\{R_k,x^\mu\}\} - \{R_k,\{N_j,x^\mu\}\} \ .
\end{equation}
The last relation shows that the action of $\{N_j,R_k\}$ is the commutation of the actions of $N_j$ and $R_k$. It means that the action by Poisson brackets is a representation of the Poincaré algebra (\ref{Poincare algebra}), and we can promote the Lie algebra commutators to the Poisson bracket algebra
\begin{equation}
\begin{gathered}
\{P_\mu,P_\nu\}=0 , 
\qquad \{N_j,P_0\}=P_j,
\qquad \{N_j,P_k\}=\delta_{jk} P_0, \\
 \{R_j,P_0\}=0,\qquad \{R_j,P_k\}=\epsilon_{jkl} P_l,\\
\{R_j,R_k\} = \epsilon_{jkl} R_l \ ,
\qquad
\{R_j,N_k\} = \epsilon_{jkl} N_l \ ,
\qquad
\{N_j,N_k\} = -\epsilon_{jkl} R_l \ .
\end{gathered}
\label{Poincare algebra Poisson}
\end{equation}

The key idea of the covariant formalism is that the mass Casimir of the algebra can be used as a Hamiltonian constraint,
\begin{equation}
\label{Hamiltonian constraint special relativity}
{\cal H} = {\cal C} - m^2c^2 = p_\mu p^\mu -m^2 c^2 \ .
\end{equation}
By imposing the Hamiltonian constraint ${\cal H}=0$, the particle is placed on shell, in the sense that its energy and momentum satisfy the dispersion relation encoded by the mass Casimir (also referred to as the on-shell relation).
The physical motion is generated by ${\cal H}$ with respect to an auxiliary parameter $\tau$, after imposing the constraint ${\cal H}=0$. More precisely, a phase-space function $f$ evolves according to
\begin{equation}
\partial_\tau f=\left\{{\cal H},f\right\}\Big|_{{\cal H}=0} \ .
\end{equation}
By evolving the spacetime coordinates in this way and integrating the equations $\partial_\tau x^\mu = \left\{{\cal H},x^\mu\right\}\Big|_{{\cal H}=0}$, one obtains the particle trajectory in a covariant setting, $x^\mu(\tau)$, where time and space are treated on an equal footing. The parameter $\tau$ parametrizes the trajectory in four-dimensional spacetime, i.e. it is an affine parameter along the worldline. After imposing the Hamiltonian constraint, $\tau$ can be eliminated, yielding the usual three-dimensional trajectory $\mathbf{x}(t)$.

An important aspect of this formalism is that, thanks to the Poisson-bracket structure, the worldlines are manifestly covariant under the action of the symmetry generators.
We will not dwell on this formulation in the special-relativistic case, fascinating though it is. However, we will make direct use of it in the DSR framework, where it becomes indispensable for a consistent description of particle kinematics.
Here we limit ourselves to showing that particle velocities can be obtained rather straightforwardly by observing that
\begin{equation}
\label{coordinate velocity SR}
\mathbf{v}= \frac{d\mathbf{x}(t)}{d t} = \frac{\partial_\tau \mathbf{x}}{\partial_\tau {t}}\Big|_{{\cal H}=0} = \frac{\{{\cal H},\mathbf{x}\}}{\{{\cal H},t\}} \Big|_{{\cal H}=0} \ .
\end{equation}

The relation with the wave velocity (\ref{wave_velocity_massive}) can be obtained noticing that, if ${\cal H}=0$,
\begin{equation}
0 = d{\cal H} = \frac{\partial {\cal H}}{\partial p_0} d p_0 + \frac{\partial {\cal H}}{\partial p_j} d p_j 
\end{equation}
so that, using the canonical brackets (\ref{Poisson brackets canonical}),
\begin{equation}
\frac{d p_0}{dp_j}\Big|_{{\cal H}=0} = - \frac{\partial {\cal H}/\partial p_j}{\partial {\cal H}/\partial p_0} \Big|_{{\cal H}=0} = - \frac{\{{\cal H}, x^j\}}{\{{\cal H},x^0\}} \Big|_{{\cal H}=0} 
\end{equation}
Comparing the last expression with (\ref{coordinate velocity SR}), considering that $x^0=ct$, $E=p_0 c$, and $p^j=-p_j$, one can write
\begin{equation}
v^j = \frac{dx^j(t)}{dt} = - c \frac{d p_0}{d p_j}\Big|_{{\cal H}=0} = \frac{d E(\mathbf{p})}{d p^j}  \ ,
\label{coord_wave_velocity_SR}
\end{equation}
yielding again (\ref{wave_velocity_massive}) for the velocity of a special-relativistic particle.

This shows that, at least in special relativity, the coordinate definition of velocity and the group definition of velocity, given respectively by (\ref{coordinate velocity SR}) and (\ref{wave_velocity_massive}), coincide. We will see that this feature, which is almost taken for granted in special relativity, must be treated with considerably greater care in the DSR framework.

\newpage

\begin{examplebox}{\hypertarget{ex: SR disp invariance}{1} — SR dispersion relation is invariant under Lorentz boosts}
\textbf{Problem.} Starting from the Lorentz transformation for spacetime coordinates (boost along the $x$ axis) derive the transformation laws for energy and momentum of a particle and show explicitly that $E^2-\mathbf{p}^2=m^2$ is invariant, {where we have set $c=1$ for simplicity.}

\textbf{Solution.} A Lorentz boost by velocity $v=|\mathbf{v}|$ along $x$, i.e. $\mathbf{v}=(v,0,0)$, acts on four-momentum $p^\mu=(E,\mathbf{p})$, where $\mathbf{p}=(p_x,p_y,p_z)$, as
\[
\begin{pmatrix} E' \\ p_x' \end{pmatrix}
=
\begin{pmatrix}
\gamma & -\gamma v\\
-\gamma v & \gamma
\end{pmatrix}
\begin{pmatrix} E \\ p_x \end{pmatrix},
\qquad p_y'=p_y,\; p_z'=p_z,
\]
where $\gamma=1/\sqrt{1-v^2}$. Explicitly,
\[
E'=\gamma(E-v p_x),\qquad p_x'=\gamma(p_x-vE).
\]
The squared invariant in the primed frame is
\begin{align*}
E'^2-\mathbf{p}'^2 &= E'^2-(p_x'^2+p_y'^2+p_z'^2) \\
&= \gamma^2(E-vp_x)^2 - \gamma^2(p_x-vE)^2 - p_y^2-p_z^2 \\
&= \gamma^2\big[(E-vp_x)^2-(p_x-vE)^2\big] - p_y^2-p_z^2 \\
&= \gamma^2\big[(E^2-2Evp_x+v^2p_x^2)-(p_x^2-2Evp_x+v^2E^2)\big] - p_y^2-p_z^2 \\
&= \gamma^2\big[E^2 - v^2 E^2 - p_x^2 + v^2 p_x^2\big] - p_y^2-p_z^2 \\
&= \gamma^2(1-v^2)(E^2-p_x^2) - p_y^2-p_z^2.
\end{align*}
Using $\gamma^2(1-v^2)=1$, we get
\[
E'^2-\mathbf{p}'^2 = E^2 - (p_x^2+p_y^2+p_z^2) = E^2 - \mathbf{p}^2.
\]
Thus the mass shell relation $E^2-\mathbf{p}^2=m^2$ is invariant under Lorentz boosts, as required.
\end{examplebox}

\begin{examplebox}{\hypertarget{ex: SR disp Galilei}{2} --- SR dispersion relation is not invariant under Galilean boosts}
\label{ex SR disp Galilei}
\textbf{Problem.} 
Show that, under a Galilean boost, the energy and momentum of a photon transform as
\begin{equation}
E' = E - \mathbf{v}\cdot\mathbf{p}, 
\qquad
\mathbf{p}' = \mathbf{p},
\label{eq:ex1_galilean_boost}
\end{equation}
(where $\mathbf{v}$ is the relative velocity between two inertial observers).

Use this result to show that the dispersion relation for electromagnetic waves, which follows from Maxwell's equations,
\begin{equation}
\frac{E^{2}}{c^{2}}-\mathbf{p}^{2}=0,
\label{eq:ex1_dispersion_maxwell}
\end{equation}
is \emph{not} invariant under Galilean boosts.

In particular, show that in the boosted frame it becomes
\begin{equation}
\frac{E'^{2}}{c^{2}}-\mathbf{p}'^{2}
+2\,\frac{\mathbf{v}\cdot\mathbf{p}'}{c^{2}}\,E'
+\frac{(\mathbf{v}\cdot\mathbf{p}')^{2}}{c^{2}}
=0 .
\label{eq:ex1_dispersion_galilean}
\end{equation}

What is the implication of this result for the relativity principle?

\vspace{0.5cm}

\textbf{Solution.} 
Under a Galilean boost, the Galilean energy and the momentum transform as
\begin{equation}
E^{G'} = E^{G} - \mathbf{v}\cdot\mathbf{p} + \frac{1}{2}m\mathbf{v}^{2} \ , \qquad \mathbf{p}' = \mathbf{p} - m\mathbf{v} \ .
\end{equation}
It follows that the SR energy $E$, which is connected to $E^G$ as $E = E^G +m c^2$, transforms in the same way under a Galilean boost:
\begin{equation}
E' = E - \mathbf{v}\cdot\mathbf{p} + \frac{1}{2}m\mathbf{v}^{2} \ ,
\end{equation}
and, for a photon with $m=0$,
\begin{equation}
E' = E - \mathbf{v}\cdot\mathbf{p} \ , \qquad \mathbf{p}' = \mathbf{p} \ . 
\end{equation}
Substitute $E=E' + \mathbf{v}\cdot \mathbf{p}$ with $\mathbf{p}=\mathbf{p}'$ into the dispersion relation \eqref{eq:ex1_dispersion_maxwell} to obtain
\begin{equation}
    \frac{\left(E' + \mathbf{v} \cdot \mathbf{p}' \right)^2}{c^2}- \mathbf{p}'^2=0.
\end{equation}
Expanding the square yields
\begin{equation}
\frac{E'^{2}}{c^{2}}-\mathbf{p}'^{2}
+2\,\frac{\mathbf{v}\cdot\mathbf{p}'}{c^{2}}\,E'
+\frac{(\mathbf{v}\cdot\mathbf{p}')^{2}}{c^{2}}
=0 ,
\end{equation}
which shows that the dispersion relation acquires additional terms depending on the relative velocity $\mathbf{v}$. These extra terms imply that the speed of light would depend on the motion of the observer: an inertial observer could, in principle, detect its velocity relative to the hypothetical luminiferous aether by measuring the propagation of light. Therefore, Galilean relativity is incompatible with  Maxwell electrodynamics, since the speed of light would not be the same for all inertial observers.
\end{examplebox}

\begin{examplebox}{\hypertarget{ex: Galilei Casimir}{3} — Galilean Casimir and invariance under Galilean boosts}

\textbf{Problem.}  
In Galilean relativity, consider the invariant quantity obtained by dividing the quadratic Galilean Casimir by the mass $m>0$
\[
w= \frac{\mathcal{C}^{G}}{m}=E^{G}- \frac{\mathbf{p}^2}{2m},
\]
where $E^{G}$ denotes the total (nonrelativistic) energy of a particle of mass $m$, and $\mathbf{p}$ its momentum.

\begin{enumerate}
\item Starting from the Galilean boost transformations between two inertial frames in relative velocity $\mathbf{v}$,
\[
t' = t, 
\qquad 
\mathbf{x}' = \mathbf{x} - \mathbf{v} t,
\]
derive how velocity, momentum, and total energy transform under the boost. Show explicitly that the combination
\[
E^{G} - \frac{\mathbf{p}^{2}}{2m}
\]
is invariant under Galilean boosts.

\item Explain the physical meaning of this invariant and compare it with the role played by the relativistic mass Casimir
\[
\mathcal{C} = \frac{E^{2}}{c^{2}} - \mathbf{p}^{2}
\]
in special relativity.
\end{enumerate}

\textbf{Solution.}  
Under a Galilean boost with relative velocity $\mathbf{v}$,
\[
\mathbf{x}' = \mathbf{x} - \mathbf{v}t, 
\qquad t' = t,
\]
so velocities transform as
\[
\mathbf{u}' = \frac{d\mathbf{x}'}{dt'} = \mathbf{u} - \mathbf{v}.
\]

Momentum therefore transforms as
\[
\mathbf{p}' = m\mathbf{u}' = \mathbf{p} - m\mathbf{v}.
\]

The total nonrelativistic energy is
\[
E^{G} = \frac{\mathbf{p}^{2}}{2m} + w,
\]
where $w$ is the internal energy (rest-frame energy).

In the boosted frame,
\[
E^{G'} = \frac{\mathbf{p}'^{2}}{2m} + w.
\]

\end{examplebox}

\begin{examplebox}{3 — Galilean Casimir and invariance under Galilean boosts}

Substituting $\mathbf{p}' = \mathbf{p} - m\mathbf{v}$,
\[
E^{G'} = \frac{1}{2m}(\mathbf{p} - m\mathbf{v})^{2} + w
= \frac{\mathbf{p}^{2}}{2m} - \mathbf{v}\cdot\mathbf{p} + \frac{1}{2}m\mathbf{v}^{2} + w.
\]

Now compute the combination
\[
E^{G'} - \frac{\mathbf{p}'^{2}}{2m}
= \left(\frac{\mathbf{p}'^{2}}{2m} + w\right) - \frac{\mathbf{p}'^{2}}{2m}
= w.
\]

Since in the original frame
\[
E^{G} - \frac{\mathbf{p}^{2}}{2m} = w,
\]
we conclude that
\[
E^{G'} - \frac{\mathbf{p}'^{2}}{2m}
= E^{G} - \frac{\mathbf{p}^{2}}{2m}.
\]

Thus, the quantity
\[
w=\frac{\mathcal{C}^{G}}{m} = E^{G} - \frac{\mathbf{p}^{2}}{2m}
\]
is invariant under Galilean boosts.

\medskip

\textbf{Interpretation.}  
This invariant represents the internal (rest-frame) energy of the system and corresponds to the quadratic Galilean Casimir divided by the mass, in analogy with the relativistic mass Casimir
\[
\mathcal{C} = \frac{E^{2}}{c^{2}} - \mathbf{p}^{2},
\]
which is invariant under Lorentz transformations.

Hence, just as the relativistic dispersion relation expresses the invariance of mass under Lorentz symmetry, the Galilean Casimir expresses the invariance of internal energy under Galilean symmetry.
\end{examplebox}

\section{Lorentz Invariance Violation and Deformed Special Relativity}

\subsection{A Planck-scale modified dispersion relation}

Let us come back to the hypothesis of a QST, and to the possibility of in-vacuo dispersion.
From the discussion of sec.~\ref{sec: dispersion relation}, it is clear that, if the speed of a photon is modified as in (\ref{energy-dependent speed}), the relativistic dispersion relation (\ref{Maxwell equations}), or (\ref{massless dispersion}) must be modified accordingly.
At the leading order in the Planckian correction, a modified wave equation producing the energy-dependent speed of light (\ref{energy-dependent speed}) takes the form
\begin{equation}
\left(\frac{1}{c^2} \partial_t^2 - \nabla^2 + \frac{\zeta}{E_P} i \hbar \partial_t \nabla^2 {+ \frac{m^2 c^2}{\hbar ^2}} \right) \phi\left(\mathbf{x},t\right) =0 .
\label{modified wave equation}
\end{equation}
In terms of the energy and momentum of the photon, it implies the \emph{modified dispersion relation}
\begin{equation}
\frac{E^2}{c^2} - \mathbf{p}^2 + \frac{\zeta}{E_P} E \mathbf{p}^2 = m^2 c^2 \ .
\label{modified dispersion relation}
\end{equation}
Indeed, the last expression, when $m=0$, results in a modified on-shell relation between the energy and momentum of a photon which, at first order in $E/E_P$, becomes
\begin{equation}
E(\mathbf{p}) \simeq c |\mathbf{p}| \left(1-\frac{\zeta c}{2E_P} |\mathbf{p}|\right) \ ,
\end{equation}
leading to the wave velocity (\ref{energy-dependent speed}):
\begin{equation}
|\mathbf{v}_{\text{ph}}| = \frac{\partial E(\mathbf{p})}{\partial |\mathbf{p}|} \simeq c\left(1 - \zeta \frac{E}{E_P}\right)   \ .
\label{energy dependent speed}
\end{equation}

\subsection{Two alternative scenarios: violation vs. deformation of relativity}

Neither the modified wave equation (\ref{modified wave equation}) nor the modified dispersion relation (\ref{modified dispersion relation}) are invariant under the standard special relativistic Poincar\'e transformations described in sec.~\ref{sec: Poincare transformations}. In particular, it can be shown that they are not invariant under standard Lorentz transformations (see Exercise \hyperlink{ex: LIV  preferred frame}{4}).
This raises a conceptual problem:
how should measurements performed by different inertial observers be related if the dispersion relation is modified?
The hypothesis that the energy and momentum of a particle are described by a modified dispersion relation of the kind (\ref{modified dispersion relation}) leads to two alternative scenarios:

\begin{itemize}
    \item 
The laws of transformation between inertial frames are assumed to remain the standard Poincar\'e transformations.
In this case, the modified dispersion relation (\ref{modified dispersion relation}) and the corresponding law of propagation (\ref{energy dependent speed}) hold only for a preferred class of observers.
These observers can be identified as those at rest with respect to a preferred frame~\footnote{A natural assumption quite common at least in the earlier LIV literature is to associate it with the cosmic microwave background rest frame.}, often referred to as a \emph{quantum-gravity aether}.
In other inertial frames, the relation transforms according to the standard special-relativistic transformations, so Eq. (\ref{modified dispersion relation}) does not hold universally.
Lorentz invariance (and more generally Poincar\'e invariance) is therefore broken at the Planck scale. This is the so-called \emph{Lorentz Invariance Violation (LIV) scenario}~\cite{MattinglyReview,JacobsonLiberatiMattingly2006,liberati2013}.

\item
Alternatively, one may assume that \emph{the laws of transformation between inertial frames are} themselves modified, or \emph{deformed}, so that the modified dispersion relation (\ref{modified dispersion relation}) (as well as the propagation law (\ref{energy dependent speed})) takes the same form for all inertial observers.
In this scenario, the modified dispersion relation (\ref{modified dispersion relation}) is an observer-independent law, and the relativity principle is preserved even in the presence of a second invariant scale besides the speed of light $c$, i.e. the (inverse-) energy scale $\ell=\zeta c/E_P$.
%In this scenario both the speed of light $c$ and the scale $\ell = \zeta/E_P$ are relativistic invariants.
This framework is known as \emph{DSR: Doubly Special Relativity} (or \emph{Deformed Special Relativity} for some authors)\footnote{The DSR framework was first proposed in~\cite{gacIJMPD2002} by G.~Amelino-Camelia. It was then followed by a series of works~\cite{gacPLB2001,kowalskiPLB2002,magueijosmolinPRD2003} implementing the DSR scenario with different models.}.

\end{itemize}

As we will discuss in the following sections, in certain settings the two approaches can yield a similar, or in some cases, practically indistinguishable phenomenology, while in other regimes their predictions differ significantly.
Before moving on to analyze these observational consequences in detail, let us examine the implementation of the two approaches in more depth, with particular attention to the DSR formalism.

\subsection{Quantum spacetime as a non relativistic medium -- the quantum gravity aether}

Formalisms in which a modified dispersion relation like (\ref{modified dispersion relation}) emerges in a LIV scenario, where the relativity principle is broken, can be even rather sophisticated, as for instance in the approaches based on ``Standard Model Extensions''~\cite{ColladayKosteleckySME,JacobsonLiberatiMattingly2006}.
However, from a relativistic perspective, the hypothesis of LIV does not require a particularly elaborate formulation, and its implementation is, in fact, quite straightforward.
The idea underlying LIV is that a modified dispersion relation, such as the one expressed in (\ref{modified dispersion relation}), holds true in a specific reference frame (the ``quantum gravity ether''). The relativistic transformations are the standard ones from special relativity, namely, the Poincaré transformations (\ref{Poincare transformation}); consequently, for inertial observers in motion relative to the quantum gravity ether, the dispersion relation will take on a different form.
From a relativistic perspective, nothing more needs to be added.

The consequence of this rather simplistic approach is still quite severe, since, in principle, it implies that an inertial observer could determine its state of motion with respect to the QG aether by considering the collection of measurements of momenta and energies of different particles, and that the scale $\liv$ characterizing the QST depends on the state of motion of the observer with respect to the QG aether\footnote{We denote as $\liv$ the LIV parameter corresponding to the QST scale, $\liv=\zeta c/E_P$, in the preferred, ``quantum gravity aether'', frame.}, in clear contrast with the principle of relativity.
As a result, the LIV scenario can have rather virulent phenomenological implications, as the LIV hypothesis of a quantum gravity aether could be falsified by indirect observations of several processes that violate the relativistic postulates.
We will come back to this point in the following section with some illustrative examples, comparing it to the DSR description of the same physical situations.

\subsection{A Planck-scale deformed algebra of relativistic symmetries}
%\subsection{An algebra for the Planck-scale deformed relativistic symmetries}
\label{sec: DSR algebra}

Let us now move on to analyze the DSR scenario, the construction of which, from a relativistic point of view, requires a much greater effort~\cite{gacIJMPD2002,gacPLB2001,kowalskiPLB2002,magueijosmolinPRD2003}.

As we have seen in section~\ref{sec: Poincare transformations}, and particularly at the end of Sec.~\ref{sec: dispersion relation}, there is a correspondence between the dispersion relation that links a particle's energy and momentum and the mass-Casimir invariant of the relativistic symmetry algebra (in the case of special relativity, the Poincar\'e algebra). It follows, by the same line of reasoning, that, if the modified dispersion relation (\ref{modified dispersion relation}) is a relativistic invariant, it must correspond to the Casimir invariant of an algebra that, at the Planck scale, constitutes a \emph{deformation} of the Poincaré algebra.
In other words, the relativistic transformations 
that connect the coordinates of two inertial observers are described by a \emph{Planck-scale deformed algebra} of which the relation (\ref{modified dispersion relation}) is an invariant Casimir.

An example of a deformed symmetry algebra that allows an invariant Casimir of the form (\ref{modified dispersion relation}), that has been studied extensively in the DSR context, both for its conceptual and phenomenological relevance, is the one of the so-called $\kappa$-Poincar\'e algebra~\cite{lukierskiFirst,majidRuegg,kowalskiPLB2002}. At leading order in the Planck scale deformation parameter $\ell=\zeta c/E_P$, it can be written as\footnote{For convenience of notation, here and in the following we denote the time generator $P_0$ with the same symbol of the energy $E/c$, corresponding more precisely to the conserved charge associated to the time translation symmetry.}
\begin{equation}
\begin{gathered}
[E,P_j]=0 , 
\qquad [P_j,P_k]=0 
\qquad [R_j,E]=0,
\qquad [R_j,P_k]=\epsilon_{jkl} P_l, \\
[R_j,R_k]=\epsilon_{jkl} R_l,\qquad [R_j,N_k] = \epsilon_{jkl} N_l,\qquad [N_j,N_k] = -\epsilon_{jkl} R_l\\
\qquad [N_j,E] = c P_j,
\qquad [N_j,P_k] = \delta_{jk} \left( \frac{E}{c}+\frac{\ell}{c^2}E^2 - \frac{\ell}{2}\mathbf{P}^2 \right) + \ell P_j P_k \ .
\end{gathered}
\label{k-Poincare algebra leading order}
\end{equation}

The algebra (\ref{k-Poincare algebra leading order}) is nonlinear in the translation generators $E$ and $\mathbf{P}$ and, for this reason, it is not an ordinary Lie algebra.
Describing this type of symmetry algebra requires a richer mathematical formalism, which is realized within the framework of so-called Hopf algebras, or quantum groups \cite{MajidFoundations}.
In the language of symmetry deformation introduced in Sec.~\ref{sec: Galilean limit}, we can understand the algebra (\ref{k-Poincare algebra leading order}) as an $\ell$-deformation of the Poincaré algebra (\ref{Poincare algebra}).
The brackets (\ref{k-Poincare algebra leading order}) represent only a leading order description of the $\kappa$-Poincar\'e algebra. A complete description, at all orders in the deformation parameter, is given in Appendix~\ref{sec: k-Poincaré}.

The parameter $\ell$, the deformation parameter, has the dimensions of the inverse of a momentum. The invariant mass-Casimir of the algebra (\ref{k-Poincare algebra leading order}) is, at leading order in $\ell$,
\begin{equation}
{\cal C} = \frac{E^2}{c^2} - \mathbf{P}^2 + \ell \frac{E}{c} \mathbf{P}^2\ .
\label{k-Poincaré Casimir leading order}
\end{equation}
Consequently, by identifying
\begin{equation}
\ell = \frac{\zeta c}{E_P} \,,
\end{equation}
the Casimir (\ref{k-Poincaré Casimir leading order}) coincides with the modified dispersion relation (\ref{modified dispersion relation}).
The results obtained in Sec.~\ref{sec: Poincare transformations} for the special relativistic case suggest that we can adopt~(\ref{k-Poincare algebra leading order}) as the algebra of the generators of relativistic symmetries for a scenario in which the dispersion relation is modified at the Planck scale according to~(\ref{modified dispersion relation}).
In other words, if $E$, $P_j$, $N_j$, and $R_j$ describe, respectively, the generators of time translations, spatial translations, boosts, and rotations that connect inertial observers, and if these generators satisfy the relations (\ref{k-Poincare algebra leading order}), then all inertial observers will agree on the form of the dispersion relation (\ref{modified dispersion relation}). If each of them collects their own measurements of energies and momenta for particles with different masses, they will all describe the same dispersion relation (\ref{modified dispersion relation}).
Consequently, if, starting from their own measurements, they estimate the scale $\ell$ (i.e. the parameter $\zeta$) at which the effect manifests itself (that is, the scale that characterizes the minimum length in QST) they will obtain the same value.
In this sense, and contrary to what occurs in the case of LIV, in the DSR scenario the quantity $\ell$ takes on the role of a relativistically invariant scale.

The generators~(\ref{k-Poincare algebra leading order}) and the mass Casimir~(\ref{k-Poincaré Casimir leading order}) can be used to construct a Hamiltonian framework for studying particle kinematics in a DSR scenario, following the same procedure outlined in the special-relativistic case (see Sec. \ref{sec: covariant Hamiltonian SR}).
This formalism will be used extensively in the following sections to analyze particle propagation in the DSR framework.

We now turn to analyze some phenomenological consequences of Planck-scale modifications to relativistic kinematics. We will focus on two classes of effects, often considered potential observational signatures of deviations from Special Relativity suggested by quantum gravity. 
The first, which we will address in the following section, concerns modifications to reaction thresholds in processes involving high-energy particles \cite{MattinglyReview,gacLivingReview,JacobsonLiberatiMattingly2006}.
The second concerns energy-dependent propagation effects, which manifest as delays in the arrival times of ultra-relativistic particles emitted by distant astrophysical sources \cite{gacNATURE1998,gacLivingReview,COSTreview}; this will be the subject of sections \ref{sec: invacuo} and \ref{sec: expanding ST}.
Both effects emerge naturally in scenarios characterized by modified dispersion relations, but their detailed manifestation depends crucially on whether Lorentz symmetry is violated (LIV) or deformed (DSR).

\begin{examplebox}{\hypertarget{ex: LIV preferred frame}{4} --- LIV and a preferred frame}

\textbf{Problem.} Using the fact that, under an infinitesimal Lorentz boost, the energy and momentum of a photon transform as
\begin{equation}
E' = E + \boldsymbol{\xi}\cdot\mathbf{p},
\qquad
\mathbf{p}' = \mathbf{p} + \boldsymbol{\xi}\,E ,
\label{eq:ex2_lorentz_boost}
\end{equation}
where $\boldsymbol{\xi}$ is the boost parameter (to leading order related to the relative velocity by $\boldsymbol{\xi}\simeq \mathbf{v}/c$), show that the Planck-scale modified dispersion relation
\begin{equation}
    E^{2}-\mathbf{p}^{2}+\liv\,E\,\mathbf{p}^{2}=0 ,
\label{eq:ex2_liv_dispersion}
\end{equation}
is \emph{not} invariant under Lorentz boosts. Work at leading order both in $\boldsymbol{\xi}$ and in $\liv$, and use the
approximate relation
\begin{equation}
E = |\mathbf{p}| + \mathcal{O}\left(\liv |\mathbf{p}|^{2} \right) .
\label{eq:ex2_approx_energy}
\end{equation}

Show that, in the boosted frame, the dispersion relation takes the form
\begin{equation}
E'^{2}-\mathbf{p}'^{2}
+\liv\left(1 - 3\,\boldsymbol{\xi}\cdot\hat{\mathbf{p}}'\right)
E'\,\mathbf{p}'^{2}
=0 ,
\label{eq:ex2_liv_boosted}
\end{equation}
where $\hat{\mathbf{p}}'=\mathbf{p}'/|\mathbf{p}'|$. What is the implication of this result for the relativity principle?

\vspace{0.5cm}

\textbf{Solution.} Inverting the infinitesimal boost \eqref{eq:ex2_lorentz_boost} to linear order in $\boldsymbol{\xi}$ gives 
\begin{equation}
    E=E'- \boldsymbol{\xi} \cdot \mathbf{p} =  E' - \boldsymbol{\xi} \cdot \mathbf{p}' + \mathcal{O}\left(\xi^2 \right), \qquad \mathbf{p}=\mathbf{p'}-\boldsymbol{\xi} E = \mathbf{p}'-\boldsymbol{\xi} E' + \mathcal{O} \left( \xi^2 \right).
\end{equation}
Substituting into the modified dispersion relation \eqref{eq:ex2_liv_dispersion} yields
\begin{equation}
    \left( E'- \boldsymbol{\xi} \cdot \mathbf{p}' \right)^2 - \left(\mathbf{p'}-\boldsymbol{\xi} E' \right)^2 + \liv  \left( E'- \boldsymbol{\xi} \cdot \mathbf{p}' \right)\left( \mathbf{p'}-\boldsymbol{\xi} E' \right)^2=0.
\end{equation}
Expanding the first two terms to linear order in $\xi$ leads to
\begin{equation}
\begin{aligned}
      \left( E'- \boldsymbol{\xi} \cdot \mathbf{p}' \right)^2 - \left(\mathbf{p'}-\boldsymbol{\xi} E' \right)^2 &= E'^2 - 2E' \left( \boldsymbol{\xi} \cdot \mathbf{p}' \right) - \left(\mathbf{p}'^2 - 2E' \left( \boldsymbol{\xi} \cdot \mathbf{p} ' \right) \right) + \mathcal{O} \left( \xi^2 \right),\\
      &=E'^2 - \mathbf{p}'^2 + \mathcal{O} \left(\xi^2 \right).
\end{aligned}
\end{equation}

\end{examplebox}

\begin{examplebox}{4 --- LIV and a preferred frame}

For the linear term in $\liv$, keeping the linear terms in $\xi$, we obtain
\begin{equation}
\begin{aligned}
    \liv  \left( E'- \boldsymbol{\xi} \cdot \mathbf{p}' \right)\left( \mathbf{p'}-\boldsymbol{\xi} E' \right)^2&=\liv \left( E'- \boldsymbol{\xi} \cdot \mathbf{p}' \right) \left( \mathbf{p}'^2 -2E' \left(\mathbf{p}' \cdot \boldsymbol{\xi} \right) \right) + \mathcal{O} \left( \xi^2 \right)\\
    %&= \liv  \left( E' \mathbf{p}'^2 - 2 E'^2 \left(\mathbf{p}' \cdot \boldsymbol{\xi} \right)-  \left(\boldsymbol{\xi} \cdot \mathbf{p}' \right) \mathbf{p}'^2  \right) + \mathcal{O} \left( \xi^2 \right)\\
    &= \liv \left(E' \mathbf{p}'^2 - \left(\boldsymbol{\xi} \cdot \mathbf{p}' \right) \left( 2E'^2 + \mathbf{p}'^2 \right) \right)  + \mathcal{O} \left( \xi^2 \right)\\
    &=\liv \left( 1 -3 \left( \boldsymbol{\xi} \cdot \hat{\mathbf{p}}' \right) \right) E' \mathbf{p}'^2,
\end{aligned}
\end{equation}
where in the last step we used $E' \simeq |\mathbf{p}'|$ to linear order in $\liv$, and the definition $\hat{\mathbf{p}}':=\frac{\mathbf{p}'}{| \mathbf{p}'|}$. Thus, the boosted modified dispersion relation becomes
\begin{equation}
E'^{2}-\mathbf{p}'^{2}
+\liv\left(1-3\,\boldsymbol{\xi}\cdot\hat{\mathbf{p}}'\right)
E'\,\mathbf{p}'^{2}
=0 .
\end{equation}

The modified dispersion relation has the form\eqref{eq:ex2_liv_dispersion} only for a special class of inertial observers (which we can consider to be those ``at rest with respect to the quantum gravity aether''). Therefore, an inertial observer could determine its state of motion relative to the QG aether, encoded in the value of the parameter ${\bm \xi}$, by means of optical measurements (e.g. collecting the values of energy and momentum of photons with different energy).

\end{examplebox}

\section{Threshold anomalies in LIV and DSR}

Reaction thresholds are sensitive probes of relativistic kinematics, as they depend on the interplay between dispersion relations and energy-momentum conservation. 
In Special Relativity, threshold conditions are frame independent and sharply defined. In LIV scenarios, modified dispersion relations are typically introduced without modifying standard (linear) energy-momentum conservation. This mismatch generally leads to frame-dependent shifts in kinematic thresholds, known as threshold anomalies.

We will focus here on a typical example: the possibility of photon decay $\gamma \rightarrow e^+ + e^-$, a process forbidden in Special Relativity, where the photon is stable.
Other processes typically discussed in the literature include photon--photon pair production or pion production by ultra-high-energy cosmic rays, which are commonly used in astrophysical tests of Lorentz symmetry, providing for instance shifts in the Greisen–Zatsepin–Kuzmin (GZK) cutoff for cosmic rays, or potential alteration of the transparency of the universe to TeV gamma rays.
Because these effects can be significant even for Planck-suppressed corrections, they provide strong observational constraints on LIV scenarios.
We refer to the literature~\cite{MattinglyReview,JacobsonLiberatiMattingly2006,liberati2013,gacLivingReview} for the details of the different cases.

In DSR, the situation is qualitatively different. Although dispersion relations are modified, the conservation laws for energy and momentum are simultaneously deformed in a correlated, non linear way, to ensure the validity of the relativity principle~\cite{gacIJMPD2002,gacGoldenRule}. As a result, reaction thresholds that are not present in special relativity due to their frame dependence are still not allowed in DSR, while those that are allowed in special relativity are at most only mildly modified \cite{gacLivingReview}.

\subsection{Photon decay in LIV}

To illustrate these ideas explicitly, consider a process \emph{forbidden in Special Relativity}: the decay of a photon into an electron--positron pair,
%As an illustrative example, consider a process which is not allowed in special relativity, such as the decay of a photon into an electron--positron pair,
\begin{equation}
    \gamma \rightarrow e^{+} + e^{-}.
\end{equation}

Let us first consider how this process is described in a LIV scenario. We work at leading order in the violation scale $\liv$, and, for simplicity, in units with $c = 1$.
We start from a modified dispersion relation of the form (\ref{modified dispersion relation}), i.e. 
\begin{equation}
\label{modified dispersion threshold}
m^2 = E^2 - \mathbf{p}^2 + \liv E \mathbf{p}^2 + \mathcal{O} ((\liv ^2 E^4)) .
\end{equation}
In the LIV scenario, the energy--momentum conservation assumes the standard special relativistic law 
\begin{equation}
\label{conservation law}
    E_\gamma = E_{+} + E_{-},
    \qquad
    \mathbf{p}_\gamma = \mathbf{p}_{+} + \mathbf{p}_{-}.
\end{equation}
Squaring the momentum conservation law, one finds
\begin{equation}
    \mathbf{p}_\gamma^2 = \mathbf{p}_{+}^2 + \mathbf{p}_{-}^2 + 2 |\mathbf{p}_{+}|\,|\mathbf{p}_{-}| \cos\theta ,
\end{equation}
where $\theta$ is the angle between the outgoing momenta.
We thus obtain a formula for the cosine between the outgoing particles:
\begin{equation}
\label{cosine LIV}
\cos \theta = \frac{\mathbf{p}_{\gamma}^2 - \mathbf{p}_{+}^2 - \mathbf{p}_{-}^2}{2 |\mathbf{p}_{+}| \, |\mathbf{p}_{-}|} \ .
\end{equation}
We first notice that, using the modified dispersion law (\ref{modified dispersion threshold}) for the photon (which is massless), we get\footnote{\label{footnote approximation}Here and in the following we make repeated use of the leading order approximation in $\liv E$, so that for instance expressions of the type $1/(1\pm\liv E) = 1 \mp \liv E + \mathcal{O} ((\liv E)^2) \simeq 1 \mp \liv E $, or $\sqrt{1+\liv E}\simeq 1+\tfrac{1}{2}\liv E$, hold, as can be easily seen by standard Taylor expansion.} 
\begin{equation}
\mathbf{p}_{\gamma}^2 \simeq E_\gamma^2 + \liv E_\gamma^3 = E_+^2 + E_-^2+2E_+ E_- + \liv E_\gamma^3,
\end{equation}
where we also used the conservation law (\ref{conservation law}).
Using now (\ref{modified dispersion threshold}) for the electron and the positron, and summing them, we can also write
\begin{equation}
    E_{+}^2+E_{-}^2- \mathbf{p}_{+}^2 - \mathbf{p}_{-}^2 + \liv E_{+} \mathbf{p}_{+}^2 + \liv E_{-} \mathbf{p}_{-}^2 \simeq 2m_e^2.
\end{equation}
Considering these last two equations, we can rewrite the numerator of the r.h.s. of (\ref{cosine LIV}) as
\begin{equation}
2E_+ E_- + 2 m_e^2 + \liv E_\gamma^3 - \liv E_{+} \mathbf{p}_{+}^2 - \liv E_{-} \mathbf{p}_{-}^2 \ .
\end{equation}
For the denominator, using the dispersion relation (\ref{modified dispersion threshold}) for the electron or the positron, one can write
\begin{equation}
|\mathbf{p}_{\pm}| \simeq  \frac{\sqrt{E_{\pm}^2 -m_{e}^2}}{\sqrt{1- \liv E_{\pm}}}
\simeq \sqrt{E_{\pm}^2 -m_{e}^2} \left(1 + \tfrac{1}{2}\liv E_{\pm} \right) \ .
\end{equation}
Then, Eq. (\ref{cosine LIV}) can be rewritten as
\begin{equation}
\begin{split}
\cos \theta & \simeq \frac{2E_+ E_- + 2 m_e^2 + \liv \left( E_\gamma^3 - E_{+} \mathbf{p}_{+}^2 - E_{-}\mathbf{p}_{-}^2\right) }
{2 \sqrt{E_{+}^2 -m_{e}^2} \sqrt{E_{-}^2 -m_{e}^2} \left(1 + \tfrac{1}{2}\liv E_{+} + \tfrac{1}{2}\liv E_{-} \right) }  
\\ & \simeq
\frac{2E_+ E_- + 2 m_e^2 + \liv \left( E_\gamma^3 - E_{+} \mathbf{p}_{+}^2 - E_{-} \mathbf{p}_{-}^2 - E_{+}^2E_{-} - E_{+}E_{-}^2 - E_{+} m_e^2 -  E_{-} m_e^2 \right) }
{2 \sqrt{E_{+}^2 -m_{e}^2} \sqrt{E_{-}^2 -m_{e}^2}} \ ,
\end{split}
\end{equation}
where we used standard techniques to approximate to leading order in powers of $\liv E_\pm$ (see footnote~\footref{footnote approximation}). Considering that $\mathbf{p}_\pm^2+m_e^2 = E_\pm^2 + \mathcal{O}(\liv E_\pm {^3})$, and that $E_\gamma=E_++E_-$, the last expression simplifies to
\begin{equation}
\cos \theta \simeq 
\frac{E_+ E_- + m_e^2 + \liv \left( E_{+}^2E_{-} +E_{+}E_{-}^2 \right) }
{\sqrt{E_{+}^2 -m_{e}^2} \sqrt{E_{-}^2 -m_{e}^2}}
\ ,
\end{equation}

When $\liv=0$, i.e. in absence of LIV, the last expression is always strictly bigger than one, so that there are no values of $\theta$ (not even $\theta=0$) for which the relation is satisfied, indicating that the process is never allowed: in standard special relativity the photon is stable.
When a LIV term is present, however, there may be some values of the energies for which the cosine is smaller than 1, ``opening'' an angle $\theta$ between the outgoing particles.

In order to understand better this effect, let us assume now that all the particles involved have very high energies with respect to their rest mass, i.e. they are ultra-relativistic. 
This means that we work within the range of energies such that $m_e \ll (E_\pm, E_\gamma) \ll E_P$, where $m_e$ is the mass of the electron or the positron.
We will see shortly that this approximation is sufficient to reveal the presence of an anomalous threshold due to LIV effects.
Within this approximation, the terms in the denominator become
\begin{equation}
\sqrt{E_{\pm}^2 -m_{e}^2} \simeq 
E_{\pm} \left(1 - \frac{m_{e}^2}{2E_\pm^2}\right)
\end{equation}
where we have neglected relative corrections of order $\mathcal{O}((m_e/E_\pm)^4)$,
and we obtain
\begin{equation}
 \begin{split}
\cos \theta & \simeq
\frac{E_+ E_- + m_e^2 + \liv \left( E_{+}^2E_{-} + E_{+}E_{-}^2 \right)}
{E_{+}E_{-}}
\left( 1 + \frac{m_{e}^2}{2E_+^2} +\frac{m_{e}^2}{2E_-^2}\right)
\\ & \simeq
\frac{E_+ E_- + m_e^2 + \frac{m_{e}^2}{2}\left(\frac{E_+}{E_-} +\frac{E_-}{E_+}\right) + \liv \left( E_{+}^2E_{-} + E_{+}E_{-}^2 \right) }
{E_{+}E_{-}}
\end{split}   
\end{equation}
Using again the energy conservation, the last expression can be re-expressed as 
\begin{equation}
\label{costheta threshold}
\cos \theta \simeq
1 + \frac{m_{e}^2 E_\gamma^2}{2E_+^2 E_-^2} + \liv E_\gamma
\end{equation}
We see that if
\begin{equation}
\label{threshold condition}
\frac{m_{e}^2 E_\gamma^2}{2E_+^2 E_-^2} + \liv E_\gamma \leq 0
\ ,
\end{equation}
then $\cos \theta \leq 1$, and the decay process becomes allowed. The first term is always positive. However, the second term, if $\liv<0$, is negative, and if the energy of the photon $E_\gamma$ is high enough the condition may be satisfied. A negative sign of $\liv$ means that the dispersion relation (\ref{modified dispersion threshold}) describes the propagation of \emph{superluminal} photons, as shown by (\ref{energy dependent speed}) (we put back here $c$ for clarity):
\begin{equation}
v_{\text{ph}} = \frac{\partial E_\gamma}{\partial |\mathbf{p}|} = c \left(1- { \frac{\liv E_\gamma}{c}} \right)= c \left(1+ {\frac{|\liv| E_\gamma}{c}} \right) \qquad \text{if} \quad \liv<0 \ .
\end{equation} 
This fact should not be surprising, since it can be interpreted as if the superluminal dispersion provides an additional energy ``budget'' that can be used to create a massive electron - positron pair.

The threshold energy $E_\gamma^{\text{th}}$ is defined as the minimum photon energy required for decay to occur. It can be obtained setting (\ref{threshold condition}) to 0 and then finding the minimum of $E_\gamma$, i.e. finding the smallest $E_\gamma$ needed to ``open'' the decay channel. Let us define the energy ratio of the outgoing positron as $x = E_+/E_\gamma$, so that, by energy conservation, the energy ratio of the electron is $E_-/E_\gamma = 1-x$, with $0<x<1$. Then, 
for $\liv<0$, setting to 0 Eq.~(\ref{threshold condition}), we obtain
\begin{equation}
(E_\gamma)^3 = \frac{m_{e}^2 }{2 |\liv|x^2 (1-x)^2} 
\label{Egamma theta0}
\end{equation}
The minimum photon energy is reached when the denominator on the r.h.s. is maximum. One finds
\begin{equation}
0 = \frac{\partial}{\partial x} \left(x^2(1-x)^2\right) = 2x(1-3x+2x^2) \ ,
\end{equation}
that has solutions
\begin{equation}
x=0, \qquad x=\frac{1}{2}, \qquad x=1 \ .   \end{equation}
Of these, only $x=\frac{1}{2}$ corresponds to a maximum, while the other two are points of minimum. This means that ``at threshold'' the energy ratio is the same for both the positron and the electron, $E_+=E_-=\frac{1}{2}E_\gamma$. Such a decay configuration is called ``symmetric''. 
Substituting these values in (\ref{Egamma theta0}) we find the threshold photon's energy
\begin{equation}
E_\gamma^{\text{th}} = \left(\frac{8m_{e}^2 }{|\liv|}\right)^\frac{1}{3} \ .
\label{threshold LIV}
\end{equation}
When $E_\gamma>E_\gamma^{\text{th}}$, the kinematics of the LIV scenario allows the decay of the photon.

We will not dwell here on the phenomenological implications of photon decay, nor on the experimental limits of such a process. Our purpose was simply to present an example of a process that, although forbidden in special relativity, becomes allowed in scenarios characterized by violation of Lorentz invariance (LIV), under certain conditions.
Other types of threshold anomalies involve processes that are allowed in special relativity above a specific energy threshold, but for which, in the presence of LIV, this threshold undergoes a significant shift.

An important aspect to mention, which can already be seen in the case of photon decay, is that here we have assumed that the modified dispersion relation of all particles is characterized by the same scale $\liv$. This universal LIV scale is not a general feature of LIV. In general, nothing prevents us from considering LIV models in which the dispersion relation is modified at a different scale for each different particle. In LIV models derived from ``effective field theory'' approaches, it emerges quite naturally that the modified dispersion relation of particles of the same species but with opposite helicity has the same scale but opposite sign.

Further details about these and other aspects of LIV can be found for instance in~\cite{MattinglyReview,JacobsonLiberatiMattingly2006}.

\subsection{Photon stability in DSR}

We have seen that, above a certain threshold energy and under certain conditions, within a LIV framework, the photon can decay, unlike in special relativity, where the photon is stable. What is the situation in DSR?

In a DSR framework, the dispersion relation is generally modified. Let us assume it takes the same form as the one considered for the LIV case in the previous section:
\begin{equation}
    E^2 - \mathbf{p}^2 + \ell E \mathbf{p}^2 \simeq m^2 ,
\label{modified dispersion relation DSR}    
\end{equation}
where again we work at leading order in $\ell E$.
There is a substantial difference with respect to the LIV case: in DSR, the conservation laws for energy and momentum must also be modified to remain compatible with the principle of relativity. This means that they must be invariant under deformed Poincaré transformations (\ref{k-Poincare algebra leading order}), so that all inertial observers describe the same conservation laws.
How this invariance is achieved is far from trivial and depends on the details of the definition of the deformed symmetries. We defer the related discussion to the Appendix~\ref{sec: k-Poincaré}.
Let us start here from one of its possible implementations, which leads to conservation laws that at the leading order in $\ell E$ are \footnote{The composition law (\ref{k-conservation laws}) is asymmetric with respect to the exchange of the electron and positron momenta. This is typical of frameworks based on $\kappa$-deformation scenarios, see Appendix~\ref{sec: k-Poincaré}. One can show however that photon stability is independent of this particular choice of ordering.}
\begin{equation}
\begin{gathered}
    E_\gamma = E_{+} + E_{-}, \\
    \mathbf{p}_\gamma = \mathbf{p}_{+} + \mathbf{p}_{-} + \ell E_{+}\mathbf{p}_{-} .
\label{k-conservation laws}
\end{gathered}
\end{equation}
This nonlinear composition law reflects the curvature of momentum space, often referred to as $\kappa$-momentum space (see Appendix~\ref{sec: k-Poincaré}).
By taking the square of both sides in the second line in (\ref{k-conservation laws}), we find
\begin{equation}
\mathbf{p}_{\gamma}^2 \simeq 
\mathbf{p}_{+}^2+\mathbf{p}_{-}^2+2 |\mathbf{p}_{+}| |\mathbf{p}_{-}| \cos \theta +2\ell E_{+} |\mathbf{p}_{+}| |\mathbf{p}_{-}| \cos \theta + 2\ell E_{+} \mathbf{p}_{-}^2
\end{equation}
so that the equation for the cosine is
\begin{equation}
\cos \theta \simeq \frac{\mathbf{p}_{\gamma}^2  - \mathbf{p}_{+}^2 - \mathbf{p}_{-}^2 - 2\ell E_{+} \mathbf{p}_{-}^2}
{2 |\mathbf{p}_{+}| |\mathbf{p}_{-}| (1 + \ell E_{+})}
\label{cosine DSR}
\end{equation}
Applying now the dispersion relation (\ref{modified dispersion relation DSR}) to the photon and the conservation law (\ref{k-conservation laws}), so that
\begin{equation}
\mathbf{p}_{\gamma}^2 \simeq E_\gamma^2 + \ell E_\gamma^3 = E_+^2 + E_-^2 + 2E_+E_- + \ell E_\gamma^3\ ,
\end{equation}
and to the positron/electron, so that
\begin{equation}
\mathbf{p}_{-}^2 + \mathbf{p}_{+}^2 \simeq 
E_{+}^2 + E_{-}^2 - 2 m_{e}^2 + \ell E_{+}\mathbf{p}_{+}^2 + \ell E_{-} \mathbf{p}_{-}^2,
\label{p+ p- square}
\end{equation}
we can rewrite the numerator of the r.h.s. of Eq.~(\ref{cosine DSR}) as
\begin{equation}
2E_+E_- + 2 m_{e}^2 + \ell (E_\gamma^3 -  E_{+}\mathbf{p}_{+}^2 - E_{-} \mathbf{p}_{-}^2 - 2 E_{+} \mathbf{p}_{-}^2)
\end{equation}
For the denominator, using the dispersion relation (\ref{modified dispersion relation DSR}) for the electron or the positron, one can write
\begin{equation}
|\mathbf{p}_{\pm}| \simeq 
\sqrt{E_{\pm}^2 -m_{e}^2} \left(1 + \tfrac{1}{2}\ell E_{\pm} \right) \ .
\label{sqrtEpm}
\end{equation}
Then, Eq. (\ref{cosine DSR}) can be rewritten as
\begin{equation}
\begin{split}
\cos \theta & \simeq 
\frac{2E_+E_- + 2 m_{e}^2 + \ell (E_\gamma^3 -  E_{+}\mathbf{p}_{+}^2 - E_{-} \mathbf{p}_{-}^2 - 2 E_{+} \mathbf{p}_{-}^2)}
{2\sqrt{E_{+}^2 -m_{e}^2} 
\sqrt{E_{-}^2 -m_{e}^2} 
\left(1 + \tfrac{3}{2}\ell E_{+} + \tfrac{1}{2}\ell E_{-} \right)} 
\\ & \simeq
\frac{2E_+E_- + 2 m_{e}^2 + \ell (E_\gamma^3 -  E_{+}\mathbf{p}_{+}^2 - E_{-} \mathbf{p}_{-}^2 - 2 E_{+} \mathbf{p}_{-}^2
- 3 E_{+}^2E_- - E_+ E_{-}^2 - 3 E_+ m_{e}^2 - E_- m_{e}^2)}
{2\sqrt{E_{+}^2 -m_{e}^2} 
\sqrt{E_{-}^2 -m_{e}^2} } \ .
\end{split}
\end{equation}
Considering that $\mathbf{p}_\pm^2+m_e^2 = E_\pm^2 + \mathcal{O}(\ell E_\pm^{{3}})$, and that $E_\gamma=E_++E_-$, the last expression simplifies to
\begin{equation}
\cos \theta \simeq
\frac{E_+E_- + m_{e}^2}
{\sqrt{E_{+}^2 -m_{e}^2} 
\sqrt{E_{-}^2 -m_{e}^2} } \ .
\end{equation}
This is exactly the same formula that one has in the special relativistic case: the DSR extra-contribution cancels out exactly. 
As already visible from the formula, 
and as can be appreciated even more clearly in the ultra-relativistic limit $m_{e} \ll E_{+}, E_{-}$, where the equation becomes
\begin{equation}
    \cos\theta \simeq 1 + \frac{m_e^2}{2}\left(\frac{1}{E_{+}}+\frac{1}{E_{-}}\right)^2 \ ,
\end{equation}
the r.h.s. is always bigger than one, so that the decay is always forbidden.
This means that, in the DSR case, \emph{the photon is stable} as in standard special relativity.

We have proven this property only to the first order in $\ell E$, but it can be shown to be valid at all orders. It is an expression of a structural property of any DSR framework, for which a threshold anomaly, as photon decay, that is not allowed in special relativity because it implies an observer dependent threshold like (\ref{threshold LIV}), is  forbidden also in DSR, since it would necessarily imply the existence of a preferred frame.

\subsection{Comparison between LIV and DSR}
\noindent The key qualitative distinction between the two scenarios can be summarized as follows:
\begin{itemize}
\item In LIV scenarios, modified dispersion relations combined with standard conservation laws generally lead to threshold anomalies, allowing processes forbidden in Special Relativity to happen, as a consequence of the existence of a preferred reference frame.
\item In DSR, the relativity principle is preserved through a deformed symmetry structure, with the dispersion relations and conservation laws combining to prevent the possibility of energy-dependent thresholds, which would necessarily violate the relativity principle.
\end{itemize}

\noindent Thus, processes forbidden in special relativity remain forbidden in DSR, while they may become allowed in LIV scenarios. Reaction thresholds therefore provide an important test of broken vs. deformed Lorentz symmetry. For a comprehensive review, see \cite{gacLivingReview,MattinglyReview,JacobsonLiberatiMattingly2006,COSTreview}.

\section{In-vacuo dispersion in LIV and DSR}
\label{sec: invacuo}

We have already discussed how a modified dispersion relation of the type (\ref{modified dispersion relation}) leads to a speed of light, or, more generally, a speed of massless particles, that depends on energy; consequently, such particles propagate through  empty space as if it were a ``dispersive medium'', a phenomenon known as \emph{in-vacuo dispersion}.
Such an effect may be present in both some LIV models and some DSR models.

To characterize in-vacuo dispersion, we consider a typical scenario for this kind of study, especially because of its phenomenological consequences: the observation of two photons, or ultrarelativistic particles (i.e. such that $mc^2/E \ll 1$), emitted simultaneously from a distant source.
This is, in fact, the scenario that defines one of the most significant opportunities that, since the very beginning, have guided the phenomenology of quantum gravity: the observation of very high-energy astrophysical particles, produced at cosmological distances.
The best-known example~\cite{gacNATURE1998,COSTreview} is the detection of gamma-ray bursts (GRBs) originating from great distances\footnote{Although more recently this phenomenological window has also opened up to the observation of astrophysical neutrinos (see the last two papers~\cite{neutrini2025,neutriniKahuna} and references therein).}.
Suppose that a very high energy photon (typically in the order of GeV) is emitted simultaneously with a low energy photon (in the order of keV or less) by the same GRB, which, as a first approximation, can be considered point-like from the point of view of the detector\footnote{In this case, the detector is a satellite orbiting the Earth or a ground-based telescope.}.
If the distance is sufficiently large (typically corresponding to a redshift of 1 or greater), the Planckian difference in the propagation speeds of the two photons, manifesting as either a delay or an advance, depending on the sign of the LIV/DSR parameter, due to a modified dispersion relation of the type (\ref{modified dispersion relation}), can accumulate during their propagation, eventually becoming significant enough to be detected as a sizable \emph{time delay} between the two particles.

It has been shown that, under certain assumptions regarding the emission mechanisms at the source, the spectrum of GRBs (gamma-ray bursts) can be used to place constraints on possible LIV/DSR-type effects, up to the Planck energy scale~\cite{gacNATURE1998}.
These considerations have provided the first example of a concrete experiment capable, in principle, of falsifying a quantum-gravitational effect related to the Planck scale; furthermore, they spurred a now highly active field of research in which various other potential effects are being investigated~\cite{gacLivingReview,COSTreview}.
On the other hand, the possible observation of such a phenomenon would constitute the first ever evidence of a ``Planck scale signature'' influencing the propagation of particles in quantum spacetime.

Before moving on to the description of the time delays in the LIV and DSR scenarios, it is necessary to provide a preliminary explanation to motivate the different methodology that we will adopt for the two cases; the rationale behind this choice will likely become clearer as the derivation unfolds.

There is a profound difference in how spacetime events are described in the LIV and DSR models.
This difference arises because the DSR-deformed Poincaré transformations, which relate the coordinates of inertial observers that are spatially separated (translated), rotated, or in relative motion (boosted), are deformed by an energy scale. Consequently, one cannot rely on a description of an event based on the coordinates of an observer located far from where the event is measured; for such a distant observer, the coordinate-based description of the event could be influenced by misleading, energy-dependent inferences~\cite{taming,kbob}.
To characterize a physical event, one must instead rely on a description provided by an observer who is at rest and positioned locally with respect to the event being measured~.
In section \ref{sec: DSR time delays in k-Minkowski}, we will examine one implication of this feature, known in the literature as ``relative locality''\cite{taming,kbob,RellocPrinciple}, though research within the DSR framework has also explored various other aspects of this concept.

The situation is much simpler within an LIV framework, in which Poincaré transformations are undeformed.
In this context, the description of distant events, such as the coincidence of worldlines, expressed in terms of an inertial observer's coordinates remains reliable (much as it is in special relativity); indeed, the coordinate transformation required to shift to the reference frame of an observer local to the event, achieved via standard Poincaré translations, boosts, or rotations, does not alter the coincidence of worldlines.

Of course, this different way of treating particle propagation reflects the fact that in LIV, if particles are subject to a modified dispersion relation of the type (\ref{modified dispersion relation}), this form is valid exclusively in the specific reference frame of the privileged observer \footnote{In LIV scenarios where only Lorentz transformations, but not translations, are violated, privileged observers can be identified with all those who are at rest with respect to the ``quantum gravity aether''.}. 
All other inertial observers will agree with the privileged observer on the coincidence of the worldlines, but will describe a different \emph{dispersion relation}.
Therefore, in LIV, we can assume a modified dispersion relation (\ref{modified dispersion relation}), and base our description of particle propagation on the perspective of a single observer: the privileged observer.

In DSR, the dispersion relation takes the same form for all inertial observers; however, the price to be paid is that we cannot rely on the description of particle propagation provided by a single observer.
Instead, we must rely on coordinate descriptions of multiple observers, each of which is local to an event needed to characterize the physical scenario we are interested in.

\subsection{Time delays in LIV}

We consider the simultaneous emission from a distant source of two photons (or ultra-relativistic particles, with $mc^2/E\ll 1$), a high-energy (``hard'') and a low-energy (``soft'') photon, with energies $E_h \gg E_s$.
Without loss of generality for the results we are interested in, we work for simplicity in 1+1 dimensions (one spatial and one temporal dimension), and as always at leading order in $\liv E / c$.
We then have a single component $p$ of the spatial momentum, which we can identify with $p_1$, with a lower index. With this choice, as explained in Sec. \ref{sec: covariant Hamiltonian SR}, $p$ has a direction opposite to that of\footnote{If the phase space is canonical in the sense of Sec. \ref{sec: covariant Hamiltonian SR}, the definition $p=p_1$ implies that $v=dx/dt=-dE(p)/dp$.} $v=dx/dt$; consequently, for a particle propagating in the positive $x$ direction, $p$ is negative.

\begin{figure}[h]
    \centering
    \begin{tikzpicture}[x=1cm,y=1cm,>=stealth]

        %--- axes ---
       % \draw[->] (0,0) -- (7,0) node[below right] {$x$};
        %\draw[->] (0,0) -- (0,5) node[above] {$t$};

        %--- source worldline at x = 0 (yellow) ---
        \draw[line width=1.2pt, yellow!80!black] (0,-0.3) -- (0,4.7);
        \node[left] at (0,0) {\textcolor{yellow!80!black}{source}};

        %--- detector worldline at x = L (blue) ---
        \def\D{5.5}
        \draw[line width=1.2pt, blue!80] (\D,-0.3) -- (\D,5);
        \node[right] at (\D,5.1) {\textcolor{blue!80}{detector}};

        %--- distance label between source and detector ---
        \draw[<->] (0,-0.5) -- node[below] {$D$} (\D,-0.5);

        %--- photon worldlines ---
        \coordinate (A) at (0,0);
        \coordinate (B1) at (\D,2.2); % low energy
        \coordinate (B2) at (\D,3.5); % high energy

        % low-energy photon = red
        \draw[thick, red] (A) -- (B1);
        \node[red!80!black, above right] at (2.2,0.5) {$\gamma_{\rm low}$};

        % high-energy photon = purple
        \draw[thick, violet] (A) -- (B2);
        \node[violet, above right] at (1.6,1.7) {$\gamma_{\rm high}$};

        %--- arrival times ---
        %\draw[dashed] (0,2.5) -- (\D+0.3,2.5);
        \draw[dashed] (\D-0.05,3.5) -- (\D+1,3.5);

        %\node[left]  at (0,2.5) {$t_1$};
        %\node[left]  at (0,3.8) {$t_2$};

        %--- Delta t with O(lambda E) ---
        \draw[<->, thick] (\D+0.2,2.3) -- node[right,xshift=-2pt]
            {$\Delta t = O (\liv E)$} (\D+0.2,3.4);

         % detector-frame reference axes at the soft arrival event -- keep B only in superscripts
          \begin{scope}[shift={(B1)}]
            \draw[->,line width=1.4pt] (0,0) -- (1.8,0) node[below] {$x$};
            \draw[->,line width=1.4pt] (0,0) -- (0,1.8) node[right] {$t$};
          \end{scope}

    \end{tikzpicture}

    \caption{Spacetime diagram illustrating, in an LIV scenario, in-vacuo dispersion for two massless signals of different energies emitted simultaneously from a distant source in $(1+1)$ dimensions. Due to a Planck-scale-modified dispersion relation, the high-energy photon signal propagates with a slightly different velocity than the low-energy one, leading to an energy-dependent arrival-time delay $\Delta t = O (\liv E)=O (\zeta E/E_P)$ at the detector.
    In the LIV framework we can rely on the description of a single preferred observer ${\cal O}(x,t)$, "sitting at" the detector, considered to be {\it at rest with respect to the quantum gravity aether}.}
    \label{fig: LIV-timedelay}
\end{figure}
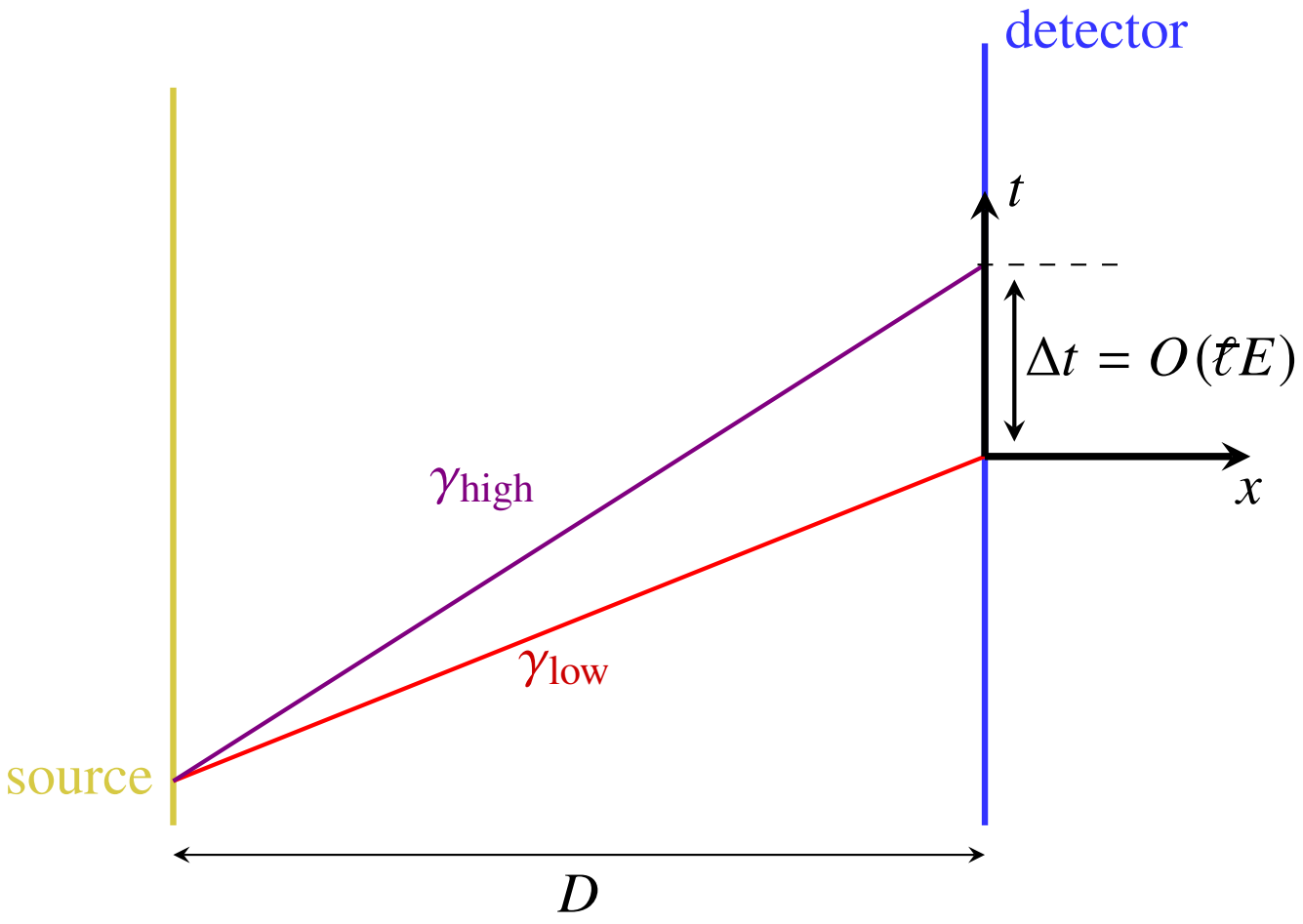

Given the premises above, to describe time-delays in LIV, we start from the assumption that the modified dispersion relation between the particle's energy and momentum (\ref{modified dispersion relation}), which for a massless (or ultra-relativistic) particle takes the form
\begin{equation}
    \frac{E^2}{c^2} - p^2 + \liv \frac{E}{c} p^2 \simeq 0 \ ,
\label{eq:LIV_disp_p5}
\end{equation}
holds for a preferred observer ${\cal O}(x,t)$, which we identify as {\it the observer located at the detector (and who is at rest with respect to it)}\footnote{Again, if we are in a LIV scenario where translations are not violated, we could choose any observer at rest with respect to the detector. However, to prepare the ground for the next section, in which we will examine LIV in the presence of an expanding spacetime, the choice to make the origin of the privileged observer coincide with the detector turns out to be the ``natural choice''.}, as shown in Fig.~\ref{fig: LIV-timedelay}.

As we have done in Sec.~\ref{sec: covariant Hamiltonian SR}, we can derive the speed of propagation of each particle setting to zero (for the massless case) its LIV-modified Hamiltonian~\footnote{Notice that in the LIV case, the Hamiltonian (\ref{LIV Hamiltonian}), which is a modification of the SR covariant Hamiltonian (\ref{Hamiltonian constraint special relativity}), is not a Casimir invariant of the (Poincaré) algebra, as it is not invariant under the action of the generators: the Hamiltonian assumes this expression only in the preferred reference frame.} corresponding to (\ref{eq:LIV_disp_p5})
\begin{equation}
{\cal H} \simeq \frac{E^2}{c^2} - p^2 + \liv \frac{E}{c}p^2\ \stackrel{!}{=} 0 \ ,
\label{LIV Hamiltonian}
\end{equation}
where we remind the reader that $\liv \sim \zeta c/E_P$.
The last expression gives
\begin{equation}
E(p)\simeq c |p|(1-\tfrac{1}{2}\liv |p|) \ .
\end{equation}
It follows that each particle travels with a speed (in the positive $x$ direction, so that $p=-|p|$)
\begin{equation}
v(p)=\frac{dx(t)}{dt}= \frac{\{{\cal H},x\}}{\{{\cal H},t\}} \Big|_{{\cal H}=0} = \frac{dE(p)}{d|p|}\big|_{{\cal H}=0} = c (1 - \liv |p|)  \ ,
\label{photonSpeedLIV}
\end{equation}
where we have used Eq.~(\ref{coord_wave_velocity_SR}).

Integrating the last expression in time, we obtain the trajectories of the soft and hard photon
\begin{equation}
\begin{gathered}
x^s(t^{s}) = x^s (t^s_{\text{em}}) + v(p^s) (t^s-t^s_{\text{em}}) \ ,\\
x^h(t^{h}) = x^h (t^h_{\text{em}}) + v(p^h) (t^h-t^h_{\text{em}}) \ ,
\end{gathered}
\label{trajectoriesLIV}
\end{equation}
where $t_{\text{em}}$ is the time of emission of each particle in $\cal{O}$'s frame. 
In the coordinates of ${\cal O}$, take  the emission point at the source to be at a spatial distance~\footnote{If the source is at relative rest with respect to the detector, $D$ is the distance of the source.} $x^s (t^s_{\text{em}}) = x^h (t^h_{\text{em}}) = x_{\rm em} = -D$.
The detection of both particles is obviously at $x^s (t^s_{\text{det}}) = x^h (t^h_{\text{det}}) = x_{\rm det} = 0$, the (spatial) origin of ${\cal O}$'s frame.
Moreover, we assume that the clock of $\cal{O}$ is set to zero when the soft particle reaches the detector, $t^s_{\text{det}}=0$, i.e. $\cal{O}$'s origin at the detection of the soft photon.

%OLD CAPTION: Spacetime diagram illustrating in-vacuo dispersion for two massless signals of different energies emitted simultaneously from a distant source in $(1+1)$ dimensions. Due to a Planck-scale-modified dispersion relation, the high-energy photon signal propagates with a slightly different group velocity than the low-energy one, leading to an energy-dependent arrival-time delay $\Delta t = O (\liv E)=O (\zeta E/E_P)$ at the detector. At leading order, this observable effect is the same in LIV and DSR frameworks, although its interpretation differs: in LIV it is associated with propagation in a preferred frame, while in DSR it arises within a fully relativistic (observer-independent) description.

\noindent
We assume now that for the soft photon the energies are relatively so low that we can disregard LIV effects, so that it propagates with a speed $v(p^s) \simeq c$. Then, setting to zero the first line in (\ref{trajectoriesLIV}) for the detection time $t^s_{\text{det}}=0$,
\begin{equation}
0 = x^s(t^{s}_{\text{det}}) = x_{\text{em}} + c (t^s_{\text{det}}-t^s_{\text{em}}) \ ,   
\end{equation}
we obtain (as expected) that $t_{em}^s=-D/c$. Since we can rely on the description of distant events by ${\cal O}$, the simultaneous emission implies that $t_{\text{em}}^h=-D/c$. Substituting these in the trajectory of the hard photon we obtain, for the time of detection,
\begin{equation}
0 = x^h(t^{h}_{\text{det}}) = x_{\text{em}} + v(p^h) (t_{\text{det}}^h-t_{\text{em}})
\simeq  -D + c(1-\liv |p^{h}|) (t_{\text{det}}^h +\frac{D}{c}) \ ,
\end{equation}
from which we obtain
\begin{equation}
t_{\text{det}}^h \simeq \liv |p_h|\frac{D}{c} \ .
\end{equation}
This last expression represents the time delay between the hard and the soft photon
\begin{equation}
\Delta t = t_{\text{det}}^h - t_{\text{det}}^s \simeq  \frac{\liv E_hD}{c^2} \ ,
\label{time delay LIV}
\end{equation}
where we have re-expressed it in terms of the photon's energy.

\subsection{Time delays in DSR}

Let us now proceed to analyze the time delays due to in-vacuo dispersion within the DSR framework. Assuming a DSR modified dispersion relation of the form (\ref{modified dispersion relation}), so that, for a massless particle, it takes the expression
\begin{equation}
    \frac{E^2}{c^2} - p^2 + \ell \frac{E}{c} p^2 \simeq 0 \ ,
\label{eq:DSR_disp}
\end{equation}
we start our analysis setting to zero the Hamiltonian
\begin{equation}
{\cal H} = {\cal C} \simeq \frac{E^2}{c^2} - p^2 + \ell \frac{E}{c}p^2\ \stackrel{!}{=} 0 \ .
\label{HamiltonianDSR}
\end{equation}
Unlike the LIV case, the Hamiltonian (\ref{HamiltonianDSR}) remains valid, preserving the same form, for all inertial observers, and coincides with the Casimir ${\cal C}$ of the deformed Poincaré algebra (\ref{k-Poincare algebra leading order}), which we rewrite here in its (1+1)D expression\footnote{In (1+1)D there are only three generators: the time and space translation generators $E$ and $p$, and the generator of boosts along the $x$ direction $N$ (we identify here the conserved charges corresponding to the particle energy and momentum with the translation generators).}: 
\begin{equation}
\begin{gathered}
[E, p]=0 ,  \qquad [N,E] = c p, \qquad [N,p] = \frac{E}{c} + \ell\frac{E^2}{c^2} + \frac{\ell}{2}p^2 \ .
\end{gathered}
\label{k-Poincare algebra 1+1D}
\end{equation}
Setting to zero the Hamiltonian, and solving for the energy, we obtain
\begin{equation}
\label{E(p) DSR}
E(p)\simeq c |p|(1-\tfrac{1}{2}\ell |p|).
\end{equation}
Repeating the same steps as done in Sec.~\ref{sec: covariant Hamiltonian SR},
the photon velocities are given by the relation
\begin{equation}
v(p)=\frac{dx}{dt}= \frac{\{{\cal H},x\}}{\{{\cal H},t\}} \Big|_{{\cal H}=0} = \frac{dE}{d|p|}\big|_{{\cal H}=0} = c (1 - \ell |p|) \ .
\label{photonSpeedDSR}
\end{equation}
The main difference with respect to the formula (\ref{photonSpeedLIV}) is that relation (\ref{photonSpeedDSR}) holds, with the same form, for all inertial observers, and not only for the preferred one~\footnote{It can be proven that the expression (\ref{photonSpeedDSR}), as well as (\ref{HamiltonianDSR}), (\ref{photonTrajectoryDSR}), and all other formulas in this section, are invariant under the whole set of transformations generated by the elements of (\ref{k-Poincare algebra 1+1D}).}.
Similarly, all inertial observers will describe photons traveling along the trajectories obtained integrating (\ref{photonSpeedDSR}),
\begin{equation}
x(t) = x (t_0) + v(p) (t-t_0) \ , 
\label{photonTrajectoryDSR}
\end{equation}
where $t_0$ is a reference time, and the coordinates and momenta have to be specified for each observer and particle considered.

Since the relativistic transformations are deformed, to avoid possible misleading inferences, we consider two observers, ${\cal A}$, whose reference frame has its origin at the point of emission, and ${\cal B}$, whose reference frame has its origin at the point where the ``soft'' photon is detected.
In particular, the observer ${\cal B}$, ``sitting at'' the detector, will describe the hard photon traveling along the trajectory
\begin{equation}
x^B_h(t^B_h) = x^B_h (t^B_{h,\text{em}}) + v(p^B_h) (t^B_h-t^B_{h,\text{em}}),  
\label{trajectoryHardB}
\end{equation}
where the index specifies which observer the coordinates belong to.

Since ${\cal A}$ and ${\cal B}$ are at relative rest, their coordinates are connected by a {\it pure translation}, generated by the Poisson bracket operator (see Sec.~\ref{sec: Poincare transformations} and~\ref{sec: DSR algebra})
\begin{equation}
{\cal T} = \mathbf{1} - \theta \{E,\cdot \} - \chi \{p,\cdot\} \ \ ,
\label{translation}
\end{equation}
where $\theta$ and $\chi$ are respectively the time and space translation parameters and the action of the generators on coordinates is $\{E,\cdot \} \equiv \partial_t$ and $\{p,\cdot \} \equiv \partial_x$.
By acting with a pure translation on the coordinates of ${\cal A}$, we obtain their relation with the coordinates of ${\cal B}$,
\begin{equation}
x^B = x^A - \chi, \qquad t^B=t^A - \theta \ ,    
\label{BtransA}
\end{equation}
as one would have expected (since translations act as standard SR translations).
Let us now write the trajectory of the soft photon in ${\cal A}$'s frame. From (\ref{photonTrajectoryDSR}), using as reference time the emission time and space position, which for ${\cal A}$ are both zero, $t^A_{s,\text{em}}=0$ and $x^A_{s,\text{em}} = x^A_s(t^A_{s,\text{em}})=0$, and since $v(p^A_s)\simeq c$, we get the trajectory
\begin{equation}
x^A_s(t^A_s) \simeq ct^A_s \ .
\label{trajectorySoftA}
\end{equation}
If the detector is at a spatial distance $D$ from ${\cal A}$, then, from (\ref{trajectorySoftA}),
\begin{equation}
x^A_{s,\text{det}}= x^A_s(t^A_{s,\text{det}}) = D, \quad \Rightarrow \quad t^A_{s,\text{det}}=\frac{D}{c}
\end{equation}
and, using (\ref{BtransA}) and imposing that ${\cal B}$'s origin is at the detection of the soft photon,
\begin{equation}
\begin{gathered}
x^B_{s,\text{det}} = D-\chi \stackrel{!}{=} 0 \qquad \Rightarrow \qquad \chi = D \ , \\
t^B_{s,\text{det}} = \frac{D}{c}-\theta \stackrel{!}{=} 0 \qquad \Rightarrow \qquad \theta = \frac{D}{c} \ . 
\end{gathered}
\end{equation}
We apply now the translations (\ref{BtransA}) to the coordinates of the hard photon's emission point,
\begin{equation}
x^B_{h,\text{em}} = x^A_{h,\text{em}} - \chi = - D \ , \qquad t^B_{h,\text{em}} = t^A_{h,\text{em}} - \theta = - \frac{D}{c} \ .
\end{equation}
Substituting the last relations into (\ref{trajectoryHardB}), and imposing that the detection of the hard photon occurs at the spatial origin of ${\cal B}$'s frame,
\begin{equation}
x^B_h(t^B_{h,\text{det}}) \simeq x^B_{h,\text{em}} + c(1-\ell |p^B_h|) (t^B_{h,\text{det}}-t^B_{h,\text{em}}) \stackrel{!}{=} 0,     
\end{equation}
we obtain the time delay
\begin{equation}
t^B_{h,\text{det}} \simeq \ell |p_h| \frac{D}{c} \qquad \rightarrow \qquad \Delta t \simeq \frac{\ell E_h D}{{c^2}}\ .
\end{equation}

\begin{figure}[h!]
\centering
\resizebox{0.85\textwidth}{!}{
% =========================
% LEFT PANEL
% =========================
\begin{minipage}[c]{0.48\textwidth}
\centering
\begin{tikzpicture}[x=1cm,y=1cm,>=stealth]
  % parameters
  \def\D{6.0}
  \def\tTop{4.5}
  \def\tBot{-0.4}
  \def\tarr{2.05}      % soft arrival time
  \def\epsL{0.05}      % very small vertical shift (left panel)

  % worldlines: emitter (yellow) and detector (blue)
  \draw[line width=1.2pt, yellow!80!black] (0,\tBot) -- (0,\tTop);
  \draw[line width=1.2pt, blue!50] (\D,\tBot) -- (\D,\tTop);

  % emission marker + labels
  \draw[yellow!80!black, line width=1pt]
    (-0.16,-0.06) -- (0.16,0.06)
    (-0.16,0.06) -- (0.16,-0.06);
  \node[below left, text=yellow!80!black] at (0,0) {$\mathrm{em}$};
  \node[below left, text=blue!40] at (\D,0) {$\mathrm{det}$};

  % baseline axis (distance)
  \draw[-,thick] (0,0) -- (\D,0);
  \node[below] at (\D/2,0) {$D$};

  % local reference frame at A (origin) -- keep A only in the superscripts
  \draw[->,line width=1.2pt] (0,0) -- (1.1,0) node[below] {$x^{A}$};
  \draw[->,line width=1.2pt] (0,0) -- (0,1.1) node[left] {$t^{A}$};

  % photons (parallel, almost superposed)
  \coordinate (As) at (0,0);
  \coordinate (Ah) at (0,0);
  \coordinate (Bs) at (\D,\tarr);
  \coordinate (Bh) at (\D,\tarr+0.75);

  \draw[thick, red!80!black] (As) -- (Bs);
  \draw[thick, violet]       (Ah) -- (Bh);

  % arrows ON the lines, staggered so they don't intersect each other
  \path (As) -- (Bs) coordinate[pos=0.42] (S1) coordinate[pos=0.54] (S2);
  \draw[red!80!black, line width=0.8pt, -{Stealth[scale=1.1,round]}] (S1) -- (S2);

  \path (Ah) -- (Bh) coordinate[pos=0.58] (H1) coordinate[pos=0.70] (H2);
  \draw[violet, line width=0.8pt, -{Stealth[scale=1.1,round]}] (H1) -- (H2);

  % labels: s below its arrow, h above its arrow (avoid intersecting lines)
  \node[red!80!black, fill=white, inner sep=1pt]
    at ($(S2)+(0,-0.30)$) {$s$};

  \node[violet, fill=white, inner sep=1pt]
    at ($(H2)+(0,0.30)$) {$h$};

\end{tikzpicture}
\end{minipage}
\hfill
% =========================
% RIGHT PANEL
% =========================
\begin{minipage}[c]{0.48\textwidth}
\centering
\begin{tikzpicture}[x=1cm,y=1cm,>=stealth]
  % parameters
  \def\D{6.0}
  \def\tTop{4.5}
  \def\tBot{-0.4}
  \def\ts{2.05}   % soft arrival time at detector
  \def\Dt{0.75}   % time delay at detector

  % key events (parallel rays -> hard emission shifted by Dt)
  \coordinate (Asoft) at (0,0);
  \coordinate (Ahard) at (0,0);
  \coordinate (Bsoft) at (\D,\ts);
  \coordinate (Bhard) at (\D,\ts+\Dt);

  % worldlines
  \draw[line width=1.2pt, yellow!80!black] (0,\tBot) -- (0,\tTop);
  \draw[line width=1.2pt, blue!50] (\D,\tBot) -- (\D,\tTop);

  % emission marker + labels
  \draw[yellow!80!black, line width=1pt]
    (-0.16,-0.06) -- (0.16,0.06)
    (-0.16,0.06) -- (0.16,-0.06);
  \node[below left, text=yellow!80!black] at (0,0) {$\mathrm{em}$};
  \node[below left, text=blue!50] at (\D,0) {$\mathrm{det}$};

  % baseline axis (distance)
  \draw[-,thick] (0,0) -- (\D,0);
  \node[below] at (\D/2,0) {$D$};

  % photons
  \draw[thick, red!80!black] (Asoft) -- (Bsoft);
  \draw[thick, violet]       (Ahard) -- (Bhard);

  % arrows ON the lines
  \path (Asoft) -- (Bsoft) coordinate[pos=0.48] (S1) coordinate[pos=0.60] (S2);
  \draw[red!80!black, line width=0.8pt, -{Stealth[scale=1.1,round]}] (S1) -- (S2);

  \path (Ahard) -- (Bhard) coordinate[pos=0.48] (H1) coordinate[pos=0.60] (H2);
  \draw[violet, line width=0.8pt, -{Stealth[scale=1.1,round]}] (H1) -- (H2);

  % labels: s below its arrow, h above its arrow
  \node[red!80!black, fill=white, inner sep=1pt]
    at ($(S2)+(0,-0.30)$) {$s$};

  \node[violet, fill=white, inner sep=1pt]
    at ($(H2)+(0,0.30)$) {$h$};

  % dashed horizontals at arrivals
  %\draw[dashed,gray] (0,\ts) -- (\D,\ts);
  %\draw[dashed,gray] (0,\ts+\Dt) -- (\D,\ts+\Dt);

  % closing brace for the time interval (instead of <->)
  \def\trim{0.09}
\draw[
  decorate,
  decoration={brace, amplitude=4pt},
  line width=1.0pt
]
  (\D+0.14,\ts+\Dt-\trim) -- (\D+0.14,\ts+\trim+0.02);

  % detector-frame reference axes at the soft arrival event -- keep B only in superscripts
  \begin{scope}[shift={(Bsoft)}]
    \draw[->,line width=1.2pt] (0,0) -- (1.1,0) node[below] {$x^{B}$};
    \draw[->,line width=1.2pt] (0,0) -- (0,1.1) node[right] {$t^{B}$};
  \end{scope}

  % formula near the detector frame
  \node[right, scale=0.9] at (\D+0.27,\ts+0.5*\Dt)
  {$\Delta t = t^{B}_{h,\mathrm{det}}$};

\end{tikzpicture}
\end{minipage}
}

\caption{Spacetime diagram illustrating, in a DSR scenario, in-vacuo dispersion for two massless signals of different energies emitted simultaneously from a distant source in $(1+1)$ dimensions. 
Unlike the LIV case, In the DSR framework we cannot rely on the description of a single observer. We have to consider two distinct observers ${\cal A}(x^A,t^A)$ and ${\cal B}(x^B,t^B)$ sitting respectively at the emitter and at the detector.
The physical prediction is however similar to the one for the LIV case: the high-energy photon signal reaches the detector with an energy-dependent arrival-time delay $\Delta t = t^B_{h,\text{det}} \simeq \ell E_h D $.
}
\label{fig:timedelayDSR}
\end{figure}
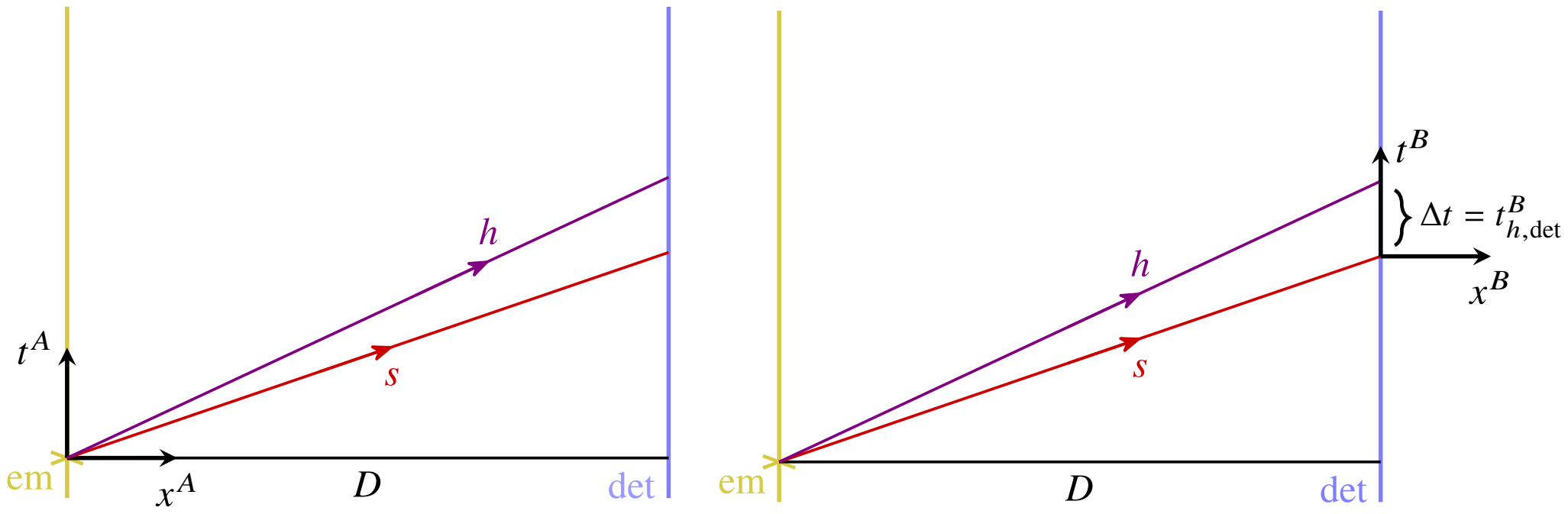

\subsection{Time delays in \texorpdfstring{$\kappa$}{kappa}-Poincar\'e/\texorpdfstring{$\kappa$}{kappa}-Minkowski, the ``speed of light puzzle'' and relative locality}
\label{sec: DSR time delays in k-Minkowski}

In the last section we derived the time delay for the DSR scenario based on the deformed algebra (\ref{k-Poincare algebra 1+1D}). 
However, we overlooked an important aspect relevant to this kind of framework.
The algebra (\ref{k-Poincare algebra 1+1D}) is the leading order approximation of the $\kappa$-Poincar\'e Hopf algebra (see also Appendix~\ref{sec: k-Poincaré}). It turns out that the natural arena where the $\kappa$-Poincar\'e algebra is realized is not the continuum Minkowski spacetime of special relativity, but a ``noncommutative'' spacetime known as $\kappa$-Minkowski~\cite{majidRuegg}.
Addressing this broad topic lies beyond the scope of these lecture notes. Nonetheless, we cannot avoid describing an aspect of the formalism that has fueled a debate on the properties of particle velocities and their propagation within this framework of symmetry deformation; the resolution of this debate has been fundamental to the development of research on time delays in the context of DSR.

The ``noncommutative coordinates'' of $\kappa$-Minkowski spacetime are described by the following set of (Lie-algebra type) commutators\footnote{Here and in Appendix ~\ref{sec: k-Poincaré}, square brackets between coordinate operators denote the normalized commutator $[A,B] \equiv (AB-BA)/(i \hbar)$.}:
\begin{equation}
[\hat x^0,\hat x^j]=\ell\,\hat x^j \qquad [\hat x^i,\hat x^j]=0 \ ,
\label{eq:kappaMinkowski}
\end{equation}
where we put a ``$\hat{\phantom{x}}$'' on top of the coordinates to distinguish them from the commutative spacetime coordinates of the previous section. 
If we want to implement these commutation relations at the level of Poisson brackets,
\begin{equation}
\{ \hat x^0,\hat x^j\}=\ell\,\hat x^j \qquad \{\hat x^i,\hat x^j\}=0\ ,    
\end{equation}
in order for the whole phase-space to be compatible (refer for instance to~\cite{diffeo}), and in particular for the Jacobi identities to hold (see also Sec.~\ref{sec: covariant Hamiltonian SR} for the relevance of the Jacobi identities in the relativistic setting), we have to deform the canonical brackets (\ref{Poisson brackets canonical}) between $x^\mu$ and $p_\mu$.
A convenient set of brackets that satisfy this compatibility, again restricting ourselves to 1+1 dimensions (and remembering that $p=p_1=-p^1$), is:
\begin{equation}
\begin{gathered}
\{\hat t,\hat x\} = \ell\,\hat x {\frac{1}{c}}
\\ \{E,p\}= 0 \ ,
\end{gathered}
\qquad \qquad
\begin{gathered}
\{E,\hat t\}=1 \ ,
\qquad
\{E,\hat x\}=0\ , \\
\{p,\hat t\} \simeq \ell\,p  {\frac{1}{c}}\ ,
\qquad
\{p,\hat x\}=1 \ .
\end{gathered}
\label{deformed phase space}
\end{equation}
The brackets are not canonical, $\{p_\mu,\hat{x}^\nu\} \neq \delta_\mu^\nu$, and functions of phase space variables obey the relations
\begin{equation}
\begin{split}
\{ f, g\} & \simeq  \frac{\partial f}{\partial E} \frac{\partial g}{\partial \hat{t}} - \frac{\partial g}{\partial E} \frac{\partial f}{\partial \hat{t}} +
\frac{\partial f}{\partial p} \frac{\partial g}{\partial \hat{x}} - \frac{\partial g}{\partial p} \frac{\partial f}{\partial \hat{x}} \\ &+
\Big(\frac{\partial f}{\partial p} \frac{\partial g}{\partial \hat{t}} - \frac{\partial g}{\partial p} \frac{\partial f}{\partial \hat{t}}\Big) \left( \frac{\ell p}{c}\right) +
\Big(\frac{\partial f}{\partial \hat{t}} \frac{\partial g}{\partial \hat{x}} - \frac{\partial g}{\partial \hat{t}} \frac{\partial f}{\partial \hat{x}}\Big)\left(  \frac{\ell \hat{x}}{c} \right) \ .
\end{split}
\end{equation}

From the Hamiltonian constraint (\ref{HamiltonianDSR}), using the last relations, the equations of motion yield
\begin{equation}
\begin{gathered}
\partial_\tau \hat{x} = \{{\cal H},\hat{x}\} \simeq -2p + 2\frac{\ell}{{c}} E p \ , \\
\partial_\tau \hat{t} = \{{\cal H},\hat{t}\} \simeq \frac{2E}{{c^2}} -  \frac{\ell p^2}{{c}} \ ,
\end{gathered}
\end{equation}
so that the coordinate velocity turns out to be 
\begin{equation}
\hat{v}(p) = \frac{d\hat{x}(\hat{t})}{d\hat{t}} = \frac{\{{\cal H},\hat{x}\}}{\{{\cal H},\hat{t}\}}\Big|_{{\cal H}=0} \simeq 
- \frac{p(1-\ell E/{c})}{E \left(\frac{1}{{c^2}}-\ell \frac{p^2}{2E {c}} \right)} \Big|_{{\cal H}=0} \simeq \frac{ {c^2}|p|}{E(p)}\left(1- \frac{\ell E(p)}{{c}} + \ell \frac{ {c}p^2}{2E(p)} \right) \ ,
\label{eq:vhat_equals_c}
\end{equation}
where we have taken into account that, for a particle propagating along the positive $x$ direction, $p=-|p|$ (see before and Sec.~\ref{sec: covariant Hamiltonian SR}).
Imposing the constraint ${\cal H}=0$ we have, from (\ref{E(p) DSR}),
\begin{equation}
E(p) \simeq  {c}|p|(1-\frac{1}{2}\ell |p|)\ .
\end{equation}
We thus obtain, {for all momenta to first order}
\begin{equation}
\hat{v}(p) \simeq \frac{ {c^2}|p|(1-\tfrac{1}{2}\ell |p|)}{ {c}|p|(1-\tfrac{1}{2}\ell |p|)} =  {c}\ .
\end{equation}
This seems to contradict the energy-dependent ``group velocity'' $v=dE(p)/d|p|=c(1-\ell |p|)$ and, if taken at face value, would suggest the absence of any time-delay effect:
since the (coordinate) velocity is simply $\hat{v}=c$ for all photons, the trajectories are
\begin{equation}
\hat x(\hat t)=\hat x(\hat t_0)+c(\hat t-\hat t_0) \ .
\label{worldline_c}
\end{equation}

The solution~\footnote{The discrepancy between the two notions of velocity was first noticed in~\cite{jurekDaszkvelocity}. A fundamental contribution to the resolution of this puzzle stems from the discovery of ``relative locality''~\cite{taming}, and it was presented in~\cite{kbob}; see also~\cite{DSRvelocity} for a more general treatment.} to this ``velocity puzzle'' lies in recognizing that observables based on time delays are determined not only by coordinate velocities, but also by the action of spacetime translations that connect different observers.
Using the deformed phase-space brackets (\ref{deformed phase space}), a  translation (\ref{translation}) yields the coordinate change
\begin{equation}
\hat x^{B}=\hat x^{A}-\chi \ ,
\qquad
\hat t^{B}=\hat t^{A} - \theta - \ell \frac{\chi}{c}p \ .
\label{translation_coords}
\end{equation}
We consider again two observers, ${\cal A}$, whose reference frame's origin is at the emission point, and ${\cal B}$, whose reference frame's origin is at the detection point of the soft photon.
The hard photon trajectory in ${\cal B}$'s coordinates is given by (\ref{worldline_c}), 
\begin{equation}
\hat{x}^B_h(\hat{t}^B_h) = \hat{x}^B_h (\hat{t}^B_{h,\text{em}}) + c(\hat{t}^B_h-\hat{t}^B_{h,\text{em}}) \ ,
\label{trajectoryHardB_k}
\end{equation}
The trajectory of the soft photon in ${\cal A}$'s coordinates is
\begin{equation}
\hat{x}^A_s(\hat{t}^A_s) \simeq c\hat{t}^A_s \ ,
\label{trajectorySoftA_k}
\end{equation}
from which we obtain, if the detector is at a spatial distance $D$ from ${\cal A}$, 
\begin{equation}
\hat{x}^A_{s,\text{det}}= \hat{x}^A_s(\hat{t}^A_{s,\text{det}}) = D, \quad \Rightarrow \quad \hat{t}^A_{s,\text{det}}=\frac{D}{c} \ .
\end{equation}
${\cal B}$'s coordinates in terms of ${\cal A}$'s are given by (\ref{translation_coords}), which, for the soft photon (for which we can disregard the deformation terms), give again (since the soft photon's detection is at ${\cal B}$'s origin)
\begin{equation}
\begin{gathered}
\hat{x}^B_{s,\text{det}} = D-\chi \stackrel{!}{=} 0 \qquad \Rightarrow \qquad \chi = D \ , \\
\hat{t}^B_{s,\text{det}} = \frac{D}{c}-\theta \stackrel{!}{=} 0 \qquad \Rightarrow \qquad \theta = \frac{D}{c} \ . 
\end{gathered}
\label{translation parameters}
\end{equation}
Consider now the emission point of the hard photon, which is at the origin of ${\cal A}$'s frame (so that $\hat{x}^A_{h,\text{em}}=\hat{t}^A_{h,\text{em}}=0$). Using again (\ref{translation_coords}), we obtain
\begin{equation}
\hat{x}^B_{h,\text{em}} = \hat{x}^A_{h,\text{em}} - \chi = - D \ , \qquad \hat{t}^B_{h,\text{em}} \simeq \hat{t}^A_{h,\text{em}} - \theta - \ell \frac{\chi}{c}p_h \simeq - \frac{D}{c} + \ell \frac{D}{c}|p_h| \ ,
\end{equation}
where again, we have taken into account that $p_h=-|p_h|$.
We substitute the last relations in (\ref{trajectoryHardB_k}) which, since the detection of the hard photon occurs at ${\cal B}$'s spatial origin, we set to zero at the time of detection:
\begin{equation}
\begin{split}
\hat{x}^B_h(\hat{t}^B_{h,\text{det}}) = ~& \hat{x}^B_{h,\text{em}} + c(\hat{t}^B_{h,\text{det}}-\hat{t}^B_{h,\text{em}}) \\ \simeq ~&
- D + c(\hat{t}^B_{h,\text{det}} + \frac{D}{c} - \ell \frac{D}{c}|p_h|) \stackrel{!}{=} 0 
\ ,
\end{split}
\end{equation}
Therefore, the observable time delay, corresponding to the time-of-arrival difference at the detector measured by ${\cal B}$ (remember that $\hat t^{B}_{s,\rm det}=0$), is
\begin{equation}
\Delta \hat t
=
\hat t^{B}_{h,\rm det}-\hat t^{B}_{s,\rm det} = \hat{t}^{B}_{h,\rm det}
\simeq
\ell\,\frac{D}{c}|p_h| \simeq \ell D E_h {\frac{1}{c^2}}.
\label{time delay DSR}
\end{equation}
This is exactly the same result as that obtained from the DSR analysis in the previous section; it is as if the effective velocity coincides with the group velocity
\begin{equation}
v=\frac{dE(p)}{d|p|}\simeq c(1-\ell |p|),
\end{equation}
even though the ``naive'' coordinate velocity, derived from \eqref{eq:vhat_equals_c}, yields $\hat v=c$.

\begin{figure}[h!]
\centering
\resizebox{0.85\textwidth}{!}{
% =========================
% LEFT PANEL
% =========================
\begin{minipage}[c]{0.48\textwidth}
\centering
\begin{tikzpicture}[x=1cm,y=1cm,>=stealth]
  % parameters
  \def\D{6.0}
  \def\tTop{4.5}
  \def\tBot{-0.4}
  \def\tarr{2.05}      % soft arrival time
  \def\epsL{0.05}      % very small vertical shift (left panel)

  % worldlines: emitter (yellow) and detector (blue)
  \draw[line width=1.2pt, yellow!80!black] (0,\tBot) -- (0,\tTop);
  \draw[line width=1.2pt, blue!50] (\D,\tBot) -- (\D,\tTop);

  % emission marker + labels
  \draw[yellow!80!black, line width=1pt]
    (-0.16,-0.06) -- (0.16,0.06)
    (-0.16,0.06) -- (0.16,-0.06);
  \node[below left, text=yellow!80!black] at (0,0) {$\mathrm{em}$};
  \node[below left, text=blue!40] at (\D,0) {$\mathrm{det}$};

  % baseline axis (distance)
  \draw[-,thick] (0,0) -- (\D,0);
  \node[below] at (\D/2,0) {$D$};

  % local reference frame at A (origin) -- keep A only in the superscripts
  \draw[->,line width=1.2pt] (0,0) -- (1.1,0) node[below] {$\hat x^{A}$};
  \draw[->,line width=1.2pt] (0,0) -- (0,1.1) node[left] {$\hat t^{A}$};

  % photons (parallel, almost superposed)
  \coordinate (As) at (0,0);
  \coordinate (Ah) at (0,\epsL);
  \coordinate (Bs) at (\D,\tarr);
  \coordinate (Bh) at (\D,\tarr+\epsL);

  \draw[thick, red!80!black] (As) -- (Bs);
  \draw[thick, violet]       (Ah) -- (Bh);

  % arrows ON the lines, staggered so they don't intersect each other
  \path (As) -- (Bs) coordinate[pos=0.42] (S1) coordinate[pos=0.54] (S2);
  \draw[red!80!black, line width=0.8pt, -{Stealth[scale=1.1,round]}] (S1) -- (S2);

  \path (Ah) -- (Bh) coordinate[pos=0.58] (H1) coordinate[pos=0.70] (H2);
  \draw[violet, line width=0.8pt, -{Stealth[scale=1.1,round]}] (H1) -- (H2);

  % labels: s below its arrow, h above its arrow (avoid intersecting lines)
  \node[red!80!black, fill=white, inner sep=1pt]
    at ($(S2)+(0,-0.30)$) {$s$};

  \node[violet, fill=white, inner sep=1pt]
    at ($(H2)+(0,0.30)$) {$h$};

\end{tikzpicture}
\end{minipage}
\hfill
% =========================
% RIGHT PANEL
% =========================
\begin{minipage}[c]{0.48\textwidth}
\centering
\begin{tikzpicture}[x=1cm,y=1cm,>=stealth]
  % parameters
  \def\D{6.0}
  \def\tTop{4.5}
  \def\tBot{-0.4}
  \def\ts{2.05}   % soft arrival time at detector
  \def\Dt{0.75}   % time delay at detector

  % key events (parallel rays -> hard emission shifted by Dt)
  \coordinate (Asoft) at (0,0);
  \coordinate (Ahard) at (0,\Dt);
  \coordinate (Bsoft) at (\D,\ts);
  \coordinate (Bhard) at (\D,\ts+\Dt);

  % worldlines
  \draw[line width=1.2pt, yellow!80!black] (0,\tBot) -- (0,\tTop);
  \draw[line width=1.2pt, blue!50] (\D,\tBot) -- (\D,\tTop);

  % emission marker + labels
  \draw[yellow!80!black, line width=1pt]
    (-0.16,-0.06) -- (0.16,0.06)
    (-0.16,0.06) -- (0.16,-0.06);
  \node[below left, text=yellow!80!black] at (0,0) {$\mathrm{em}$};
  \node[below left, text=blue!50] at (\D,0) {$\mathrm{det}$};

  % baseline axis (distance)
  \draw[-,thick] (0,0) -- (\D,0);
  \node[below] at (\D/2,0) {$D$};

  % photons
  \draw[thick, red!80!black] (Asoft) -- (Bsoft);
  \draw[thick, violet]       (Ahard) -- (Bhard);

  % arrows ON the lines
  \path (Asoft) -- (Bsoft) coordinate[pos=0.48] (S1) coordinate[pos=0.60] (S2);
  \draw[red!80!black, line width=0.8pt, -{Stealth[scale=1.1,round]}] (S1) -- (S2);

  \path (Ahard) -- (Bhard) coordinate[pos=0.48] (H1) coordinate[pos=0.60] (H2);
  \draw[violet, line width=0.8pt, -{Stealth[scale=1.1,round]}] (H1) -- (H2);

  % labels: s below its arrow, h above its arrow
  \node[red!80!black, fill=white, inner sep=1pt]
    at ($(S2)+(0,-0.30)$) {$s$};

  \node[violet, fill=white, inner sep=1pt]
    at ($(H2)+(0,0.30)$) {$h$};

  % dashed horizontals at arrivals
  %\draw[dashed,gray] (0,\ts) -- (\D,\ts);
  %\draw[dashed,gray] (0,\ts+\Dt) -- (\D,\ts+\Dt);

  % closing brace for the time interval (instead of <->)
  \def\trim{0.09}
\draw[
  decorate,
  decoration={brace, amplitude=4pt},
  line width=1.0pt
]
  (\D+0.14,\ts+\Dt-\trim) -- (\D+0.14,\ts+\trim+0.02);

  % detector-frame reference axes at the soft arrival event -- keep B only in superscripts
  \begin{scope}[shift={(Bsoft)}]
    \draw[->,line width=1.2pt] (0,0) -- (1.1,0) node[below] {$\hat x^{B}$};
    \draw[->,line width=1.2pt] (0,0) -- (0,1.1) node[right] {$\hat t^{B}$};
  \end{scope}

  % formula near the detector frame
  \node[right, scale=0.9] at (\D+0.27,\ts+0.5*\Dt)
  {$\Delta t = \hat t^{B}_{h,\mathrm{det}}$};

\end{tikzpicture}
\end{minipage}
}

\caption{Worldlines of soft and hard massless signals exchanged between two observers in $\kappa$-Minkowski spacetime. Observer $A$ is located at the emission point, while observer $B$ is located at the detector at a distance $D$. Although the coordinate velocity of both signals is $c$, the change of observer induced by a deformed translation leads observer $B$ to assign different emission times to soft and hard signals. This relative shift results in an observable time delay $\Delta t$ at the detector, which coincides with the one predicted by assuming that the photon propagates with the "group velocity" $v=dE(p)/p$. The figure illustrates how the time-delay observable in $\kappa$-Poincar\'e/$\kappa$-Minkowski DSR arises from the action of deformed translations rather than from an energy-dependent coordinate velocity, an effect that can be ascribed to the emerging of "relative locality" in DSR theories~\cite{taming,RellocPrinciple,kbob,DSRvelocity}.}
\label{fig:sec5p3}
\end{figure}
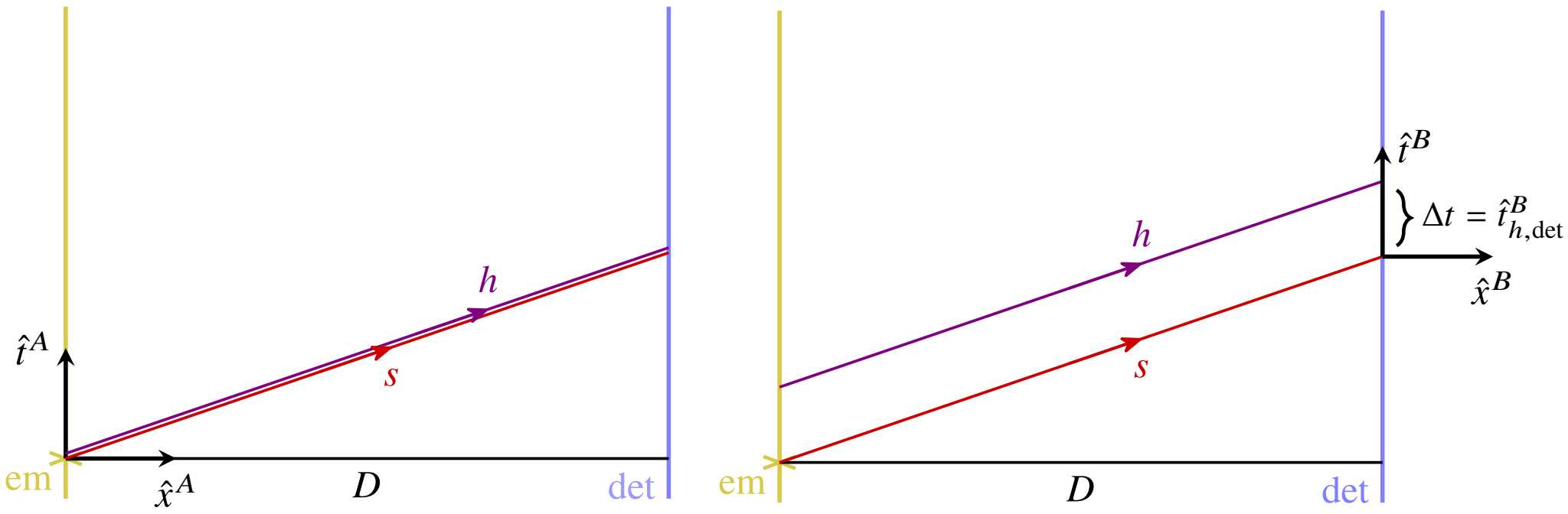

The apparent discrepancy between $\hat v = c$ and $v = \frac{dE}{d|p|} \neq c$ is therefore not physical: the former is a coordinate artifact, while the latter correctly encodes the measurable time delay once the deformed translation symmetry is taken into account.
We can argue that the measurable time delay depends only on the group velocity, which is a direct consequence of the symmetry algebra structure, independent of the coordinates: it is obtained by imposing the Hamiltonian constraint, which is nothing but the Casimir invariant of the symmetry algebra~\cite{kbob,DSRvelocity}.

From this example we can draw a conclusion that turns out to be a general feature of DSR frameworks, related to the concept of ``relative locality''.
One can perform the time delays analysis starting from both choices of coordinates, the ``naive'' commutative coordinates of the previous section, or the ``noncommutative'' coordinates of this section. 
The coordinate description of the particle worldlines and of distant events may be misleading for single inertial observers. However, physical observables, conceived as locally measurable effects, are the same independently of the choice of coordinates. In this specific example, the observable ``time delay'' does not depend on the choice of coordinates, but only on the properties of the relativistic symmetry generators (and their algebra), expressed through the group velocity. 

These features of relative locality, together with several other aspects, including the properties of particle interactions at the kinematical level and its relation with the curvature of momentum space, have been at the center of the DSR studies in the recent years~(see for instance~\cite{RellocPrinciple,FlavioGiulia,SnyderRelLoc,diffeo,DSRtimeDilation}).

\subsection{On the observability of in-vacuo dispersion}

Time-delays from in-vacuo dispersion are one of the most extensively studied Planck-scale modified effects in quantum-gravity phenomenology, both from the LIV and DSR perspectives.
The time delay given by equation~(\ref{time delay LIV}) or (\ref{time delay DSR}), which we can rewrite as
\begin{equation}
\Delta t \simeq \zeta \frac{\Delta E}{E_P} \frac{D}{c}  \ ,
\label{flat-timedelay}
\end{equation}
is suppressed by the Planck energy scale. 
Its detection requires both a very large energy difference $\Delta E$ between the signals and a very large propagation distance $D$ (or propagation time $T$) from the source to the detector (see Exercise~\hyperlink{GRB time delay}{5}). This severely limits the experimental testability of predictions of the type in Eq. \eqref{flat-timedelay} given current observational capabilities, much like the situation for other potential effects related to the phenomenology of quantum gravity.
Nevertheless, there are scenarios in which this effect could become observable~\cite{gacNATURE1998}. As we will discuss in the next section, certain astrophysical sources involve distances and energy differences sufficiently large to produce potentially detectable signals. In such cases, however, the flat-spacetime approximation is no longer adequate, as the signals propagate over cosmological distances within an expanding spacetime.
These scenarios require an approach that goes beyond flat spacetime, a topic that will be addressed in the following section.

\begin{examplebox}{\hypertarget{GRB time delay}{5} --- Phenomenological estimates of time delays. GRB photons}
\textbf{Problem.}
Using the LIV/DSR time-delay formula
\begin{equation}
\Delta t
\simeq
\zeta\,\frac{\Delta E}{E_{P}}\,
\frac{D}{c},
\label{eq:ex3_liv_delay_flat}
\end{equation}
estimate the propagation time $T=D/c$ needed to observe a time delay of order
\begin{equation}
\Delta t \sim 0.1~\mathrm{s}
\end{equation}
between two photons emitted simultaneously by the same source, with energies
\begin{equation}
E_{\mathrm{h}}\sim 10~\mathrm{GeV},
\qquad
E_{\mathrm{s}}\sim 1~\mathrm{eV}.
\end{equation}
Assume $\zeta\sim 1$.
Convert the corresponding propagation time $T$ into an approximate redshift $z$.\\

\textbf{Solution.}
The energy difference is $\Delta E\simeq 10~\mathrm{GeV}$.
Using $E_{P}\simeq 10^{19}~\mathrm{GeV}$, Eq.~\eqref{eq:ex3_liv_delay_flat} gives
\begin{equation}
\Delta t \simeq \frac{10~\mathrm{GeV}}{10^{19}~\mathrm{GeV}}\, T =10^{-18}\,T .
\end{equation}
Requiring $\Delta t\sim 0.1~\mathrm{s}$ yields
\begin{equation}
T \sim 10^{17}~\mathrm{s} \ .
\end{equation}
This corresponds to sources at cosmological distances, with redshift
\begin{equation}
z \sim \mathcal{O}(1).
\end{equation}
\end{examplebox}

\section{In-vacuo dispersion in an expanding spacetime}
\label{sec: expanding ST}

As we have seen in the previous section, in a DSR-deformed or LIV flat (Minkowskian) spacetime, Planck-scale modified dispersion relations (MDRs) can
lead to an energy-dependent speed of propagation, resulting in arrival-time
delays between signals of different energies emitted simultaneously from a
distant source.
For cosmological sources,
however, photons propagate\footnote{According to the ``standard model'' of current cosmology, the $\Lambda$CDM model ($\Lambda$ for ``cosmological constant'', i.e. dark energy, and CDM for cold dark matter), the FLRW metric describes the universe at large scales, assuming homogeneity and isotropy of the mass distribution, in compliance with the ``cosmological principle''.} on an expanding FLRW (Friedmann-Lemaître-Robertson-Walker) background, and it is necessary to consider the interplay between the redshift of energies, the time-dependent Hubble rate, and modifications of relativistic symmetries.  In this section, we outline how these effects can be accounted for and highlight the different predictions of LIV and DSR.

\subsection{Cosmological expansion and FLRW metric}

The FLRW metric describes a homogeneous isotropic expanding spacetime. In ``comoving'' spacetime coordinates, it can be written~\footnote{The general expression of the FLRW metric in comoving coordinates is
\begin{equation*}
ds^2 = c^2 dt^2 - a^2(t)\left(\frac{dr^2}{1-kr^2} + r^2 d\Omega^2\right) \ ,
\end{equation*}
where $r$ is the comoving radial distance and 
$d\Omega$ the solid angle element, while $k$ parametrizes spatial curvature. If one assumes, as done in these notes, spatial flatness, $k=0$, the spatial part reduces to the standard Euclidean three-dimensional metric.} as
\begin{equation}
ds^2 = c^2 dt^2 - a^2(t) {\bf dx}^2.
\label{FLRW metric}
\end{equation}
Here $\mathbf{dx}^2$ is the standard Euclidean three-dimensional line element, expressed in terms of ``comoving'' spatial coordinates: the distances of points of the universe expressed in terms of these coordinates remain fixed\footnote{On the contrary, the ``proper distance'', defined by rescaling the comoving distance by the scale factor $a(t)$, changes over time due to the universe expansion.} with respect to the ``cosmological time'', the time elapsed since the big bang which, in these coordinates\footnote{Among other choices of coordinates another common choice is to rescale also the time coordinate $t$ with the scale factor $a(t)$. The new time coordinate $\eta(t)$ is called ``conformal time'', since the metric takes the ``conformal'' expression $ds^2 = a^2(t)(c^2 d\eta^2 - {\bf dx}^2)$.}, coincides with the ``comoving time'' $t$. The term $a(t)$ denotes the scale factor of the universe and is conventionally taken to be equal to 1 at present (cosmological) time, $a(t_\text{now})=1$, and 0 at the big bang, $a(t_\text{big bang})=0$.
In other words, in comoving coordinates, the universe expansion is factored out from the spatial measure. In these coordinates, observers perceiving the universe as isotropic, i.e. moving along the ``Hubble flow'', assign constant spatial values to distant points.

The universe expansion rate is described by the Hubble parameter,
\begin{equation}
H(t) = \frac{\dot a(t)}{a(t)}
\label{Hubble parameter}
\end{equation}
which, when measured at present time, is often denoted as the {\em Hubble constant} $H_0=H(t_\text{now})$.
A solution of Einstein equations for the FLRW metric, assuming the universe to behave at large scales as a perfect fluid, leads to Friedmann equations, describing the time evolution and acceleration of the Hubble parameter and of the scale factor for a given density and pressure. The study of Friedmann equations goes beyond the scope of these lecture notes.
It is sufficient to mention that a solution of the Friedmann equations, in agreement with the $\Lambda$CDM model and with the current measurements, gives
\begin{equation}
H(t) = H_0 \sqrt{\Omega_\Lambda + \Omega_m a^{-3}(t)} \ ,
\end{equation}
with $\Omega_\Lambda $ and $\Omega_m $ representing, respectively, the density parameters of the cosmological constant and of matter\footnote{The values of the cosmological parameters can be taken from~\cite{Planck:2018vyg} to be around $H_0 \simeq 67 \, \text{km} \, \text{s}^{-1} \, \text{Mpc}^{-1} $, $\Omega_m \simeq 0.32$  and $\Omega_\Lambda \simeq 0.68$. \ \label{foot: cosmological parameters}}.

The {\em redshift} of a photon emitted from a cosmological source can be used as a parameter to describe its distance in the following way. The redshift $z$ expresses the variation between the observed and emitted wavelength of a photon,
\begin{equation}
z = \frac{\lambda_\text{obs}-\lambda_\text{em}}{\lambda_\text{em}} \ .
\end{equation}
It is easy to show that the energy of a photon traveling in a FLRW spacetime scales with the inverse of the scale factor. 
The mass-Hamiltonian associated with the metric (\ref{FLRW metric}) can be derived from the four-momentum squared
\begin{equation}
{\cal H} = p^2 - m^2 c^2 = g^{\mu\nu} p_\mu p_\nu - m^2 c^2\ ,
\end{equation}
where $g^{\mu\nu}$ is the inverse of the metric obtained from (\ref{FLRW metric}). It thus follows that
\begin{equation}
{\cal H} = \frac{E^2}{c^2} - \frac{\tilde{\mathbf{p}}^2}{a(t)^2} - m^2 c^2\end{equation}
where here the components of $\tilde{\mathbf{p}}$ are the spatial momentum components with lower index, $\tilde{\mathbf{p}}=(p_1,p_2,p_3)$.
Setting to zero the mass-Hamiltonian for a photon ($m=0$) we obtain
\begin{equation}
E(\tilde{\mathbf{p}})=\frac{|\tilde{\mathbf{p}}|c}{a(t)} \ .
\end{equation}
The comoving momentum $\tilde{\mathbf{p}}$, with lower index components, is a constant of motion\footnote{The proof, which is based on Hamiltonian analysis and Noether's theorem, is beyond the scope of these lecture notes.}. Then, the energy scales with time as $1/a(t)$ and
\begin{equation}
1 + z = \frac{\nu_\text{em}}{\nu_\text{obs}} = \frac{E_\text{em}}{E_\text{obs}} = \frac{a(t_\text{obs})}{a(t_\text{em})} \ .
\end{equation}
If the measurement of detection is performed ``now'' (at present cosmological time), $a(t_\text{obs})=a(t_\text{now})=1$, then $z$ is characterized only by the time of emission:
\begin{equation}
z(t_\text{em})=\frac{1}{a(t_\text{em})}-1 \ ,
\label{z(a)}
\end{equation}
and $z(t_\text{now}) = 0$.
The (comoving) distance traveled by a photon from the source to the detector can be obtained integrating the null interval (\ref{FLRW metric}):
\begin{equation}
\Delta x = c \int_{t_\text{em}}^{t_\text{now}} \frac{d\bar{t}}{a(\bar{t})}\ .
\end{equation}
Differentiating (\ref{z(a)}) as a function of a time of emission $\bar{t}$ that varies between $t_\text{now}$ and $t_\text{em}$, and using (\ref{Hubble parameter}),
\begin{equation}
d\bar{z} = - \frac{\dot{a}(\bar{t})}{a^2(\bar{t})} d\bar{t} = -\frac{H(\bar{t})}{a(\bar{t})} d\bar{t} \qquad \Rightarrow \qquad d\bar{t} = - \frac{d\bar{z}}{(1+\bar{z}) H(\bar{z})} \ ,
\label{redshift scale factor conversion}
\end{equation}
so that
\begin{equation}
\Delta x = c \int_{0}^{z} \frac{d\bar{z}}{H(\bar{z})} = \frac{c}{H_0} \int_{0}^{z} \frac{d\bar{z}}{\sqrt{\Omega_\Lambda + \Omega_m (1+\bar{z})^3}} \ ,
\end{equation}
where $z\equiv z(t_\text{em})$ is the ``redshift of the source''. Thus, given a value of the redshift $z$ we obtain a value of the comoving distance $\Delta x$ of the source.  For example, according to the actual values of the $\Lambda$CDM cosmological parameters (see footnote \ref{foot: cosmological parameters}), a source with redshift $z=1$ is at a distance $\Delta x \simeq 3411.5 \ \ \text{Mpc}$ or $11.13 \ \text{Gly}$ or $ 3.51 \times 10^{17} c \ \text{s}$.

\subsection{Constant expansion rate and the de Sitter spacetime limit}

If the expansion rate is constant over time, $H(t)=H=\text{const.}$, then the solution of (\ref{Hubble parameter}) is
\begin{equation}
a(t)=e^{H(t-t_\text{now})}\ ,
\end{equation}
where we imposed $a(t_\text{now})=1$. If we rescale time so that $t_\text{now}=0$ (i.e. we set the zero of the clock at present cosmological time), then the FLRW metric (\ref{FLRW metric}) reduces to
\begin{equation}
ds^2 = c^{{2}} dt^2 -e^{2Ht}\mathbf{dx}^2 \ .
\label{de Sitter metric}
\end{equation}
The latter is the metric of {\em de Sitter spacetime}, and it can be shown that $H\propto c\sqrt{\Lambda}$: the constant expansion rate is proportional to the square root of the curvature generated by a cosmological constant term in Einstein equations. 

The de Sitter spacetime is of particular importance in relativity~\cite{Cacciatori:2008ee} because it provides one of the few examples\footnote{The most general maximally symmetric spacetime metrics in four dimensions are the ones associated, as metrics on a (Lie) group manifold, with the special orthogonal group $\text{SO}(p,q)$, where $p+q=5$. These include, besides de Sitter ($\text{SO}(4,1)$), the anti-de Sitter ($\text{SO}(3,2)$) and the 5D Euclidean metrics ($\text{SO}(5)$). The metric of Minkowski spacetime is associated to a subspace of these corresponding to ($\text{SO}(3,1) \ltimes \mathbb{R}^4$), the Poincar\'e group, that can be obtained by sending curvature (in this case $H\propto \sqrt{\Lambda}$) to 0.} of a metric which is {\em maximally symmetric}: in four dimensions it means that it admits 10 symmetry generators\footnote{For an $n$-dimensional manifold, a maximally symmetric spacetime admits $n(n+1)/2$ independent Killing vectors, each corresponding to a symmetry generator.}, exactly like Minkowski spacetime in special relativity. And, like in that case, they can be identified as generators of (space and time) translations, rotations, and boosts\footnote{For the FLRW metric, where $H(t)$ depends on time, invariance under time translations and boosts is lost, even if spacetime is still invariant under rotations and space translations.}.
Then, as in special relativity, we can describe the relativistic symmetries of de Sitter spacetime by the algebra of its generators. Like in the previous section, we restrict ourselves to the (1+1)D (one spatial and one temporal dimension) case for simplicity, which suffices to illustrate the effects we are interested in. 
The (1+1)D de Sitter algebra can be written as
\begin{equation}
 [E,P]=HP,\; \; [N,E]=P c+ H N, \; \; [N,P]=\frac{E}{c}
\label{eq:dS_algebra}
\end{equation}
A key feature is that time and space translations do not commute due to the presence of spacetime curvature, encoded by $H$.
A (quadratic) Casimir for this algebra, generalizing the special relativistic mass-Casimir, is
\begin{equation}
\mathcal{C}_{dS} = \frac{E^2}{c^2} - P^2 - 2\frac{H}{c}NP .
\label{eq:dS_casimir}
\end{equation}
In the language introduced in the previous sections, the de Sitter algebra can be understood as an $H$-deformation of the Poincar\'e algebra, where the deformation parameter $H$ has the dimensions of the inverse of time\footnote{Differently from the DSR algebra introduced earlier, the de Sitter algebra is still a (linear) Lie algebra. In this sense the deformation is similar to the $1/c$-deformation of the Galilean algebra leading to the Poincar\'e algebra. For a complete classification of these deformations and their contraction see~\cite{BacryLeblond}.}.

To study the propagation of photons in de Sitter spacetime, we once again make use of the covariant Hamiltonian formalism that we introduced in section (\ref{sec: covariant Hamiltonian SR}) and applied, in the previous section, to the case of DSR. First, we must determine a representation of the generators in terms of the canonical phase space variables $(x^\mu;p_\mu)\equiv({c}t,x;p_0,p_1)$, with Poisson brackets (\ref{Poisson brackets canonical}) defined by $\{p_\mu,x^\nu\}=\delta_\mu^\nu$.
A convenient representation of the de Sitter generators is
\begin{equation}
\frac{E}{c} = p_0 - \frac{H}{c} x p_1,
\qquad
P = p_1,
\label{eq:dS_rep_EP}
\end{equation}
and
\begin{equation}
N = - x p_0 - \left(\frac{1-e^{-2Ht}}{2H}c - \frac{H}{2c}x^2\right)p_1 .
\label{eq:dS_rep_N}
\end{equation}
Note, starting from these expressions, that the charge $E$ corresponding to a temporal translation, which we can interpret as energy, is equal to ${c}p_0$ only locally, that is, when $x=0$.

Substituting \eqref{eq:dS_rep_EP}--\eqref{eq:dS_rep_N} into the Casimir invariant \eqref{eq:dS_casimir}
yields (after a cancelation of terms) the Hamiltonian constraint
\begin{equation}
{\cal H} = {\cal C} - m^2c^2 = p_0^2 - e^{-2Ht} p_1^2 - m^2c^2 \qquad
\equiv \quad p_0^2 - \frac{p_1^2}{a^2(t)} - m^2c^2 \ .
\label{de Sitter Hamiltonian}
\end{equation}
For a massless particle, by setting the Hamiltonian constraint to 0 and choosing the positive solution, we find
\begin{equation}
p_0(p_1) = e^{-Ht} |p_1| \qquad 
\equiv \quad \frac{|p_1|}{a(t)} \ ,
\label{eq:P0P1_massless}
\end{equation}
where we have also expressed the results in terms of the (de Sitter) scale factor.

The velocity of a photon propagating along the positive $x$ direction is then given by\footnote{Remember that $p_1$ with lower index has direction opposite to the one of $v$, so that if the particle is propagating in the positive $x$ direction $p_1$ is negative, and $p_1 = -|p_1|$.} \begin{equation}
v_\text{ph} = \frac{dx(t)}{dt} = \frac{\{{\cal H},x\}}{\{{\cal H},t\}} \Big|_{{\cal H}=0} = - c \frac{\partial p_0(p_1)}{\partial p_1}= c e^{-H t} \qquad \equiv \quad \frac{c}{a(t)} \ .
\end{equation}
Integrating the last expression we obtain the photon's trajectory
\begin{equation}
x(t) = x(t_0) +c \int_{t_0}^t \frac{d\bar{t}}{a(\bar{t})} = x(t_0) + \frac{e^{-H t_0} - e^{-H t}}{H} c \ .
\end{equation}

\begin{figure}[h!]
\centering
\begin{tikzpicture}
\begin{axis}[
    xmin=-1.0, xmax=5.5,
    ymin=-1.1, ymax=3,
    axis lines=middle,
    axis line style={very thick,black},
    ticks=none,
    clip=false,
    % Arrowheads on axes
    extra x ticks={6.15},
    extra x tick labels={},
    extra x tick style={tick style={draw=none}, major tick length=0pt},
    extra y ticks={1.32},
    extra y tick labels={},
    extra y tick style={tick style={draw=none}, major tick length=0pt},
    axis equal image,
]

% ---- Parameters (any convenient numbers; labels stay symbolic) ----
\pgfmathsetmacro{\H}{0.533}      % H > 0
\pgfmathsetmacro{\c}{1}      % c > 0
\pgfmathsetmacro{\asym}{\c/\H} % c/H

% ---- Main curve: x(t) = (1 - e^{-Ht}) * c/H  ----
\addplot[
    domain=-0.75:6,
    samples=400,
    very thick,
    draw=%yellow!80!orange
    violet
] ({x},{(1-exp(-\H*x))*\asym});

% ---- Horizontal asymptote y = c/H (dashed) ----
\addplot[
    domain=-0.1:6,
    samples=2,
    dashed,
    thick,
    black
] ({x},{\asym}); 

% ---- Axis arrowheads + labels ----
\node[anchor=west,scale=1.2] at (axis cs:5.5,0) {$t$};
\node[anchor=south,scale=1.2] at (axis cs:0,3) {$x$};

% ---- Labels for c/H ----
\node[
  anchor=east,
  scale=1.1,
  xshift=-2pt
] at (axis cs:0,\asym) {$\dfrac{c}{H}$};

% ---- Diagonal line x = ct (with c=1, so x=t) ----
\addplot[
    domain=-1:3,
    samples=2,
    thick,
    gray,
    dashed
] ({x},{\c*x});
\node[anchor=south west, scale=1.1, gray] at (axis cs:3.1,2.75) {$x(t)=ct$};

% ---- Equation annotation ----
\node[anchor=west,scale=1.0] at (axis cs:2.6,0.99)
{$x(t)=\dfrac{1-e^{-Ht}}{H}\,c$};

\end{axis}
\end{tikzpicture}
\caption{Spacetime diagram illustrating the trajectory of a massless particle (e.g. a photon) in a de Sitter spacetime. 
The propagation is described in 1+1 dimensional \emph{comoving coordinates}. In these coordinates, the positions of points is remain fixed with respect to cosmological time. Locally, at the origin of the reference frame, the photon has speed $c$. The expansion of the universe manifests itself as an (apparently) progressive slowing down of the photon as it propagates into the future, so that it never reaches the point at a distance $c/H$, corresponding to the cosmological horizon, where the recession velocity due to the expansion of the universe equals the speed of light. The translations are "$H$-deformed" so that the same diagram holds if one considers the frame's origin to be at any point along the photon trajectory.}
\label{fig: deSitter trajectory}
\end{figure}
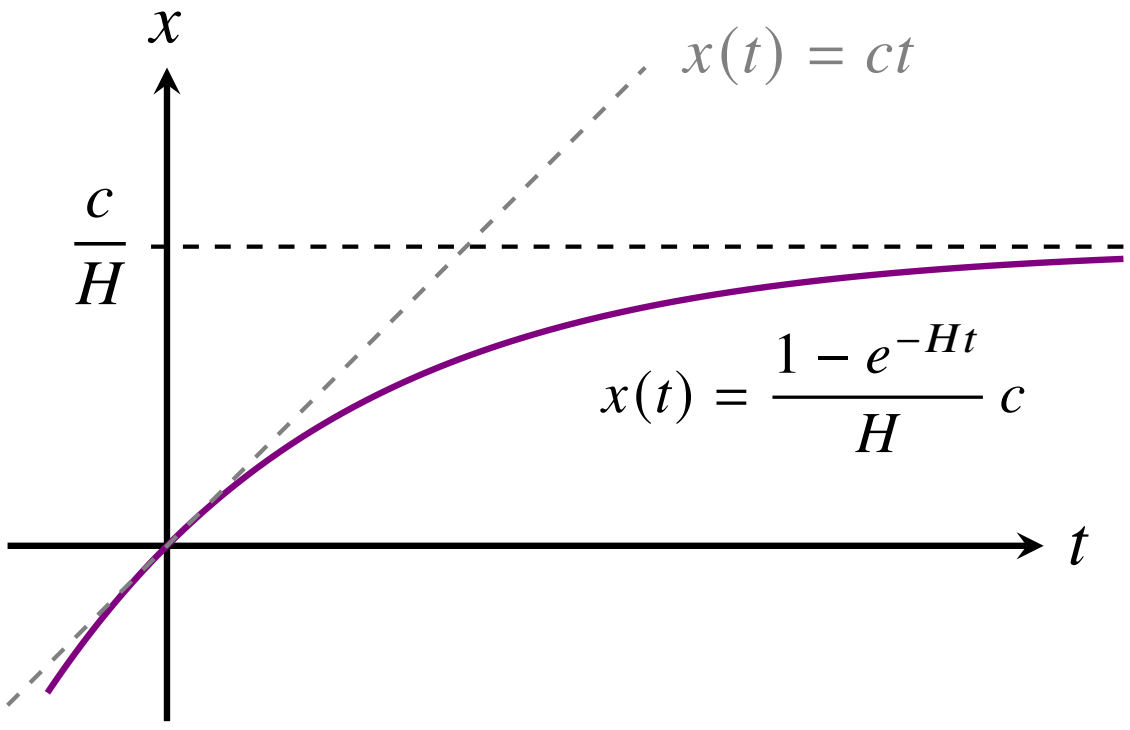

As shown in Fig.~\ref{fig: deSitter trajectory}, in comoving coordinates the photon apparently ``slows down'' in its future trajectory, asymptotically approaching $x=c/H$ for $t_0=0$ and $x(t_0)=0$. This apparent slowing down is a coordinate artifact. The coordinate speed is $c/a(t)$, while the locally measured speed remains $c$. However, because the universe is expanding, the physical distance between comoving points that are further apart grows more rapidly. In de Sitter spacetime, the distance at which the recession speed reaches $c$ coincides with the proper radius $c/H$ of the {\em cosmological event horizon}. Its comoving radius is $c/[a(t)H]$\footnote{Notice however that in a pure ``de Sitter relativity'', where there is not a preferred spacetime origin, the effect is purely relativistic. If we perform a (space and time) translation to a point in the future along the photon's trajectory, the photon's speed will still be $c$ at the origin, locally to the observer, and the horizon will still be at a proper distance $x=c/H$.}. 
The horizon is generated by the expansion of the universe, the  rate of which is governed by the Hubble parameter, in this case the constant $H$.

%\begin{figure}[h!]
%\centering
%\includegraphics[scale=0.4]{fig_deSitter}
%\caption{BLABLABLABLABLA}
%\end{figure}

\subsection{Time delay in a LIV-de Sitter and LIV-FLRW expanding spacetime}
\label{sec: LIV-expanding}

As done for the flat case, we consider a Planck-scale leading order term modifying the standard Hamiltonian, which in this case is given by (\ref{de Sitter Hamiltonian}). A natural first attempt is to modify the Hamiltonian by adding a term that breaks the Lorentz transformations, while leaving the translations in spacetime invariant. While in flat spacetime this is straightforward, since any function of the momenta will commute with the generators of translations, when we modify the symmetries of de Sitter spacetime, the extra time-scale $H^{-1}$ causes functions of the spatial momentum $p_1$ to be no longer invariant under both space and time translations, since $\{E,p_1\} = H p_1$. It is easy to show, however, that the term $p_1/a(t) \equiv p_1 e^{-Ht}$ is invariant under time translations. 
Using the phase-space representations (\ref{eq:dS_rep_EP}) and the canonical phase-space relations, it is straightforward to see that (recall that $x^0=ct$)
\begin{equation}
\{P,a(t)\}=0\ ,
\qquad
\{E,a(t)\}=H\,a(t)\ .
\end{equation}
It follows that $\{P,p_1/a(t)\}=0$ and, considering also that
\begin{equation}
\{E,p_1\} = H p_1 \ , 
\end{equation}
that
\begin{equation}
\left\{E,\frac{p_1}{a(t)}\right\}
=
\frac{1}{a(t)}\{E,p_1\}
-
\frac{p_1}{a^{2}(t)}\{E,a(t)\}
=
\frac{1}{a(t)} H p_1
-
\frac{p_1}{a^{2}(t)} H a(t)
= 0 .
\end{equation}
Therefore, any modification of the dispersion relation involving
terms proportional to $\tfrac{p_1}{a(t)}$ preserves de Sitter translations.
Conversely, any momentum-dependent term with a different time dependence would break translations in the de Sitter limit.

Let us therefore start from the minimum requirement of introducing into the Hamiltonian a modification term that, in the de Sitter limit, breaks only Lorentz transformations. Since the procedure for deriving the time delay is essentially the same whether one considers an FLRW model with Lorentz invariance violation (LIV-FLRW) or a de Sitter model with such a violation (LIV-de Sitter), we shall describe this procedure for the more general case, i.e. the LIV-FLRW model. We then start with the LIV-FLRW Hamiltonian\footnote{Essentially, this is the same Hamiltonian examined in~\cite{piranJCAP2008}, although here we employ the ``covariant'' Hamiltonian formalism (modified by LIV) described earlier~\cite{DSRFLRW}; consequently, the derivation of the time delay differs slightly from the one proposed in~\cite{piranJCAP2008}, while still leading to the same result.}
\begin{equation}
\mathcal{H}_{\text{LIV}} \simeq
p_0^2 - \frac{p_1^2}{a^2(t)} + \liv  p_0 \frac{p_1^2}{a^2(t)} \ .
\label{eq:LIV_dS_constraint}
\end{equation}
For a massless particle we set to zero the last expression and obtain
\begin{equation}
p_0(p_1)
\simeq 
\frac{|p_1|}{a(t)} \left(1-\frac{\liv}{2}\frac{|p_1|}{a(t)}\right) \ .
\label{eq:P0_solution_LIV}
\end{equation}
The coordinate velocity is obtained, as before, by using the expressions (\ref{coordinate velocity SR}) and (\ref{coord_wave_velocity_SR}) for the Hamiltonian (\ref{eq:LIV_dS_constraint}) (expressions which are valid whenever the phase space is canonical) so that, from (\ref{eq:P0_solution_LIV}), for a photon propagating along the positive $x$ direction (recalling that, in that case, $p_1=-|p_1|$),
\begin{equation}
v = - c \frac{\partial p_0(p_1)}{\partial p_1} = c \frac{\partial p_0(p_1)}{\partial |p_1|} \simeq \frac{c}{a(t)}\left(1-\liv \frac{|p_1|}{a(t)}\right) \ .
\label{velocity LIV-FLRW}
\end{equation}

Let us now consider the simultaneous emission of a soft  and a hard photon from a distant source. Within the LIV approach, we can rely on a description of a single observer located at the detector, so that $x_{\rm det}=0$.
By integrating the velocity (\ref{velocity LIV-FLRW}) and imposing the condition that the soft photon is detected at the origin of the reference frame, we obtain the relation
\begin{equation}
0 = x^s(t_\text{det}^s) = x^s(t_\text{em}^s) + c\int_{t_\text{em}^s}^{t_\text{det}^s} \frac{d\bar{t}}{a(\bar{t})} \ .
\label{soft photon LIV-FLRW}
\end{equation}
Similarly, for the hard photon
\begin{equation}
\begin{split}
0 & = x^h(t_\text{det}^h) \simeq x^h(t_\text{em}^h) + c\int_{t_\text{em}^h}^{t_\text{det}^h} \frac{d\bar{t}}{a(\bar{t})} - \liv c |p_1^h| \int_{t_\text{em}^h}^{t_\text{det}^h} \frac{d\bar{t}}{a^2(\bar{t})} \\ &
\simeq x^h(t_\text{em}^h) + c \int_{t_\text{em}^h}^{t_\text{det}^s} \frac{d\bar{t}}{a(\bar{t})} +  \underbrace{ c \int_{t_\text{det}^s}^{t_\text{det}^h} \frac{d\bar{t}}{a(\bar{t})}}_{\text{ \normalsize $ \simeq \frac{c \Delta t}{a(t_\text{det})} \simeq c \Delta t$}} - \liv c |p_1^h| \int_{t_\text{em}^h}^{t_\text{det}^s} \frac{d\bar{t}}{a^2(\bar{t})} \ ,
\end{split}
\label{hard photon LIV-FLRW}
\end{equation}
where in the last passage we used the fact that the time delay $\Delta t = t_\text{det}^h - t_\text{det}^s $ is small, with $H_0 \Delta t= \mathcal{O}( \liv E^{h}/c)$ at fixed redshift, and that $a(t_\text{det}) \simeq 1 $ at 0th order in $\liv$, since the detection of the soft photon is assumed to occur at the present cosmological time (which we can set to zero in de Sitter spacetime).
Subtracting (\ref{soft photon LIV-FLRW}) from (\ref{hard photon LIV-FLRW}), and noticing that, due to simultaneous emission, $x^h(t_\text{em}^h) = x^s(t_\text{em}^s)$, and $t_\text{em}^h = t_\text{em}^s$ so that the two integrals cancel each other, we find the time delay
\begin{equation}
\Delta t \simeq \liv |p_1^h| \int_{t_\text{em}^s}^{t_\text{det}^s} \frac{d\bar{t}}{a^2(\bar{t})} \ .
\end{equation}
Finally, let us use the relation (\ref{z(a)}) and (\ref{redshift scale factor conversion}) to rewrite the time delay in terms of the redshift of the source:
\begin{equation}
\Delta t \simeq - \liv |p_1^h| \int_{z(t_\text{em}^s)}^{z(t_\text{det}^s)} \frac{1+\bar{z}}{H(\bar{z})}d\bar{z} = \frac{\liv E^h}{{c}} \int_{0}^{z} \frac{1+\bar{z}}{H(\bar{z})}d\bar{z}  \ ,
\label{time delay LIV-FLRW}
\end{equation}
where we denoted by $z=z(t_\text{em})$ the redshift of the source, and considered that at present time $z(t_\text{det}^s)=0$. Moreover, at detection, $E^{h}=cp_0^{h},$ so that $| p_1^h| \simeq E^h/c$ at zeroth order in $\liv$.

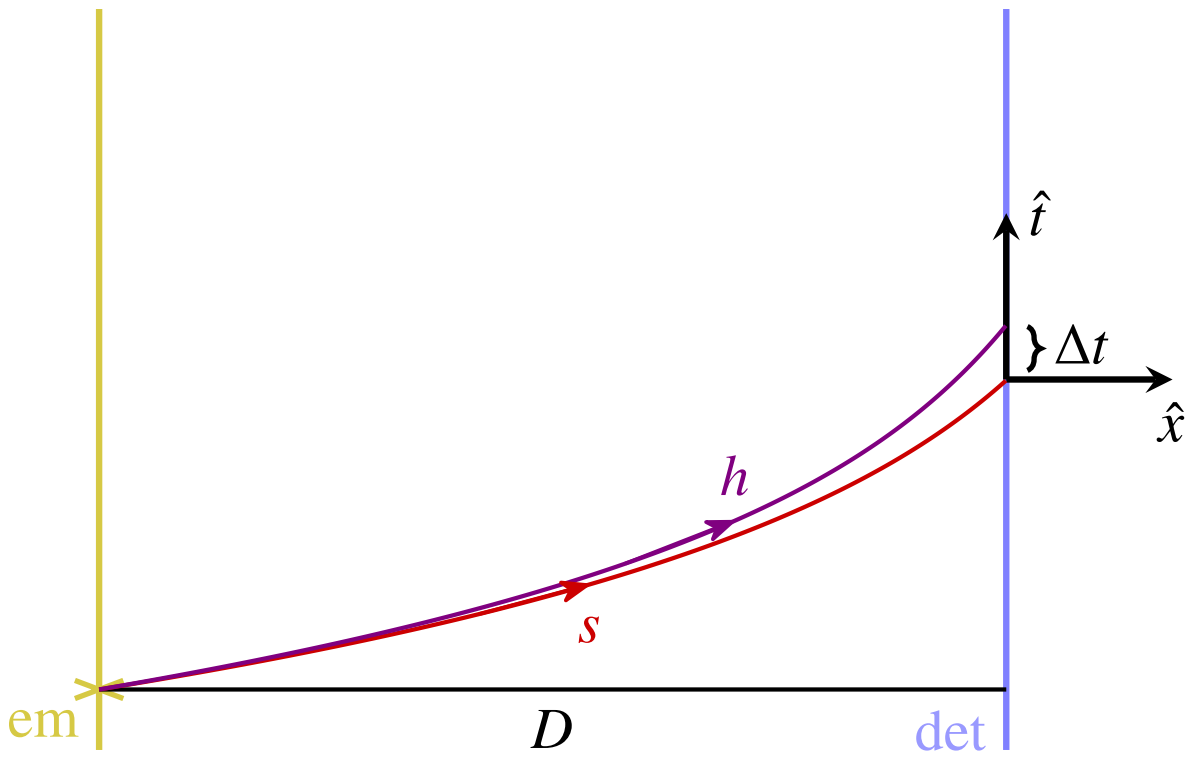
\begin{figure}[h!]
\centering
\begin{tikzpicture}[x=1cm,y=1cm,>=stealth]

  % parameters
  \def\D{6}
  \def\tTop{4.5}
  \def\tBot{-0.4}
  \def\tarr{2.05}
  \def\Dt{0.39}   % <-- HARD arrival delay (modifiable)
  \def\H{0.85}
  \def\ts{2.05}

  % worldlines
  \draw[line width=1.2pt, yellow!80!black] (0,\tBot) -- (0,\tTop);
  \draw[line width=1.2pt, blue!50] (\D,\tBot) -- (\D,\tTop);

  % emission marker
  \draw[yellow!80!black, line width=1pt]
    (-0.16,-0.06)--(0.16,0.06)
    (-0.16,0.06)--(0.16,-0.06);
  \node[below left, text=yellow!80!black] at (0,0) {$\mathrm{em}$};
  \node[below left, text=blue!40] at (\D,0) {$\mathrm{det}$};

  % baseline
  \draw[-,thick] (0,0)--(\D,0);
  \node[below] at (\D/2,0) {$D$};

  % frame at B (soft arrival)
  \begin{scope}[shift={(\D,\tarr)}]
    \draw[->,line width=1.2pt] (0,0)--(1.1,0) node[below] {$\hat x$};
    \draw[->,line width=1.2pt] (0,0)--(0,1.1) node[right] {$\hat t$};
  \end{scope}

  % normalisations
  \pgfmathsetmacro{\alphaS}{(1-exp(-\H*\tarr))/\D}
  \pgfmathsetmacro{\alphaH}{(1-exp(-\H*(\tarr+\Dt)))/\D}
  \pgfmathsetmacro{\yscale}{\H/\alphaS}

  % soft photon
  \draw[thick, red!80!black]
    plot[smooth,samples=380,domain=0:\D]
    ({\x},{-ln(1-\alphaS*\x)/\H});

  % hard photon (same start, delayed arrival)
  \draw[thick, violet]
    plot[smooth,samples=380,domain=0:\D]
    ({\x},{-ln(1-\alphaH*\x)/\H});

  % arrows on curves
  \def\psA{0.42}\def\psB{0.54}
  \pgfmathsetmacro{\xSone}{\psA*\D}
  \pgfmathsetmacro{\xStwo}{\psB*\D}
  \pgfmathsetmacro{\tSone}{-ln(1-\alphaS*\xSone)/\H}
  \pgfmathsetmacro{\tStwo}{-ln(1-\alphaS*\xStwo)/\H}

  \draw[red!80!black,line width=0.7pt,-{Stealth[scale=1.1,round]}]
    (\xSone,\tSone)--(\xStwo,\tStwo);

  \def\phA{0.58}\def\phB{0.70}
  \pgfmathsetmacro{\xHone}{\phA*\D}
  \pgfmathsetmacro{\xHtwo}{\phB*\D}
  \pgfmathsetmacro{\tHone}{-ln(1-\alphaH*\xHone)/\H}
  \pgfmathsetmacro{\tHtwo}{-ln(1-\alphaH*\xHtwo)/\H}

  \draw[violet,line width=0.7pt,-{Stealth[scale=1.1,round]}]
    (\xHone,\tHone)--(\xHtwo,\tHtwo);
    
% dashed arrival times
  %\draw[dashed,gray] (0,\tarr)--(\D,\tarr);
  
  % labels
  \node[red!80!black,fill=white,inner sep=1pt]
    at (\xStwo,{\tStwo-0.30}) {$s$};
  \node[violet,fill=white,inner sep=1pt]
    at (\xHtwo,{\tHtwo+0.30}) {$h$};

% closing brace ( })
  \def\trim{0.04}
  \draw[
    decorate,
    decoration={brace,amplitude=2.5pt},
    line width=1.0pt
  ]
    (\D+0.14,\ts+\Dt-\trim)--(\D+0.14,\ts+\trim+0.02);

  % delta t formula
  \node[right,scale=1] at (\D+0.18,\ts+0.6*\Dt)
    {$\Delta t$};

\end{tikzpicture}
\hfill
\caption{Time delay due to in-vacuo dispersion in a LIV scenario for an expanding spacetime. A hard (high-energy) photon and a soft (low-energy) photon are emitted simultaneously from a source (the emitter) at a (comoving) distance $D$ from the detector.
Due to the energy dependence of the particles' speed (in-vacuo dispersion), the hard photon accumulates a time delay at the detector during its propagation, with an additional contribution arising, in this case, from spacetime curvature/expansion.
For the LIV case, we can rely on the description based on a single, preferred reference frame of an observer at the detector, considered to be \emph{at rest with respect to the quantum gravity aether}.}

\end{figure}

It is customary to write the time delay in terms of a redshift-dependent ``distance factor'' $D(z)$ which in this case, for  a $\Lambda$CDM cosmology, takes the form
\begin{equation}
D_{\text{LIV}}(z) = \frac{1}{H_0} \int_0^z \frac{1+\bar{z}}{\sqrt{\Omega_\Lambda+\Omega_m(1+\bar{z})^3}} d\bar{z} \ ,
\end{equation}
so that the time delay can be written as
\begin{equation}
{\Delta t}_{\text{LIV}} \simeq \frac{\liv E^h}{{c}} D_{\text{LIV}}(z) \ .
\end{equation}
This is exactly the formula for the LIV time delay that was obtained in~\cite{piranJCAP2008}.

In the  LIV-de Sitter limit, where $H=\text{const.}$, the formula (\ref{time delay LIV-FLRW}) can be easily integrated, and the time delay reduces to
\begin{equation}
\Delta t_{\rm LIV}^{\rm dS}(z) = \frac{\liv E^h}{{c}}
\frac{z+z^2/2}{H}\,.
\label{time delay LIV-deSitter}
\end{equation}

\subsection{Time delay in a DSR-de Sitter and DSR-FLRW expanding spacetime}
\label{sec: DSR-expanding}

Unlike the LIV case, in DSR we must start from a modification of the symmetry algebra~\cite{DSRdeSitter,DSRFLRW}, rather than from the phase-space Hamiltonian.
The DSR procedure, which consists of a symmetry deformation, requires that all 10 relativistic symmetries be available to start with. This is possible in de Sitter spacetime, which is maximally symmetric, but not in FLRW spacetime, which is not invariant under time translation and boosts.
There is, however, a technique that allows us to derive significant predictions also within the DSR description of time delays in a deformed FLRW expanding spacetime.
We will now illustrate the DSR procedure for obtaining time delays in a deformed de Sitter spacetime and briefly discuss, at the end, how it can be generalized to the DSR-FLRW case.

In 1+1 dimensions,  we can postulate the following leading order deformation of the de Sitter Casimir (\ref{eq:dS_casimir}):
\begin{equation}
{\cal C} \simeq \frac{E^2}{c^2}-P^2-2\frac{H}{c}N P + \ell \frac{E}{c} P^{2}.
\label{eq:p8_casimir}
\end{equation}
An algebra deformation compatible with ${\cal C} $ is
\begin{equation}
[E,P]=HP, \; \; [N,E]=cP + HN - \ell E P, \; \; [N,P]=\frac{E}{c}+\frac{\ell}{2}P^2.
\label{eq:p8_algebra}
\end{equation}
A representation in terms of canonical phase-space coordinates is:
\begin{equation}
\frac{E}{c} \simeq p_{0} -\frac{H}{c} x p_{1}-\frac{1}{2}\ell p_{1}^{2},
\qquad
P=p_{1},
\label{eq:p8_rep_Ep}
\end{equation}
\begin{equation}
N = - xp_{0} - \left( \frac{1-e^{-2Ht}}{2H}c -\frac{H}{2c}x^{2} \right)p_{1}.
\label{eq:p8_rep_N}
\end{equation}

From this representation, we can easily calculate the action of the translation generators on spacetime coordinates:
\begin{equation}
\{E,t\}=1,
\qquad
\{E,x\} \simeq -Hx - \ell p_1 c,
\qquad
\{P,t\}=0,
\qquad
\{P,x\}=1.
\label{eq:p8_brackets_notice}
\end{equation}
Notice that the action of time translation depends on the particle's momentum. The situation is similar to the one we encountered in Sec.~\ref{sec: DSR time delays in k-Minkowski} when dealing with the DSR description of time delays with noncommutative spacetime coordinates. In this case as well, the momentum-dependence of the spacetime translations makes it necessary to consider the description of the propagation from the point of view of different observers local to the particles, to take into account possible relative locality effects.

We consider again the simultaneous emission of a high-energy and a low-energy photon from a distant source. In order to calculate the photons' trajectories, let us first rewrite the Hamiltonian constraint ${\cal H} = {\cal C} - m^2 {c^2}$ in terms of phase space variables. For massless particles, substituting relations \eqref{eq:p8_rep_Ep}--\eqref{eq:p8_rep_N} in (\ref{eq:p8_casimir}),
we have that
\begin{align}
\mathcal{H}
& \simeq
p_{0}^{2}
-2\frac{H}{c}x\,p_{0}p_{1}
+\frac{H^2}{c^2}x^{2}p_{1}^{2}
 - \ell p_{0}p_{1}^{2}
\nonumber\\
&\quad
+ \ell \frac{H}{c}x\,p_{1}^{3}
-p_{1}^{2}
+2\frac{H}{c}x\,p_{0}p_{1}
+p_{1}^{2}
\nonumber\\
&\quad
-e^{-2Ht}p_{1}^{2}
-\frac{H^2}{c^2}x^{2}p_{1}^{2}
+\ell p_{0}p_{1}^{2}
-\ell \frac{H}{c}x\,p_{1}^{3}
\nonumber\\
&=
p_{0}^{2}-e^{-2Ht}p_{1}^{2}
\equiv
p_{0}^{2}-\frac{p_{1}^{2}}{a^{2}(t)}.
\label{eq:p8_H_simplify}
\end{align}
We see from the last relation that the photon dispersion relation is undeformed when written in terms of the canonical momenta $p_0$ and $p_1$.
Setting to zero the Hamiltonian constraint, we obtain
\begin{equation}
p_{0}(p_1)=\frac{|p_{1}|}{a(t)} \ ,
\label{eq:p8_P0_of_P1}
\end{equation}
and, for a photon propagating along the positive $x$ direction (so that $p_1=-|p_1|$), the (coordinate) velocity is therefore
\begin{equation}
v_{\mathrm{ph}}
=
- c \frac{\partial p_{0}(p_1)}{\partial p_{1}}
=
c \frac{\partial p_{0}(p_1)}{\partial |p_{1}|}
=
\frac{c}{a(t)}
=
e^{-Ht}c .
\label{eq:p8_vph}
\end{equation}
Integrating the velocity we obtain the photons' trajectories,
\begin{equation}
x(t)=x(t_{0})+\int_{t_{0}}^{t}\frac{c\,d\bar t}{a(\bar t)}
=
x(t_{0})+\frac{e^{-Ht_{0}}-e^{-Ht}}{H}\,c ,
\label{eq:p8_worldline}
\end{equation}
that are also undeformed: they are the standard de Sitter-spacetime photon trajectories.

Notice, however, that the choice of representation of the symmetry generators is not unique. The fact that the dispersion relation is undeformed is a consequence of the particular representation \eqref{eq:p8_rep_Ep}--\eqref{eq:p8_rep_N} we have chosen. If we had chosen a different representation, we would have obtained deformed (momentum-dependent) velocities and photon trajectories.
With the choice of representation we have made, the situation is similar to the one discussed in Sec.~\ref{sec: DSR time delays in k-Minkowski}: the photon trajectories are undeformed, but the action of translation generators on coordinates is momentum dependent.
As we have seen in sec.~\ref{sec: DSR time delays in k-Minkowski}, to calculate the expected time delays, we cannot rely solely on the photon trajectories, but we have also to consider the effect of the deformed translations.
One can prove~\cite{DSRFLRW,DSRdeSitter,DSRFLRW2} that the observational result, the time delay, does not depend on the particular choice of representation, but only on the structure of the deformed symmetry algebra.

Let us proceed then with the calculation of the time delay for this particular setting.
We consider again two observers, $A$, local to the emission, and $B$, local to the detection. Let us assume for simplicity that they are at relative rest (in comoving coordinates) with respect to each other. Their coordinates will be connected by a \emph{finite} spacetime translation. The calculation of the finite translation is less trivial than in flat (even if deformed) spacetime. This is because space and time translation generators do not commute. We define the action of a \emph{finite translation} to be given by the ordered exponential
\begin{equation}
\exp \bigl(-\chi\{P,\cdot\}\bigr) 
\exp \bigl(-\theta\{E,\cdot\}\bigr) \ ,
\label{eq:p8_finite_translation}
\end{equation}
where $\chi$ and $\theta$ are respectively space and time translation parameters.
Computing this action on phase space coordinates, one finds, at leading order in the deformation, that $B$'s and $A$'s coordinates are connected by the relations
\begin{equation}
x^{B}=e^{H\theta}\left(x^{A}-\chi \right) + \ell\,p_1^{A}\frac{\sinh(H\theta)}{H} c, \qquad t^{B}=t^{A}-\theta, \qquad p_1^{B}=e^{-H\theta}p_1^{A} \ .
\label{eq:p8_AB_map}
\end{equation}

Consider first the soft photon trajectory described by observer $A$. Setting to 0 the time of emission $t^A_{\text{em}}=0$, the trajectory is
\begin{equation}
x^{A}_{s}(t^A)
=
\frac{1-e^{-Ht^A}}{H} c.
\label{eq:p8_soft_worldline_A}
\end{equation}
Calling $T$ and $D$ the (comoving) time and space distances of the detection point for $A$, from the trajectory (\ref{eq:p8_soft_worldline_A}) we obtain the relations
\begin{equation}
t^{A}_{s,\mathrm{det}}=T,
\qquad
x^{A}_{s,\mathrm{det}}=\frac{1-e^{-HT}}{H}c=D.
\label{eq:p8_soft_det_A}
\end{equation}
Requiring observer $B$ to be at the detection of the soft photon, so that $x^{B}_{s,\mathrm{det}}= t^{B}_{s,\mathrm{det}}=0$,
\begin{equation}
0=x^{B}_{s,\mathrm{det}}=e^{H\theta}(D-\chi),
\qquad
0=t^{B}_{s,\mathrm{det}}=T-\theta,
\end{equation}
which implies that the translation parameters are
\begin{equation}
\chi=D,
\qquad
\theta=T.
\label{eq:p8_fix_x_theta}
\end{equation}

Consider now the hard photon's trajectory described by observer $B$,
\begin{equation}
x^{B}_{\mathrm{h}}(t^B_h)
=
x^{B}_{h,\mathrm{em}}
+ c \int_{t^{B}_{h,\mathrm{em}}}^{t^B_h}
\frac{d\bar t}{a(\bar t)} \ .
\label{eq:p8_hard_worldline_B}
\end{equation}
Since $B$ is at rest w.r.t. the detector, $x^{B}_{h}(t^{B}_{h,\mathrm{det}})=0$. Thus, at $t^{B}_{h} =t^{B}_{h,\mathrm{det}} $, (\ref{eq:p8_hard_worldline_B}) can be set to 0, and we obtain, splitting the integral between $t^{B}_{s,\mathrm{det}}=0$ and $t^{B}_{h,\mathrm{det}}$,
\begin{equation}
0 =
x^{B}_{h,\mathrm{em}}
+ c \int_{t^{B}_{h,\mathrm{em}}}^{0}
\frac{d\bar t}{a(\bar t)} + c \Delta t \ ,
\label{detection hard}
\end{equation}
where  the time delay emerges from the splitting of the integral (remember that $t^{B}_{s,\mathrm{det}}=0$) as
\begin{equation}
\int_{t^{B}_{s,\mathrm{det}}}^{t^{B}_{h,\mathrm{det}}}
\frac{d\bar t}{a(\bar t)} 
\simeq \frac{1}{a(0)} \int_{t^{B}_{s,\mathrm{det}}}^{t^{B}_{h,\mathrm{det}}} d\bar t 
= t^{B}_{h,\mathrm{det}} - t^{B}_{s,\mathrm{det}} = \Delta t \ ,
\end{equation}
and $a(t^B=0)=1$ since the detection is supposed to happen at ``present cosmological time''.
Now, from the relations (\ref{eq:p8_AB_map}), we obtain, since $x^{A}_{h,\mathrm{em}}=t^{A}_{h,\mathrm{em}}=0$, that
\begin{equation}
x^{B}_{h,\mathrm{em}}
\simeq
- D\,e^{HT}
+ \ell\,p_1^{A}\frac{\sinh(HT)}{H}c,
\qquad
t^{B}_{h,\mathrm{em}}=-T \ .
\label{eq:p8_hard_em_B}
\end{equation}
Then, the integral left in (\ref{detection hard}) can be easily computed to be
\begin{equation}
c \int_{t^{B}_{h,\mathrm{em}}}^{0}
\frac{d\bar t}{a(\bar t)} = \frac{e^{HT}-1}{H} c= D e^{HT}
\end{equation}
and substituting it, together with (\ref{eq:p8_hard_em_B}), in (\ref{detection hard}), we obtain
\begin{equation}
\Delta t
=
- \ell\,p_1^{B}\,e^{HT}\frac{\sinh(HT)}{H}
=
\ell\,|p_1^{B}|\,\frac{e^{2HT}-1}{2H},
\label{eq:p8_delay_HT}
\end{equation}
where we used (\ref{eq:p8_AB_map}) to re-express the result in terms of $|p_1^B| = - p_1^B$  (the minus sign coming from the fact that the photon is propagating along the positive $x$ direction), the momentum measured at the detector.
We can finally rewrite the time delay in terms of the redshift of the source using the relation
\begin{equation}
z=\frac{1}{a(t_{\mathrm{em}})}-1=e^{HT}-1 \ .
\label{eq:p8_z_relation}
\end{equation}
Considering also that at detection (at present time) the magnitude of the photon momentum is equal, at zeroth order in $\ell$, to the measured energy $E^{h}$ divided by $c$, $|p_1^{B}|(t^B_{h, \text{det}}) \simeq \frac{E^{h}}{c}$, we obtain
\begin{equation}
{\Delta t}^{\text{dS}}_{\text{DSR}}
=
 \frac{\ell\,E^{h}}{{c}}\,\frac{z+z^{2}/2}{H}.
\label{eq:p8_delay_z}
\end{equation}
This is exactly the same time delay (\ref{time delay LIV-deSitter}) we have obtained for the LIV scenario considered in the previous section.

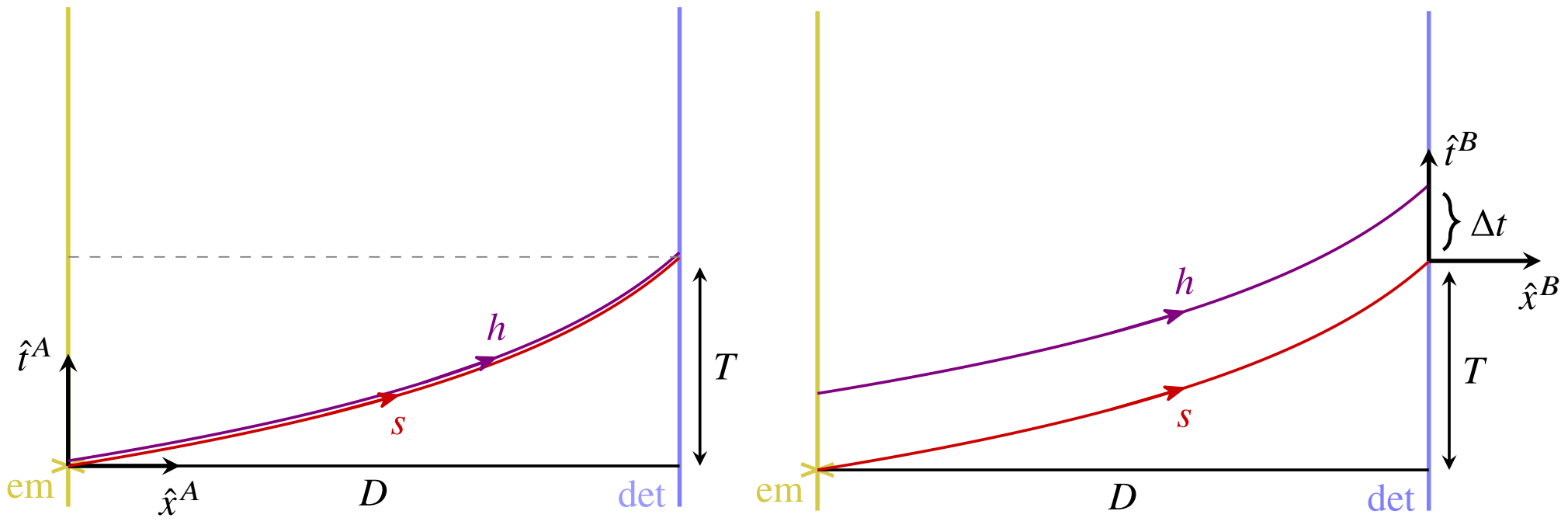
\begin{figure}[h!]
\centering
\resizebox{0.85\textwidth}{!}{
% =========================
% LEFT PANEL
% =========================
\begin{minipage}[c]{0.48\textwidth}
\centering
\begin{tikzpicture}[x=1cm,y=1cm,>=stealth]

  % parameters
  \def\D{6.0}
  \def\tTop{4.5}
  \def\tBot{-0.4}
  \def\tarr{2.05}
  \def\epsL{0.05}
  \def\H{0.85}

  % worldlines
  \draw[line width=1.2pt, yellow!80!black] (0,\tBot) -- (0,\tTop);
  \draw[line width=1.2pt, blue!50] (\D,\tBot) -- (\D,\tTop);

  % emission marker
  \draw[yellow!80!black, line width=1pt]
    (-0.16,-0.06)--(0.16,0.06)
    (-0.16,0.06)--(0.16,-0.06);
  \node[below left, text=yellow!80!black] at (0,0) {$\mathrm{em}$};
  \node[below left, text=blue!40] at (\D,0) {$\mathrm{det}$};

  % baseline
  \draw[-,thick] (0,0)--(\D,0);
  \node[below] at (\D/2,0) {$D$};

  % frame at A
  \draw[->,line width=1.2pt] (0,0)--(1.1,0) node[below] {$\hat x^{A}$};
  \draw[->,line width=1.2pt] (0,0)--(0,1.1) node[left] {$\hat t^{A}$};

  % inverted-function normalization
  \pgfmathsetmacro{\alphaL}{(1-exp(-\H*\tarr))/\D}

  % soft photon
  \draw[thick, red!80!black]
    plot[smooth,samples=180,domain=0:\D]
    ({\x},{-ln(1-\alphaL*\x)/\H});

  % hard photon
  \draw[thick, violet]
    plot[smooth,samples=180,domain=0:\D]
    ({\x},{\epsL - ln(1-\alphaL*\x)/\H});

  % arrows on curves
  \def\psA{0.42}\def\psB{0.54}
  \pgfmathsetmacro{\xSone}{\psA*\D}
  \pgfmathsetmacro{\xStwo}{\psB*\D}
  \pgfmathsetmacro{\tSone}{-ln(1-\alphaL*\xSone)/\H}
  \pgfmathsetmacro{\tStwo}{-ln(1-\alphaL*\xStwo)/\H}

  \draw[red!80!black,line width=0.8pt,-{Stealth[scale=1.1,round]}]
    (\xSone,\tSone)--(\xStwo,\tStwo);

  \def\phA{0.58}\def\phB{0.70}
  \pgfmathsetmacro{\xHone}{\phA*\D}
  \pgfmathsetmacro{\xHtwo}{\phB*\D}
  \pgfmathsetmacro{\tHone}{\epsL - ln(1-\alphaL*\xHone)/\H}
  \pgfmathsetmacro{\tHtwo}{\epsL - ln(1-\alphaL*\xHtwo)/\H}

  \draw[violet,line width=0.8pt,-{Stealth[scale=1.1,round]}]
    (\xHone,\tHone)--(\xHtwo,\tHtwo);

  % dashed lines
  \draw[dashed,gray] (0,\tarr)--(\D,\tarr);
  
  % labels
  \node[red!80!black,fill=white,inner sep=1pt]
    at (\xStwo,{\tStwo-0.30}) {$s$};
  \node[violet,fill=white,inner sep=1pt]
    at (\xHtwo,{\tHtwo+0.30}) {$h$};

  % vertical double arrow (RIGHT of detector)
  \draw[<->,thick] (\D+0.2,0)--node[right] {$T$}(\D+0.2,\tarr-0.1);

\end{tikzpicture}
\end{minipage}
\hfill
% =========================
% RIGHT PANEL
% =========================
\begin{minipage}[c]{0.48\textwidth}
\centering
\begin{tikzpicture}[x=1cm,y=1cm,>=stealth]

  % parameters
  \def\D{6.0}
  \def\tTop{4.5}
  \def\tBot{-0.4}
  \def\ts{2.05}
  \def\Dt{0.75}
  \def\H{0.85}

  % worldlines
  \draw[line width=1.2pt, yellow!80!black] (0,\tBot)--(0,\tTop);
  \draw[line width=1.2pt, blue!50] (\D,\tBot)--(\D,\tTop);

  % emission marker
  \draw[yellow!80!black,line width=1pt]
    (-0.16,-0.06)--(0.16,0.06)
    (-0.16,0.06)--(0.16,-0.06);
  \node[below left,text=yellow!80!black] at (0,0) {$\mathrm{em}$};
  \node[below left,text=blue!50] at (\D,0) {$\mathrm{det}$};

  % baseline
  \draw[-,thick] (0,0)--(\D,0);
  \node[below] at (\D/2,0) {$D$};

  % inverted-function normalization
  \pgfmathsetmacro{\alphaR}{(1-exp(-\H*\ts))/\D}

  % photons
  \draw[thick,red!80!black]
    plot[smooth,samples=180,domain=0:\D]
    ({\x},{-ln(1-\alphaR*\x)/\H});

  \draw[thick,violet]
    plot[smooth,samples=180,domain=0:\D]
    ({\x},{\Dt - ln(1-\alphaR*\x)/\H});

  % arrows
  \def\psA{0.48}\def\psB{0.60}
  \pgfmathsetmacro{\xSone}{\psA*\D}
  \pgfmathsetmacro{\xStwo}{\psB*\D}
  \pgfmathsetmacro{\tSone}{-ln(1-\alphaR*\xSone)/\H}
  \pgfmathsetmacro{\tStwo}{-ln(1-\alphaR*\xStwo)/\H}

  \draw[red!80!black,line width=0.8pt,-{Stealth[scale=1.1,round]}]
    (\xSone,\tSone)--(\xStwo,\tStwo);

  \pgfmathsetmacro{\tHone}{\Dt - ln(1-\alphaR*\xSone)/\H}
  \pgfmathsetmacro{\tHtwo}{\Dt - ln(1-\alphaR*\xStwo)/\H}

  \draw[violet,line width=0.8pt,-{Stealth[scale=1.1,round]}]
    (\xSone,\tHone)--(\xStwo,\tHtwo);

  % labels
  \node[red!80!black,fill=white,inner sep=1pt]
    at (\xStwo,{\tStwo-0.30}) {$s$};
  \node[violet,fill=white,inner sep=1pt]
    at (\xStwo,{\tHtwo+0.30}) {$h$};

  % dashed arrival times
  %\draw[dashed,gray] (0,\ts)--(\D,\ts);
  %\draw[dashed,gray] (0,\ts+\Dt)--(\D,\ts+\Dt);

  % closing brace ( })
  \def\trim{0.09}
  \draw[
    decorate,
    decoration={brace,amplitude=4pt},
    line width=1.0pt
  ]
    (\D+0.14,\ts+\Dt-\trim)--(\D+0.14,\ts+\trim+0.02);

  % frame at B
  \begin{scope}[shift={(\D,\ts)}]
    \draw[->,line width=1.2pt] (0,0)--(1.1,0) node[below] {$\hat x^{B}$};
    \draw[->,line width=1.2pt] (0,0)--(0,1.1) node[right] {$\hat t^{B}$};
  \end{scope}

  % delta t formula
  \node[right,scale=1] at (\D+0.27,\ts+0.5*\Dt)
    {$\Delta t$};

  % vertical double arrow RIGHT of detector (with T)
  \draw[<->,thick] (\D+0.2,0)--node[right] {$T$}(\D+0.2,\ts-0.1);

\end{tikzpicture}
\end{minipage}
}
\caption{Time delay due to in-vacuo dispersion in a DSR scenario for an expanding spacetime. A hard (high-energy) photon and a soft (low-energy) photon are emitted simultaneously from a source (the emitter) at a (comoving) distance $D$ from the detector.
For the DSR case, we cannot rely on a description based on a single, preferred reference frame. We must instead consider two observers, $A$ and $B$, located at the emission and detection events, respectively.
As a result of the (energy-dependent) deformed translations connecting the two reference frames, the net result is the same as in the LIV framework: the hard photon accumulates a time delay during its propagation, which, in the present case, includes the same additional contribution from spacetime curvature/expansion as in the LIV case.}
\end{figure}

%\begin{figure}[h!]
%\centering
%\includegraphics[scale=0.4]{fig_timedelayDSRdeSitter}
%\caption{BLABLABLABLABLA}
%\end{figure}

A technique that has proven effective in extending the DSR result to FLRW spacetime is based on a foliation of the (deformed) FLRW background spacetime into ``slices'' of DSR-de Sitter spacetime suitably glued together. The procedure is described in~\cite{DSRFLRW}. For the deformed scenario considered in this section, based on DSR-de Sitter slices characterized by the symmetries (\ref{eq:p8_casimir})-(\ref{eq:p8_algebra}), one obtains the same result as in the LIV case, namely Eq. (\ref{time delay LIV-FLRW}), which, for a $\Lambda$CDM cosmology, reads
\begin{equation}
\Delta t_{\text{DSR}} \simeq  \frac{\ell E^h}{{c}H_0} \int_0^z \frac{1+\bar{z}}{\sqrt{\Omega_\Lambda+\Omega_m(1+\bar{z})^3}} d\bar{z}\ .
\label{time delay LIV-FLRW1}
\end{equation}
However, this equivalence does not hold in general. In more general settings, the LIV and DSR frameworks typically lead to different predictions, as we discuss below.

\subsection{General deformations of de Sitter and FLRW spacetime}

In Sec.~\ref{sec: LIV-expanding}, we started our analysis by requiring that the leading-order Lorentz-breaking term does not affect translational symmetries. This has led us, at least for massless probes, to the time delay formulas (\ref{time delay LIV-FLRW}) and (\ref{time delay LIV-deSitter}) for a LIV expanding spacetime.
If we also allow spacetime translations to be broken at the Planck scale, in the LIV case any time dependence in the term modifying the de Sitter or FLRW Hamiltonian is admissible. The calculation of the corresponding time delay is straightforward and, as a consequence, infinitely many\footnote{Some of these, based on simple assumptions about the time dependence of the modification terms in the Hamiltonian, have been studied in~\cite{DSRFLRW}. A ``curvature-induced'' LIV-FLRW model has been investigated in~\cite{curvInduced}.} different time delay behaviors are possible, parametrized by different $D_{\text{LIV}}(z)$ factors in $\Delta t_{\text{LIV}} \simeq \liv\frac{E^h}{c} D_{\text{LIV}}(z)$.

In contrast, in the DSR framework, the situation is very different. As explained in the previous section, one starts from a deformation of the de Sitter algebra. If one allows the bracket between the translation generators to be deformed as well (while preserving rotational invariance), the class of possible $\ell$-deformations of the de Sitter algebra remains finite, in the sense that it can be described in terms of a finite number of parameters. The most general first-order deformation of the $(1+1)$-dimensional de Sitter algebra\footnote{For this algebra and Casimir, we use units in which $c=1$.}, preserving analyticity and rotational invariance, can be written~\cite{DSRFLRW2} as
\begin{equation}
\begin{gathered}
[E,p]=Hp-\ell H E \bigl[(\alpha+\gamma-\sigma)p+4\mu HN\bigr]\ , \\
[N,E]
=
p + HN
-\ell\,E\bigl[(\alpha+\beta-\sigma)p+HN(\alpha+\gamma-\sigma)\bigr] \ , \\
[N,p]
=
E
+
\frac{\ell}{2}\bigl[(\alpha+2\sigma)E^{2}
+\beta p^{2}
+2 \gamma HN p
+4\mu H^{2}N^{2}\bigr] \ .
\label{general DSR-de Sitter algebra}
\end{gathered}
\end{equation}
The corresponding Casimir invariant can be written as
\begin{equation}
{\cal C}
=
E^{2}-p^{2}-2HNp
+
\ell\Bigl(
\alpha E^{3}
+\beta Ep^{2}
+2\gamma HNEp
+4\mu H^{2}N^{2}E
\Bigr).
\label{general DSR-de Sitter casimir}
\end{equation}
Here $\alpha, \beta, \gamma, \mu, \sigma$ are dimensionless parameters characterizing the deformation.

A crucial result is that the observable time delay depends only on the algebra of symmetry generators, \emph{not} on the specific representation in terms of phase-space coordinates, and is thus independent of the expression of the Hamiltonian in terms of $p_0, p_1, x, t$.
It turns out~\cite{DSRFLRW2} that, using Eqs. (\ref{general DSR-de Sitter algebra}) and (\ref{general DSR-de Sitter casimir}), the predicted time delays at linear order can be parametrized by only three phenomenological parameters. After performing the slicing procedure from de Sitter to FLRW spacetime, the general time delay can therefore~\cite{DSRFLRW2} be written as
\begin{equation}
\begin{split}
\Delta t_{\text{DSR}} =  \zeta \frac{\Delta E}{E_{P}} \int_{0}^{z}\frac{d\overline{z}\left(1 \!+\! \overline{z}\right)}{H\left(\overline{z}\right)}\Bigg[ M_1 +  & M_2\left( \! 1 \!-\! \left( \! 1 \!-\! \frac{H\left(\overline{z}\right)}{1 \!+\! \bar{z}}\int_{0}^{\overline{z}} \! \frac{d\overline{z}'}{H\left(\overline{z}'\right)}\right)^{\!2}\right) \\ & 
+ M_3\left(\! 1 \!-\! \left( \!1 \!-\! \frac{H\left(\overline{z}\right)}{1 \!+\! \bar{z}}\int_{0}^{\overline{z}}\! \frac{d\overline{z}'}{H\left(\overline{z}'\right)}\right)^{\!4}\right) \Bigg] \ ,
\end{split}
\label{general DSR-FLRW time delay}
\end{equation}
where $M_{1},\;M_{2}$  and $M_{3}$ are linear combinations of the algebraic parameters $(\alpha,\beta,\gamma,\mu,\sigma)$:
\begin{equation}
M_1= (\alpha+\beta) \,,\,\,\,\,\,\, M_2= (-\alpha-\gamma+\sigma+2\mu) \,, \,\,\,\,\,\,\, M_3=-\mu \, .
\label{DSR-FLRW parameters}
\end{equation}
From a phenomenological perspective, three independent parameters are still many~\footnote{A part of this parameter space has been explored in~\cite{magicTimeDelay}.}, but significantly fewer than the infinite class of possibilities allowed in generic LIV scenarios.
Moreover, additional theoretical assumptions may further reduce the parameter space.

Finally, it is worth stressing again that the LIV ``Jacob--Piran time-delay formula'' (\ref{time delay LIV-FLRW}) is the only one which breaks only Lorentz transformations and not translations in the de Sitter limit. 
Looking at the parameters (\ref{DSR-FLRW parameters}) and at (\ref{general DSR-de Sitter algebra}), one can notice that the Jacob-Piran time delay coincides with the DSR-FLRW time delay (and the same holds in the de Sitter limit) when the deformation affects only the Lorentz sector, leaving the translation sector of the de Sitter algebra unchanged.

\newpage

\begin{examplebox}{6 --- Phenomenological estimates of time delays. GRB neutrinos}
\textbf{Problem.}
Suppose that a neutrino with energy
\begin{equation}
E_{\nu}\sim 200~\mathrm{PeV}
\end{equation}
is emitted from a gamma-ray burst (GRB) together with photons of energies
up to
\begin{equation}
E_{\gamma}\sim 1~\mathrm{MeV},
\end{equation}
from a source at redshift $z\sim 1$. Both the neutrino and photon energies are understood to be those measured at detection.

Using the cosmological LIV time-delay formula
\begin{equation}
\Delta t
=
\zeta\,\frac{\Delta E}{E_{P}}
\int_{0}^{z}\frac{dz'}{H(z')}\,(1+z'),
\label{eq:ex3_liv_delay_flrw}
\end{equation}
with
\begin{equation}
H(z)=H_{0}\sqrt{\Omega_{\Lambda}+\Omega_{m}(1+z)^{3}},
\end{equation}
estimate the expected time delay.

\vspace{0.5cm}

\textbf{Solution.}
In this case $\Delta E\simeq E_{\nu}$.
Taking $H_{0}^{-1}\sim 10^{17}~\mathrm{s}$, {$\zeta=1$} and $z\sim 1$, the integral in
Eq.~\eqref{eq:ex3_liv_delay_flrw} is about $5 \times 10^{17}\  \text{s}$.
Therefore,
\begin{equation}
\Delta t
\sim
5 \times \frac{200~\mathrm{PeV}}{10^{19}~\mathrm{GeV}}\,
\sim
\cdot 10^{7}~\mathrm{s},
\end{equation}
corresponding to a delay of about 4 months.
\end{examplebox}

\section{Outlook}

The purpose of these lecture notes is to introduce the concepts of modifications to relativistic symmetries that emerge in the context of studies on quantum-gravity phenomenology. We have chosen to adopt a pedagogical approach, focusing on the consequences for relativistic symmetries of the scenarios that are relevant to high-energy quantum-gravity phenomenology. We have therefore left out the more formal aspects of the mathematical structures underlying these scenarios, referring the reader to the specialist literature for a more detailed treatment. Nevertheless, we have tried to provide the technical details necessary for a thorough understanding of how the new conception of spacetime (quantum spacetime) modifies special relativity within these frameworks.

Some of these new concepts may, at first glance, appear quite surprising. For this reason, we felt it appropriate to examine in some depth certain foundational aspects of special relativity that prove useful when extending its framework to the context of quantum-gravity phenomenology. In particular, we have paid special attention to the transition from Galilean relativity to special relativity, viewed from the perspective of deformations of relativistic symmetries.

The study of modified dispersion relations at the Planck scale constitutes one of the most effective tools for exploring the phenomenological implications of quantum gravity. The two main scenarios considered in this context, Lorentz invariance violation (LIV) and deformed special relativity (DSR), differ not only in their conceptual foundations but also, in some cases, in their observational predictions. LIV introduces a preferred reference frame and can give rise to significant threshold anomalies, whereas DSR deforms the algebra of relativistic symmetries while preserving the principle of relativity, generally avoiding such anomalies or limiting them to much milder effects. Both frameworks allow for in-vacuo dispersion of high-energy particles; however, in the presence of spacetime curvature, they may lead to different predictions for propagation time delays. This makes the investigation of astrophysical transients a particularly important testing ground for these scenarios.

Constraints on Planck-scale corrections have already been obtained from observations of various multimessenger astrophysical sources, ranging from gamma-ray bursts to astrophysical neutrinos~\cite{COSTreview}. The next generation of observatories aims to improve the sensitivity of these constraints and, potentially, to probe the specific redshift dependence predicted by different phenomenological models~\cite{whitePaper}.

From the theoretical side, several important problems remain open. These include completing the construction of field theories consistent with DSR symmetries, as well as embedding DSR into more fundamental candidate frameworks for quantum gravity, such as loop quantum gravity, string theory, or causal dynamical triangulations. Such investigations could help establish whether DSR emerges naturally from these approaches or requires additional theoretical structure. Another open question concerns the extension of the phenomenology of modified dispersion relations to curved spacetime in a fully covariant way, which would help clarify the interplay between Planck-scale deformations and general relativity.

At the same time, some research in quantum-gravity phenomenology is shifting its focus towards the complementary low-energy regime, investigating the interplay between gravity and quantum phenomena at accessible energy scales~\footnote{Ref. to the COST Action CA23130 BridgeQG (https://web.infn.it/BridgeQG/, www.cost.eu/actions/CA23130).}. Various studies suggest that, also in this regime, modified dispersion relations and deformed relativistic symmetries could play a significant role.

Despite the difficulties inherent in formulating a theory of quantum gravity, approaches based on modifications of relativistic symmetries offer a valuable opportunity to connect aspects of quantum-gravity theory with phenomenological observations. These notes aim to provide some of the fundamental conceptual and technical tools needed to explore this connection and navigate this field.

\appendix

\section{The \texorpdfstring{$\kappa$}{kappa}-Poincar\'e Hopf algebra}
\label{sec: k-Poincaré}

The DSR approach is naturally realized in the framework of quantum groups, in particular through the $\kappa$-Poincaré Hopf algebra. 
Originally introduced by Lukierski et al.\ \cite{lukierskiFirst} and by Majid and Ruegg~\cite{majidRuegg}, the $\kappa$-Poincaré algebra is a deformation of the ordinary Poincaré algebra controlled by a parameter $\kappa$, typically identified with the Planck scale $ \kappa \sim M_{\rm Pl} c= E_P/c $. All the structures in this appendix coincide with the ones in the lecture notes taking $\ell = - 1/\kappa$.

For a concrete example, consider the framework in the so-called bicrossproduct basis~\cite{majidRuegg}. The algebra is
\begin{equation}
\begin{gathered}\left[P_{\mu},P_{\nu}\right]=0\,\qquad\left[R_{j},R_{k}\right]= \epsilon_{jkl}R_{l}\ ,\qquad\left[N_{j},N_{k}\right]= {-} \epsilon_{jkl}R_{l}\ ,\\
\left[R_{j},P_{0}\right]=0\ ,\qquad\left[R_{j},P_{k}\right]=\epsilon_{jkl}P_{l}\ ,\qquad\left[R_{j},N_{k}\right]=\epsilon_{jkl}N_{l}\ ,\\
\left[N_{j},P_{0}\right]=P_{j}\ ,\qquad\left[N_{j},P_{k}\right]=\delta_{jk}\left(\frac{\kappa}{2}\left(1-e^{-2P_{0}/\kappa}\right)+\frac{1}{2\kappa}\mathbf{P}^{2}\right)-\frac{1}{\kappa}P_{j}P_{k}\ ,
\end{gathered}
\end{equation}
with quadratic Casimir operator
\begin{equation}
{\cal C}=4\kappa^{2}\sinh^{2}\left(\frac{P_{0}}{2\kappa}\right)-e^{P_{0}/\kappa}\mathbf{P}^{2} \ .
\end{equation}

The Hopf-algebra structure is specified by the coproduct $\Delta$, counit $\epsilon$, and antipode $S$. The coproduct acts on the generators as
\begin{equation}
\begin{gathered}\Delta P_{0}=P_{0}\otimes\mathbf{1}+{\bf 1}\otimes P_{0}\ ,\qquad\Delta P_{j}=P_{j}\otimes\mathbf{1}+e^{-P_{0}/\kappa}\otimes P_{j}\ ,\\
\Delta R_{j}=R_{j}\otimes\mathbf{1}+{\bf 1}\otimes R_{j},\\
\Delta N_{j}=N_{j}\otimes{\bf 1}+e^{-P_{0}/\kappa}\otimes N_{j}+\frac{1}{\kappa}\epsilon_{jkl}P_{k}\otimes R_{l}
\end{gathered}
\end{equation}
The co-unit satisfies $\epsilon(P_{\mu})=\epsilon(N_j)=\epsilon(R_j)=0$, corresponding to a vacuum state carrying no energy or momentum. 
The antipode acts as
\begin{equation}
\begin{gathered}\begin{gathered}S\left(P_{0}\right)=-P_{0}\ ,\qquad S\left(P_{j}\right)=-e^{P_{0}/\kappa}P_{j}\ ,\end{gathered}
\\
S\left(R_{j}\right)=-R_{j}\ ,\qquad S\left(N_{j}\right)=-e^{P_{0}/\kappa}N_{j}+\frac{1}{\kappa}\epsilon_{jkl}e^{P_{0}/\kappa}P_{k}R_{l}\ ,
\end{gathered}
\end{equation}
describing inverse momenta and boosts.

Altogether, the Hopf algebra structure consists of four distinct elements, together with the following physical interpretations:
\begin{itemize}
    \item The algebra structure, which represents single particle symmetries.
    \item Coproduct structure, which gives rules for composition of systems.
    \item Counit, the action on the vacuum state.
    \item Antipode, describing inverse operations and antiparticles.
\end{itemize}

The $\kappa$-Poincar\'e Hopf algebra describes the symmetry of the $\kappa$-Minkowski noncommutative spacetime \cite{majidRuegg}
\begin{equation}
\left[x^{0},x^{j}\right]={-}\frac{1}{\kappa}x^{j}\ ,\qquad\left[x^{j},x^{k}\right]=0\ .
\end{equation}

There is a correspondence between the Hopf algebra structures and the momentum space of particles living in such noncommutative space (see for instance~\cite{kowaNowakdeSitter,FreKowaNova2007,arzanoAnatomy,FlavioGiulia,asymmetry}), which becomes curved. More precisely, the geometry of momentum space is that of (a portion of) de Sitter space, with the curvature radius $\kappa$ and sectional curvature of magnitude $1/ \kappa^2$.
It can be shown that the addition rules in that curved momentum space are such that the energies (corresponding to the 0-th components of the four-momenta, $E/c=p_0$) add linearly, while spatial momenta obey a non-linear composition law,
\begin{equation}
    (p \oplus q)_{0} = p_0 + q_0 \ , \qquad  (p \oplus q)_{j}=p_j + e^{- p_0 /\kappa} q_{j}. \label{composition rule}
\end{equation} 

The relativistic invariance of these composition laws (see for instance~\cite{gacGoldenRule,giuliaBoosts,multiparticle}) follows from the fact that the coproduct is an algebra homomorphism. In Sweedler notation\footnote{In Sweedler notation, the coproduct is abbreviated as $\Delta a = a_{(1)} \otimes a_{(2)} = \sum_i a_{(1)}^{(i)} \otimes a_{(2)}^{(i)}$, where the summation is implicit.}, the total boost generator is $\Delta N_j=(N_j)_{(1)}\otimes(N_j)_{(2)}$,
and its action on the total momentum satisfies
\begin{equation}
  [\Delta N_j,\Delta P_\mu]= \left[(N_j)_{(1)}\otimes(N_j)_{(2)}, \Delta P_\mu\right] = \Delta\left([N_j,P_\mu]\right) \ . \label{boost action oplus}
\end{equation}

Let $K=p\oplus q$ denote the total momentum of a two-particle system, and let $\delta p_\mu$ and $\delta q_\mu$ denote the infinitesimal variations generated by the total boost $\xi^j\Delta N_j$. Applying the chain rule to Eq.~(\ref{composition rule}), we obtain
\begin{equation}
        \delta K_0 = \delta p_0 + \delta q_0 \ ,  \delta K_i = \delta p_i + e^{-p_0/\kappa} \left(\delta q_i-\frac{q_i}{\kappa} \delta p_0\right) \ .
\end{equation}

Equation~(\ref{boost action oplus}) guarantees that the total momentum transforms under boosts according to the same transformation law as a single-particle momentum,
\begin{equation}
    \delta K_\mu= \xi^j N_j \triangleright K_\mu= \xi^j [N_j,P_\mu]\big|_{P=K} \ .
\end{equation}
We leave it to the reader to verify this result explicitly.

Therefore, for a particle decay with incoming momentum $\Pi$ and outgoing momenta $p$ and $q$, the conservation law is preserved under boosts,
\begin{equation}
    \Pi=p\oplus q \quad\Longrightarrow \quad \Pi'=p'\oplus q' \ ,
\end{equation}
where the incoming momentum is transformed by the single-particle boost generator and the outgoing momenta are transformed by the total boost generator.

\end{document}